\documentclass[twocolumn]{aastex701}

\usepackage{amsmath}
\usepackage{comment} 
\usepackage[T1]{fontenc}
\usepackage{subcaption}
\usepackage{xcolor}
\hypersetup{hypertexnames=false} 

\begin{document}

\title{How Pressure Bump Morphology Dictates Planet Formation Efficiency in Protoplanetary Disks}

\author[orcid=0009-0000-0604-4467,gname=Ramadilen,sname=Moodelly]{Ramadilen Moodelly}
\affiliation{Department of Physics and Astronomy, McMaster University, Hamilton, ON L8S 4K1, Canada}
\email[show]{moodellr@mcmaster.ca}

\author[orcid=0000-0002-7605-2961,gname=Ralph,sname=Pudritz]{Ralph E. Pudritz}
\affiliation{Department of Physics and Astronomy, McMaster University, Hamilton, ON L8S 4K1, Canada}
\affiliation{Origins Institute, McMaster University, Hamilton, ON L8S 4K1, Canada}
\email{pudritz@mcmaster.ca}

\author[orcid=0000-0001-7433-1177,gname=Tommy Chi Ho,sname=Lau]{Tommy Chi Ho Lau}
\affiliation{Department of Astronomy \& Astrophysics, University of Chicago, Chicago, IL 60637, USA}
\email{tommylauch@uchicago.edu}

\author[orcid=0000-0002-7901-6157,gname=Timmy,sname=Delage]{Timmy N. Delage}
\altaffiliation{Royal Society Career Development Fellow}
\affiliation{Astrophysics Group, Department of Physics, Imperial College London, Prince Consort Road, London SW7 2AZ, UK}
\email{timmy.delage17@imperial.ac.uk}

\begin{abstract}

Pressure bumps in protoplanetary disks are commonly proposed as the
locations where ALMA-observed dust rings originate and where the
first planetesimals form. We present a planet formation model in which the pressure bump's initial morphology is dictated by a Gaussian gap with amplitude (\(A\)) and width parameter (\(w\)). We explore how these gap parameters affect the resulting distribution of planetesimals and planets formed in the bump. Our simulation framework uses DustPy, a dust and gas evolution code, coupled with SyMBAp, an
\(N\)-body integrator, with the initial Gaussian gap centred at
10~au. Our simulations span a $7\times7$ parameter grid ($A$, $w$) under two disk configurations characterised by two values of the fragmentation Stokes number ($\mathrm{St}_{\mathrm{frag}} \propto v_{\mathrm{frag}}^2/\alpha$) that result in planetesimal formation within 1 Myr. Independent of gap geometry, the disk's $\mathrm{St}_{\mathrm{frag}}$ determines
whether planet formation proceeds in one generation or several: the
higher-\(\mathrm{St}_{\mathrm{frag}}\) configuration imposes a minimum amplitude threshold below which
no planet forms at all, and once massive first-generation planets
form they consume so much material that a second generation
emerges in only 7.7\% of runs. On the other hand, the lower-\(\mathrm{St}_{\mathrm{frag}}\)
configuration more
readily permits sequential formation across two generations (32.7\% of
runs). Within both configurations, we find that \(A\) is
the primary factor governing both the mass of the single largest
planet and the total planetary mass assembled within the first generation, and that the maximum logarithmic pressure gradient \(G_{\mathrm{max}}\), which combines \(A\) and \(w\), performs comparably well. On the other hand, \(w\) alone plays a secondary role,
postponing the onset of planetesimal formation.

\end{abstract}

%% PASP uses Unified Astronomy Thesaurus (UAT) concepts:


\section{Introduction} 
\label{sec:intro}

Planet formation spans more than 40 orders of magnitude in mass, making it a challenging problem in astrophysics. Over the past decade, high-resolution observations with the Atacama Large Millimeter/submillimeter Array (ALMA) have revealed that substructures are a common feature in protoplanetary disks with most well-resolved disks exhibiting rings and gaps \citep{andrews2018apjl, long2018apj, cieza2021, bae2023ppvii}. These axisymmetric substructures are most easily explained by pressure bumps, in which the reversal of the radial pressure gradient halts the inward drift of dust \citep{dullemond2018apjl, pinilla2012aa} --- a picture supported by kinematic observations showing that dust rings coincide with local pressure maxima \citep{izquierdo2023aa,stadler2025apjl}. The resulting local enhancement in the dust-to-gas ratio creates conditions conducive to planetesimal formation via the streaming instability \citep{youdin2005apj, johansen2007nat} or, at late evolutionary stages, via dust clumping aided by gas photoevaporation \citep{Tatarelli2026}.

The origin of these pressure bumps is itself debated. The  mechanisms
range from the gravitational influence of an already-formed planet
\citep{paardekooper2004aa, kanagawa2015apjl} to sublimation near ice lines
\citep{saito2011apj}, dust-driven instabilities \citep{takahashi2014apj, flock2015aa, dullemond2018aa}, late-stage
infall \citep{gupta2023aa}, magnetized disk winds \citep{riols2019aa,lesur2021aa}, and the outer edge of the
magnetorotational-instability dead zone \citep{pinilla2016aa,2022A&A...658A..97D}. Because the
physical processes underlying dust trapping and grain growth are
independent of a pressure bump's origin, our model adopts a
prescribed bump without simulating the exact mechanism that spawned
it.

These findings have spurred considerable interest in pressure bumps as preferred sites of planet formation. A locally concentrated dust reservoir feeds rapid growth of planetary embryos by pebble accretion \citep{ormel2010aa, lambrechts2012aa}, while the pressure maximum simultaneously acts as a migration trap, preventing nascent cores from spiralling inward before they can grow \citep{coleman2016mnras, morbidelli2020aa}. \citet{lau2022aa} demonstrated this concretely: coupling dust coagulation, drift, streaming instability, and \(N\)-body dynamics self-consistently, they showed that massive planetary cores assemble rapidly at a pressure bump. \citet{lau2024aa} extended this framework with gas accretion and gap opening, uncovering a sequential formation pathway in which the gap carved by a first generation of giants spawns a new pressure maximum
that seeds a second. Within this framework, planetesimals form wherever the local dust-to-gas ratio and Toomre-like parameter $Q_{\mathrm{p}}$ satisfy the streaming-instability collapse criteria from prior work \citep{johansen2007nat, bai2010apj, drazkowska2014aa}. Once a first-generation planet opens a gap, this halts dust drift and creates a new pressure maximum at its gap's outer edge; dust starts accumulating there, seeding a second generation once the same criterion is met. The result is a
compact chain of planets whose generations are offset in both time and orbital distance. Most recently, \citet{lau2025apj} added internal photoevaporation using the model of \citet{picogna2019mnras} and showed that disk dispersal leaves a lasting imprint on the dynamical architecture of the minor bodies that survive. All of this makes a compelling case that a single pressure bump can act as a self-contained nursery for planets.

In this paper, we investigate an important question that has remained unanswered: how do the properties of the initial gap, i.e. its depth and width, shape the planets and planetary systems that form due to it? So far, all studies that have used a Gaussian-gap-induced pressure bump  have only used a fixed gap morphology. However, from first principles, a larger amplitude is expected to steepen the outer pressure gradient and improve dust trapping, while a wider gap could slow the buildup of dust from reaching the dust-to-gas ratio needed to initiate the streaming instability \citep{youdin2005apj, bai2010apj}.  We investigate how these parameters determine the populations of planetesimals and planets that form from the respective pressure bumps.

We note that two other parameters dictate the disk environment in which pressure bumps form: the turbulence level \(\alpha\) \citep{shakura1973aa} and the fragmentation velocity \(v_{\mathrm{frag}}\), which sets a limit on the maximum size of
the dust aggregates \citep{birnstiel2010aa, guttler2010aa,
zsom2010aa}. 

From theory and observations, \(\alpha\) is only loosely constrained,
with \citet{dullemond2018apjl} setting a lower limit of
\(\sim10^{-4}\) from ring widths and \citet{villenave2025aa} setting
an upper limit of \(\sim1.1\times10^{-3}\) from vertical dust
settling in a sample of 33 disks. Individual disks such as IM Lup
have, however, been reported with significantly higher turbulence
\citep{flaherty2024mnras}, indicating that a single universal value
of \(\alpha\) is unlikely to hold across all disks, which is consistent with theoretical works \citep[e.g.,][]{2022A&A...658A..97D,2023A&A...674A.190D}. Laboratory and
numerical collision experiments similarly bracket \(v_\mathrm{frag}\)
only loosely, with silicate aggregates fragmenting at roughly
\(1\)--\(8\,\mathrm{m\,s^{-1}}\) and icy aggregates withstanding
collisions up to an order of magnitude higher
\citep{blum2008araa, guttler2010aa, wada2013aa}.

The code used in the current paper computes grain coagulation, fragmentation, radial drift and turbulent diffusion. We focus on the fragmentation-limited regime, which is relevant within a pressure maximum where radial drift is reduced. In this regime, as grains grow, their collision speed increases together with their Stokes number until they reach $v_{\mathrm{frag}}$, capping their growth near $\mathrm{St}_{\mathrm{frag}} \propto v_{\mathrm{frag}}^2/(\alpha c_{\mathrm{s}}^2)$ \citep{birnstiel2012aa}. Through this fragmentation barrier, $\alpha$ and $v_{\mathrm{frag}}$ set the maximum grain size that can survive collisional growth.  

Since the pebble accretion rate is governed by the flux of solids near this fragmentation-limited size \citep{lambrechts2012aa}, $\alpha$ and $v_{\mathrm{frag}}$ directly set how large, and how fast, the available pebbles are, and therefore
the onset and efficiency of planet formation. However, because simulations using a coupled dust-gas-$N$-body framework are computationally expensive, we first need to narrow down the values for $\alpha$ and $v_{\mathrm{frag}}$ before initiating the full parameter survey.

Therefore, we ran a preliminary suite of simulations to obtain a callibration grid and identify two configurations, dependent on \(\alpha\) and \(v_{\mathrm{frag}}\), that form planets while being computationally affordable. We leave further details for the Method section, where we explain the choice of the two configurations adopted in the full parameter study. Following that, using the coupled dust-gas and \(N\)-body framework (DustPy coupled to SyMBAp) of \citet{lau2022aa} and \citet{lau2024aa}, we carried out the full 7 x 7 parameter study with a Gaussian gap centred at 10 au. We varied the gap amplitude \(A\) and width parameter \(w\) (in units of the local gas scale height) at the two selected \(\alpha\) and \(v_{\mathrm{frag}}\). 

We discovered that the amplitude \(A\) is the primary gap parameter controlling both the maximum and the cumulative planetary mass in the first generation of planets, while the
maximum logarithmic pressure gradient \(G_{\mathrm{max}}\), which combines \(A\) and \(w\),
performs comparably well. Another interesting and surprising result is that the interplay between turbulence and fragmentation determines whether a second generation of planets forms. We focus throughout on the first generation as it represents the bulk of the solid and gaseous mass budget across all runs.

The paper is organized as follows. Section~\ref{sec:method} describes the numerical setup and parameter space. Results are presented in Section~\ref{sec:results}, covering the conditions for multi-generational planet formation and the dependence of planet mass and cumulative planetary mass on gap amplitude and width. Section~\ref{sec:discussion} discusses the broader implications, and Section~\ref{sec:conclusions} summarizes our conclusions.

\section{Method} 
\label{sec:method}

Dust and gas are evolved with DustPy
v1.0.8 \citep{stammler2022apj}, while the orbital evolution of
planetesimals and planets is integrated concurrently with
SyMBAp \citep{lau2023rnaas}, a parallelized implementation of the
Symplectic Massive Body Algorithm (SyMBA; \citealt{duncan1998aj}).

SyMBAp operates on a fixed timestep of $\Delta t_\mathrm{nbod} \approx 0.12\,\mathrm{yr}$. DustPy, on the other hand, has an adaptive timestep.
The two codes exchange disk and particle information at every
communication step, which happen at integer multiples of $\Delta t_\mathrm{nbod}$ and is defined in Section~\ref{ssec:nbody}. This allows the disk structure and the embedded bodies to
respond to one another self-consistently as the simulation proceeds. The model as a whole tracks dust
coagulation, radial drift, planetesimal formation, mutual gravitational interactions among planetesimals, pebble
and gas accretion onto growing cores, planetary migration and gap
opening. 

Unlike \citet{lau2025apj}, our simulations do not include any form of
photoevaporation, whether internal or external. Each simulation is run
for a maximum of \(5.0\,\mathrm{Myr}\). In our analysis, we only consider those
simulations that have evolved for at least \(1.5\,\mathrm{Myr}\), a
threshold chosen so that the most massive planet of the first generation has
already reached a quasi-steady final mass in its growth.

\subsection{Disk Model}
\label{ssec:disk_model}

We model axisymmetric protoplanetary disks in vertical hydrostatic
equilibrium around a solar-type star (\(M_\star = 1.0\,M_\odot\)), on a
logarithmically spaced radial grid of \(N_r = 265\) cells extending from
\(r_{\mathrm{min}} = 0.9\) au to \(r_{\mathrm{max}} = 500\) au. The characteristic radius of each disk is chosen to be \(R_c = 50\) au.

Our choice of \(R_c = 50\,\mathrm{au}\) is also based on observations: the VANDAM survey of protostars in Orion found a
median disk radius of \(50\,\mathrm{au}\) across Class~0, Class~I,
and flat-spectrum protostars \citep{tobin2020apj}. On top of that, simulations by \citet{Alessi2020} had found that disks of radii around \(50\,\mathrm{au}\) yielded the largest Super Earth populations.

\subsubsection{Gas Component}

The initial gas surface density follows the self-similar solution for a
viscously spreading disk \citep{lyndenbell1974mnras}:

\begin{equation}
\Sigma_{\mathrm{g,init}}(r) = \frac{M_{\mathrm{disk}}}{2\pi R_c^2}
\left(\frac{r}{R_c}\right)^{-1} \exp\left(-\frac{r}{R_c}\right),
\label{eq:gas_init}
\end{equation}

\noindent
with disk mass \(M_{\mathrm{disk}} = 0.05\,M_\odot\). The gas surface density then evolves according to
the standard viscous advection-diffusion equation for a thin accretion
disk \citep{lust1952zna, lyndenbell1974mnras}. To this we add a term
\(\Lambda(r,t)\) (a localized specific torque) that injects or removes angular momentum locally to
represent the effect of an imposed disk substructure or an embedded
protoplanet \citep{lin1986apj, trilling1998apj}:

\begin{equation}
\frac{\partial \Sigma_{\mathrm{g}}}{\partial t} =
\frac{3}{r}\frac{\partial}{\partial r}
\left[r^{1/2}\frac{\partial}{\partial r}
\left(\nu \Sigma_{\mathrm{g}} r^{1/2}\right) -
\frac{2\Lambda \Sigma_{\mathrm{g}}}{3\Omega_{\mathrm{K}}}\right],
\label{eq:gas_evol}
\end{equation}

\noindent
where \(\nu\) is the kinematic viscosity and \(\Omega_{\mathrm{K}} =
\sqrt{GM_\star/r^3}\) is the local Keplerian orbital frequency. Since our
model does not include photoevaporative dispersal, this expression omits
the loss term present in the equivalent equation of
\citet{lau2025apj}. \(\Lambda\) itself is the total, summed torque profile from all substructures present in the disk, derived in Section~\ref{sssec:torque}. 

The turbulent viscosity is parametrized
following \citet{shakura1973aa} as \(\nu = \alpha c_{\mathrm{s}} H_{\mathrm{g}}\), with \(\alpha\) held spatially uniform and temporally constant throughout the
disk, although this might not be the case \citep[e.g.,][]{2022A&A...658A..97D,2023A&A...674A.190D}. $\alpha$ is one of the two global parameters varied in our study, taking values \(\alpha \in \{10^{-4},\, 5\times10^{-4}\}\) (Section~\ref{ssec:setup}).

We treat stellar irradiation in the passive-disk limit with a fixed
flaring angle of $0.05$, which yields a midplane temperature profile
\begin{equation}
T(r) \approx 221\left(\frac{r}{\mathrm{au}}\right)^{-1/2}\,\mathrm{K},
\label{eq:temp}
\end{equation}
following \citet{lau2024aa}. The disc scale height is defined by
\(H_\mathrm{g} \equiv c_\mathrm{s}/\Omega_\mathrm{K}\), where the local
Keplerian orbital frequency is
\(\Omega_\mathrm{K} = \sqrt{GM_\odot/r^3}\), with the gravitational
constant \(G\), and the isothermal sound speed is given by
\(c_\mathrm{s} = \sqrt{k_\mathrm{B}T/\mu}\), with the Boltzmann
constant \(k_\mathrm{B}\), the midplane temperature \(T\) from
Equation~\eqref{eq:temp}, and the mean molecular weight of the gas
\(\mu = 2.34\,m_\mathrm{p}\), where \(m_\mathrm{p}\) is the proton mass.
Combining these expressions gives a dimensionless gas scale height
\begin{equation}
\hat{h}_{\mathrm{g}} \equiv \frac{H_{\mathrm{g}}}{r} \approx
0.0299\left(\frac{r}{\mathrm{au}}\right)^{1/4}.
\label{eq:h_g}
\end{equation}

\noindent
Assuming an isothermal vertical structure, the midplane gas pressure is
\begin{equation}
P(r) = \rho_{\mathrm{mid}}(r)\,c_{\mathrm{s}}^2(r),
\label{eq:P_mid}
\end{equation}
\noindent
with \(\rho_{\mathrm{mid}}(r)\) the midplane gas volume density and
\(c_{\mathrm{s}}(r)\) the isothermal sound speed defined above.

The degree of sub-Keplerian gas rotation, which sets the radial drift
speed of solids, is captured by the midplane pressure-gradient parameter
\begin{equation}
\eta = -\frac{\hat{h}_{\mathrm{g}}^2}{2}
\frac{\partial \ln P}{\partial \ln r},
\label{eq:eta}
\end{equation}
with \(P\) the midplane gas pressure from Equation~\eqref{eq:P_mid}.

\subsubsection{Dust Component}

The dust-to-gas ratio is initialized at the solar value, \(Z = 0.01\).
Grain sizes at \(t=0\) follow the MRN size distribution
\citep{mathis1977apj} with power-law index \(-3.5\), spanning
from \(a_{\mathrm{min}} = 0.1\,\mu\mathrm{m}\) to
\(a_{\mathrm{ini,max}} = 1.0\,\mu\mathrm{m}\), and an internal grain
density of \(\rho_{\mathrm{s}} = 1.4\,\mathrm{g\,cm^{-3}}\) is assumed.
The dust mass distribution is discretized into \(N_m = 162\)
logarithmically spaced bins (seven per decade), extending up to a maximum grain size of
\(a_{\mathrm{max}} \approx 2.57\,\mathrm{m}\). Grain growth and
fragmentation are computed by solving the Smoluchowski equation,
and radial transport of each dust species follows an advection-diffusion
equation \citep{clarke1988mnras} analogous in form to
Equation~\ref{eq:gas_evol}, but without a direct torque term; instead,
dust responds indirectly to the perturbed gas velocity. Collisions
above the fragmentation velocity \(v_{\mathrm{frag}}\) result in the dust particles fragmenting; this quantity is the second global parameter varied in our
study, taking values \(v_{\mathrm{frag}} \in \{1,\, 3\}\,
\mathrm{m\,s^{-1}}\) (Section~\ref{ssec:setup}).

Each dust species' scale height \(H_{\mathrm{d},i}\) is set by balancing
the gravitational settling toward the
midplane and turbulent diffusion. In steady state, the diffusive flux of particles away from the midplane must cancel the settling driven
by the vertical component of stellar gravity. Following \citet{dubrulle1995icarus}, solving this balance for a vertically isothermal, turbulently mixed layer yields a
Gaussian vertical density profile for each dust species. Expressed in terms of the Stokes number and the turbulence parameter \(\alpha\), this balance
gives
\begin{equation}
H_{\mathrm{d},i} = H_{\mathrm{g}}\sqrt{\frac{\alpha}{\alpha + \mathrm{St}_i}},
\label{eq:Hd}
\end{equation}
\noindent
where \(\mathrm{St}_i\) is the Stokes number of dust species \(i\). Equation~\ref{eq:Hd} shows that a species with \(\mathrm{St}_i\ll\alpha\)
remains well mixed with the gas, \(H_{\mathrm{d},i}\rightarrow H_{\mathrm{g}}\),
while a species with \(\mathrm{St}_i\gg\alpha\) settles into a thin
midplane layer, \(H_{\mathrm{d},i}\ll H_{\mathrm{g}}\). Physically,
well-coupled grains are stirred as efficiently as the gas itself and
share its scale height, while weakly coupled, rapidly settling grains
concentrate into a layer thinner than the gas disk.

Since the
midplane dust-to-gas volume density ratio of species \(i\) scales as
\((\Sigma_{\mathrm{d},i}/\Sigma_{\mathrm{g}})(H_{\mathrm{g}}/H_{\mathrm{d},i})\),
Equation~\ref{eq:Hd} implies that, for a fixed surface density ratio,
a larger \(\alpha\) thickens the dust layer and dilutes the midplane
density, while a larger \(\mathrm{St}_i\) thins the layer and
concentrates it. This scale-height balance therefore governs, together
with the radial concentration, whether the midplane dust-to-gas
ratio required for planetesimal formation is reached.

\subsection{Initial Disk Substructure and Dust Trapping}
\label{ssec:substructure}

Motivated by the prevalence of axisymmetric rings and gaps in ALMA disk
surveys \citep{andrews2018apjl, dullemond2018apjl, teague2025exoalma}, we seed the disk with
a single gap-and-bump substructure at the start of each simulation. This
structure is not produced by the local suppression of \(\alpha\); instead, we
apply a spatially localized torque term, \(\Lambda(r,t)\), in
Equation~\ref{eq:gas_evol}. This choice keeps the underlying disk
turbulence uniform in space while letting the injected torque alone
sculpt the gas morphology.

\subsubsection{Torque Deposition and Initial Gap Opening}
\label{sssec:torque}

The torque profile \(\Lambda(r,t)\) adds or removes angular momentum from the gas
independently of the viscous transport already captured in
Equation~\ref{eq:gas_evol}. A positive contribution pushes gas outward
locally and a negative one drives it inward; applied over a narrow
annulus, this redistributes gas away from a central radius and carves a
gap flanked by an outer pressure maximum, i.e. a dust trap.

Specifying a torque density directly from linear disk-planet interaction
theory and solving for the resulting gas response is difficult to
implement consistently in a 1D viscous evolution code. Several published
torque-density profiles fail to reproduce the gap depths and widths found
in dedicated hydrodynamical simulations once inserted into a simple
diffusion equation. Following \citet{lau2025apj}, we instead work in the
opposite direction: we specify the target gas surface density profile we
want the gap or bump to relax onto, and solve for the value of \(\Lambda\)
required to sustain it. The derivation assumes that the disk locally
carries a constant, steady-state accretion rate through the perturbed
region \citep{lyndenbell1974mnras}. The accretion velocity implied by the
target profile is then compared to the accretion velocity of the
unperturbed disk, and the difference between the two is attributed
entirely to the injected torque.

For a single substructure with target profile \(f(r) \equiv
\Sigma_{\mathrm{g,eq}}(r)/\Sigma_{\mathrm{g,0}}(r)\), this procedure gives an angular momentum injection rate profile

\begin{equation}
\Lambda'(f) = -\frac{3\nu\Omega_{\mathrm{K}}}{2}
\left(\frac{1}{2f} - \frac{\partial \log f}{\partial \log r} -
\frac{1}{2}\right).
\label{eq:lambda_prime}
\end{equation}

\noindent
Because this expression depends only on the shape of \(f\) and not on the
global accretion state of the disk, the \(\Lambda'\) associated with a given effective gap stays fixed even as the mass of the disk declines over time.
When several substructures are present simultaneously, their contributions add linearly, giving the total torque term applied in
Equation~\ref{eq:gas_evol}:

\begin{equation}
\Lambda = \Lambda'(f_{\mathrm{gap}}) + \sum_i \Lambda'(f_{\mathrm{gap},i}),
\label{eq:lambda_total}
\end{equation}

\noindent
summed over every substructure \(i\) present in the disk. This torque acts on
the gas only; dust is affected indirectly, through the change in gas
velocity that governs its drift and diffusion.

Our initial substructure drives gas away from \(r_0 = 10\,\mathrm{au}\),
and its outer edge becomes a pressure maximum. The target profile is then
\citep{dullemond2018apjl}

\begin{equation}
\begin{aligned}
f_{\mathrm{gap}}(r) &= \exp\left[ -A\exp\left(-\frac{(r-r_0)^2}{2\,W^2}\right)\right], \\
W &= w\,H_{\mathrm{g}}(r_0),
\end{aligned}
\label{eq:gap_profile}
\end{equation}

where $W$ is the standard deviation of the Gaussian and $w$ is the same
quantity in units of the gas scale height at the gap centre, $H_\mathrm{g}(r_0)$,
following \citet{lau2025apj}.
\(\Lambda'(f_{\mathrm{gap}})\) is then obtained by inserting
Equation~\ref{eq:gap_profile} into Equation~\ref{eq:lambda_prime}.

Once the position of the gap centre is chosen, the geometry of the gap depends on
two parameters: the amplitude \(A\) and the width parameter \(w\). The amplitude
\(A\) sets the depth of the resulting gap; larger values carve a deeper gap and a
steeper pressure gradient at its outer edge, more effectively halting pebble drift
and concentrating solids in the trap \citep{lau2022aa}. The width parameter \(w\)
sets how confined the resulting gap is: a small \(w\) restricts the perturbation to
a narrow annulus, steepening the pressure gradient and producing a compact dust ring
that crosses the streaming-instability threshold quickly, while a larger \(w\)
spreads the gap over a wider region and delays planetesimal formation.

At our imposed substructure, \(r_0 = 10\) au, Equation~\ref{eq:h_g} gives
\(H_{\mathrm{g}}(r_0) \approx 0.532\) au, so the sampled range \(w = 1\)--\(4\)
corresponds to \(W\approx0.53\)--\(2.13\) au.

Planet--disk interaction studies usually quote the full width of the gap,
measured where the gas surface density falls to half of its unperturbed value. For our profile ($f=1/2$) this is
\begin{equation}
W_{1/2} = 2\,w\sqrt{2\ln(A/\ln 2)}\;H_{\mathrm{g}}(r_0),
\label{eq:whalf}
\end{equation}
which we list in Table~\ref{tab:w_half}. Over our grid, $W_{1/2}$ ranges from $1.7$ to
$15.0\,H_\mathrm{g}(r_0)$.

We explore \(A\) from 1.0 to 4.0 and \(w\) from 1.0 to 4.0, both in steps of 0.5
(Section~\ref{ssec:setup}).

\begin{deluxetable}{lccccccc}
\tablecaption{Full gap width $W_{1/2}/H_\mathrm{g}(r_0)=2w\sqrt{2\ln(A/\ln 2)}$,
measured where the imposed profile falls to $\Sigma/\Sigma_0=0.5$, as a function of
$A$ and $w$.
\label{tab:w_half}}
\tablehead{\colhead{$A$} & \multicolumn{7}{c}{$w$} \\
\colhead{} & \colhead{1.0} & \colhead{1.5} & \colhead{2.0} & \colhead{2.5} & \colhead{3.0} & \colhead{3.5} & \colhead{4.0}}
\startdata
1.0 & 1.7 & 2.6 & 3.4 & 4.3 & 5.1 & 6.0 & 6.8 \\
1.5 & 2.5 & 3.7 & 5.0 & 6.2 & 7.5 & 8.7 & 9.9 \\
2.0 & 2.9 & 4.4 & 5.8 & 7.3 & 8.7 & 10.2 & 11.6 \\
2.5 & 3.2 & 4.8 & 6.4 & 8.0 & 9.6 & 11.2 & 12.8 \\
3.0 & 3.4 & 5.1 & 6.8 & 8.6 & 10.3 & 12.0 & 13.7 \\
3.5 & 3.6 & 5.4 & 7.2 & 9.0 & 10.8 & 12.6 & 14.4 \\
4.0 & 3.7 & 5.6 & 7.5 & 9.4 & 11.2 & 13.1 & 15.0 \\
\enddata
\end{deluxetable}

\subsection{Planetesimal Formation}
\label{ssec:plts_formation}

Planetesimals form from dust that accumulates at the pressure bump if a certain threshold condition is met. This dust is supplied by grains that
drift and diffuse into the pressure maximum, mostly from the regions
exterior to it. 

The framework uses the initial planetesimal mass function of \citet{gerbig2023apj} and adopts \(Q_{\mathrm{p}}\), a Toomre-like instability parameter governing the gravitational collapse of
streaming-instability-induced dust filaments, as the criterion for planetesimal formation. Collapse becomes possible once \(Q_{\mathrm{p}}\) drops to order unity, with

\begin{equation}
Q_{\mathrm{p}} = \sqrt{\frac{\delta}{\mathrm{St}_{\mathrm{avg}}}
\frac{c_{\mathrm{s}}\Omega}{\pi G \Sigma_{\mathrm{d,local}}}},
\label{eq:Qp}
\end{equation}

\noindent
where \(\mathrm{St}_{\mathrm{avg}}\) is the mass-averaged Stokes number of
grains with \(\mathrm{St} \geq 10^{-3}\), \(\delta = 5\times10^{-6}\) is the
small-scale turbulent diffusion coefficient \citep{schreiber2018apj}, and
\(\Sigma_{\mathrm{d,local}} = 10\,\Sigma_{\mathrm{d}}(\mathrm{St} \geq 10^{-3})\) accounts for the
order-of-magnitude overdensity expected within streaming-instability
filaments relative to the azimuthally averaged dust density
\citep{simon2016apj}. The transition to active planetesimal formation is
smoothed with the activation function \citep{miller2021mnras}:

\begin{equation}
\mathcal{P}_{\mathrm{pf}} = \frac{1}{1 + \exp\left[10\times
(Q_{\mathrm{p}} - 0.75)\right]}.
\label{eq:Ppf}
\end{equation}

Conversion of dust to planetesimals takes place in a radial cell only where
$Q_{\mathrm{p}}<1$ and the midplane volume dust-to-gas ratio of grains with
$\mathrm{St}\ge10^{-3}$ is at least unity. In such cells, the dust surface density of each bin
$i$ with $\mathrm{St}_i\ge10^{-3}$ is reduced at the rate
\begin{equation}
\frac{\partial\Sigma_{\mathrm{d},i}}{\partial t}
= -\,\mathcal{P}_{\mathrm{pf}}\,\zeta\,\frac{\Sigma_{\mathrm{d},i}}{t_{\mathrm{set},i}},
\qquad t_{\mathrm{set},i}=\frac{1}{\mathrm{St}_i\Omega_K},
\label{eq:dSigma}
\end{equation}
where $\zeta=10^{-3}$ is the conversion efficiency per local settling time and
$\mathcal{P}_{\mathrm{pf}}$ is the activation function of Eq.~\ref{eq:Ppf}.  $\mathcal{P}_{\mathrm{pf}}$ can therefore be viewed as a smooth multiplicative factor on $\zeta$, as it is
$\approx0.08$ at $Q_{\mathrm{p}}=1$, $0.5$ at $Q_{\mathrm{p}}=0.75$, exceeds $0.9$ for
$Q_{\mathrm{p}}\lesssim0.5$, and approaches unity as $Q_{\mathrm{p}}\to0$. The conversion rate rises gradually instead of switching on right away. The
amount of dust converted in each cell is dictated by the disk state and randomness only appears afterwards, when the converted
mass is realised as discrete $N$-body planetesimals.

Following \citet{lau2025apj}, the resulting radial profile of converted
dust mass is realized as discrete \(N\)-body bodies by drawing each new
planetesimal's properties independently in two steps. First, the
location of the planetesimal is drawn using the radial profile of
converted dust surface density as a probability function, so
that radii where more dust is being converted produce proportionally
more planetesimals. Second, once a location has been drawn, the mass
of that planetesimal is drawn independently from the initial mass
function of \citet{gerbig2023apj}. The drawn mass is
then subtracted from the converted-dust surface density of the
nearest radial grid cells, and the process repeats until the remaining
convertible mass at that timestep falls below the mass of the most
recently drawn planetesimal.

\subsection{\(N\)-body Dynamics and Planetary Evolution}
\label{ssec:nbody}

Dust is converted into planetesimals locally with the mass removed from the dust in a radial bin being added to a planetesimal reservoir at the
same radius. Planetesimals are then realized as particles on
near-circular and near-coplanar Keplerian orbits at the radii drawn within the
corresponding cells. This way they carry the local Keplerian angular
momentum of the material they replaced.
Once realized as discrete particles, planetesimals are handed off to
SyMBAp for orbital integration. Collisions are treated as perfectly
inelastic mergers. 

SyMBAp advances internally with a fixed symplectic
step \(\Delta t_{\mathrm{nbod}} \approx 0.12\,\mathrm{yr}\), set as a
fixed fraction, \(1/N_{\mathrm{sub}}\) with \(N_{\mathrm{sub}}=15\), of
the orbital period at the fixed inner boundary of the \(N\)-body
integration domain,  \(r_{\mathrm{nbod}}\)\(\,\simeq1.47\,\mathrm{au}\).
DustPy, on the other hand,  advances with its own adaptive timestep \(\Delta t_{\mathrm{disk}}\).

The two codes exchange data only at the times
at which they have both reached the same integer multiple of
\(\Delta t_{\mathrm{nbod}}\). If \(\Delta t_{\mathrm{disk}}\geq\Delta t_{\mathrm{nbod}}\),
DustPy's step is truncated to the largest integer multiple of
\(\Delta t_{\mathrm{nbod}}\) below it, and SyMBAp advances by the same number of steps in
parallel. If \(\Delta t_{\mathrm{disk}}<\Delta t_{\mathrm{nbod}}\), DustPy takes several of
its own steps, each shorter than \(\Delta t_{\mathrm{nbod}}\), until the next multiple of
\(\Delta t_{\mathrm{nbod}}\) is reached,
while SyMBAp advances by a single step. In either case the two codes always remain synchronised.
The number of \(N\)-body steps between steps,
\(N_{\mathrm{steps}}\), is therefore a positive integer that is not fixed but varies with
the adaptive DustPy timestep with \(N_{\mathrm{steps}}=1\) whenever
\(\Delta t_{\mathrm{disk}}\lesssim\Delta t_{\mathrm{nbod}}\). From the times at which new
planetesimals are injected, we find that consecutive injections can be separated by as few
as \(\approx4\) \(N\)-body steps (\(\approx0.5\,\mathrm{yr}\)).

The updated gas and dust profiles are passed to SyMBAp to compute gas drag,
pebble and gas accretion rates, and migration torques on each body,
while the pebble and gas mass accreted since the last exchange is
passed back to DustPy \citep{lau2022aa}. Pebble and gas accretion are implemented as mass increments with the
body's velocity unchanged. Pebbles are removed from the planet's radial bin and gas
from bins within $0.75$ Hill radii of the planet. Angular momentum is exchanged between gas and bodies through
torques in that the bodies experience gas drag, Type~I migration and damping torques. Planets massive enough to open a gap feed a torque back onto
the gas. The gas's reaction to Type~I torques
and drag is not modeled.

\subsubsection{Pebble and Gas Accretion}

Pebble accretion rates are computed following \citet{liu2018aa} and
\citet{ormel2018aa}, separately for each $N$-body particle and every dust size
bin $i$, with accreted mass removed from the corresponding DustPy radial bins at each
communication step. The pebble mass flux of bin $i$ at the particle's radius is
$\dot M_{\mathrm{peb},i}=2\pi r\,v_{\mathrm{drift},i}\,\Sigma_{d,i}$, with
$v_{\mathrm{drift},i}=2\,\mathrm{St}_i\,|\eta|\,r\Omega_K$, where $\mathrm{St}_i$ and
$\Sigma_{d,i}$ are taken from the radial cell containing the particle and $|\eta|$ is evaluated
after interpolating to its orbital radius. The fraction of this flux that is accreted,
$\epsilon_{\mathrm{PA},i}\le1$, is the sum of the settling and ballistic efficiencies
\citep{liu2018aa,ormel2018aa}, which depend on $\mathrm{St}_i$, the pebble scale height, the
particle's eccentricity and inclination, and its mass ratio $M_p/M_\star$. The total rate is
$\dot M_{\mathrm{pa}}=\sum_i\epsilon_{\mathrm{PA},i}\,\dot M_{\mathrm{peb},i}$, applied every
$N$-body step, with the accumulated mass removed from the dust bins at the next communication
step.

Gas accretion
proceeds in two stages: a
cooling-limited contraction phase \citep{piso2014apj, bitsch2015aa}, active while the envelope mass remains
below the core mass, followed by runaway accretion once this threshold is
exceeded, with the runaway rate limited by the local gas supply in the
disk \citep{tanigawa2016apj}.
Here the envelope mass $m_{\mathrm{env}}$ is the cumulative gas mass accreted by
the body, and the
core mass is $m_c=m-m_{\mathrm{env}}$. The contraction rate is modified to account for the energy
released by accreted pebbles \citep{chambers2021apj}. Runaway accretion proceeds at
$\dot M_{\mathrm{run}}=m/\tau_{\mathrm{KH}}$, where $\tau_{\mathrm{KH}}$ is the Kelvin--Helmholtz
timescale \citep{ikoma2000apj} with indices following \citet{ida2004apj}. In both phases the rate is
limited by the local gas supply, $\dot M_{\mathrm{flow}}\propto h_g^{-2}\,\Sigma_g\,
(m/M_\star)^{4/3}\,r^2\Omega_K$ \citep{tanigawa2002apj}, and by $80\%$ of the local disk accretion
rate \citep{lubow2006apj}. No separate efficiency factor is applied to runaway accretion.

\subsubsection{Migration and Planetary Gap Opening}
\label{ssec:gap_opening}

Type-I migration, together with eccentricity and inclination damping,
follows the dynamical friction prescription of \citet{ida2020mnras}. Many studies \citep{duffell2013apj, fung2014apj, kanagawa2016pasj} have
shown that the depth and shape of a planet-induced gap are well
captured by a single composite gap-opening factor $K$\citep{kanagawa2015mnras}, given by

\begin{equation}
K = \left(\frac{m}{M_\odot}\right)^2 \hat{h}_{\mathrm{g}}^{-5}
\alpha^{-1},
\label{eq:K}
\end{equation}

\noindent
When  $K > 0.25 $, a gap is imposed on the gas surface density using the
empirical formula of \citet{duffell2020apj}, applied through the same torque-deposition procedure described in Section~\ref{sssec:torque}. The resulting local depletion of gas
suppresses the torque exchange  and also produces a smooth
transition into the Type-II migration regime \citep{kanagawa2018apj}.

\subsection{Dust Fragmentation: Calibrating Turbulence and Fragmentation Strength}
\label{ssec:frag_turb}

Grain growth is limited by fragmentation. This sets a maximum Stokes number that
depends on the fragmentation velocity and the turbulent amplitude as
\citep{birnstiel2012aa}
\begin{equation}
\mathrm{St}_{\mathrm{frag}} = \frac{1}{3}\,
\frac{v_{\mathrm{frag}}^2}{\alpha\, c_s^2}.
\label{eq:Stfrag}
\end{equation}

Before committing to the full \((A,w)\) grid, we ran a suite of
preliminary simulations across the \((\alpha,\,v_{\mathrm{frag}})\)
grid, summarised in Table~\ref{tab:prelim_grid}. Only the combinations
in the top two rows of the table along the diagonal struck a workable
balance, producing planets within \(\lesssim1~\mathrm{Myr}\) without
overwhelming the \(N\)-body integrator, which cannot track more than
10000 bodies. The implications for $v_\mathrm{frag}=10$~m\,s$^{-1}$ are discussed in Sect.~\ref{ssec:discussion_turbulence}.

Moving off the diagonal toward low \(\alpha\) and high
\(v_{\mathrm{frag}}\) shoves grain growth to larger Stokes numbers,
triggering a rapid burst of early planetesimal formation that
considerably slows down the integrator; moving the other way
suppresses grain growth so much that the streaming instability is not triggered at all. This is a numerical bottleneck, since a disk that
grows dust too efficiently produces more solid mass in bound bodies
than any \(N\)-body integrator can track, while a disk that
concentrates dust too slowly never crosses the threshold needed to
form a single planetesimal at all.

Of the two diagonal combinations that passed this test --- bolded in
Table~\ref{tab:prelim_grid} --- we retained
\((\alpha = 10^{-4},\,v_{\mathrm{frag}} = 1~\mathrm{m\,s^{-1}})\) and
\((\alpha = 5\times10^{-4},\,v_{\mathrm{frag}} = 3~\mathrm{m\,s^{-1}})\)
for our main survey. Throughout the paper, we refer to the former,
lower-\(\mathrm{St}_{\mathrm{frag}}\) combination as
\emph{Configuration~1}, and the latter, higher-\(\mathrm{St}_{\mathrm{frag}}\)
combination as \emph{Configuration~2}. The choice of these two
combinations, rather than a pair related by direct scaling of the
fragmentation-limited Stokes number of \citet{birnstiel2009aa} and
\citet{birnstiel2012aa}, is intentional. Equation~\ref{eq:Stfrag} shows
that the fragmentation-limited grain size at a given disk radius depends
on \(\alpha\) and \(v_{\mathrm{frag}}\) through the combination
\(v_{\mathrm{frag}}^2/\alpha\); holding this ratio fixed while varying
\(\alpha\) and \(v_{\mathrm{frag}}\) individually --- i.e., scaling
\(v_{\mathrm{frag}} \propto \sqrt{\alpha}\) --- would preserve
\(\mathrm{St}_{\mathrm{frag}}\), and therefore leave the dust evolution
and its subsequent dynamics essentially unchanged between the two
configurations.

Moreover, the sound speed entering Equation~\ref{eq:Stfrag} follows from the relation
\(\hat{h}_{\mathrm{g}} = c_{\mathrm{s}}/v_{\mathrm{K}}\), combined with
the dimensionless scale height of Equation~\ref{eq:h_g} and the local
Keplerian velocity \(v_{\mathrm{K}}(r) = \sqrt{GM_\star/r}\), giving
\(c_{\mathrm{s}}(r) \approx 890.4\left(r/\mathrm{au}\right)^{-1/4}\,
\mathrm{m\,s^{-1}}\). At \(r \approx 12.4\,\mathrm{au}\), the location
at which planetesimals first appear in our simulations, this evaluates
to \(c_{\mathrm{s}} \approx 474.6\,\mathrm{m\,s^{-1}}\), so that
Equation~\ref{eq:Stfrag} gives
\(\mathrm{St}_{\mathrm{frag},1} \approx 0.0148\) for Configuration~1
and \(\mathrm{St}_{\mathrm{frag},2} \approx 0.0266\) for
Configuration~2 at that radius --- a ratio of
\(\mathrm{St}_{\mathrm{frag},2}/\mathrm{St}_{\mathrm{frag},1} \approx
1.8\) (Table~\ref{tab:stfrag_grid}).

We increased \(v_{\mathrm{frag}}\) between the two retained
configurations (\(1\rightarrow3\,\mathrm{m\,s^{-1}}\))
faster than the \(\sqrt{\alpha}\) scaling would require for the
fivefold increase in \(\alpha\)
(\(10^{-4}\rightarrow5\times10^{-4}\)), which would call for only a
factor-of-\(\sqrt{5}\approx2.24\) increase in \(v_{\mathrm{frag}}\) to
hold \(\mathrm{St}_{\mathrm{frag}}\) fixed. As a result,
\(\mathrm{St}_{\mathrm{frag}}\) itself increases by the same factor of
1.8 computed above between Configuration~1 and Configuration~2, and by
a further factor of 5.6 out to the third, excluded diagonal
combination (\(\alpha=10^{-3}\), \(v_{\mathrm{frag}}=10\,\mathrm{m\,s^{-1}}\);
\(\mathrm{St}_{\mathrm{frag}} \approx 0.148\) at
\(r=12.4\,\mathrm{au}\)), ensuring that each sampled combination
probes a distinct fragmentation-limited grain-size regime rather than
a relabelling of the same underlying dust physics
(Table~\ref{tab:stfrag_grid}).

We note a near-degenerate exception:
\((\alpha=10^{-3},\,v_{\mathrm{frag}}=3\,\mathrm{m\,s^{-1}})\) and
\((\alpha=10^{-4},\,v_{\mathrm{frag}}=1\,\mathrm{m\,s^{-1}})\) have
similar values of \(\mathrm{St}_{\mathrm{frag}}\) at
\(r=12.4\,\mathrm{au}\) (\(\approx0.0133\) versus \(\approx0.0148\))
yet opposite outcomes (Failed versus Retained). This sensitivity to
the value of \(\alpha\), beyond its role in setting
\(\mathrm{St}_{\mathrm{frag}}\), is to be expected: the small-scale
turbulent diffusion coefficient \(\delta\) in the
planetesimal-formation criterion (Equation~\ref{eq:Qp}) is a fixed
constant set independently of \(\alpha\) in our simulations, but the
two other quantities that enter \(Q_{\mathrm{p}}\)
(\(\mathrm{St}_{\mathrm{avg}}\) and \(\Sigma_{\mathrm{d,local}}\)) are
not.

Higher  values of \(\alpha\) cap grain growth at a smaller
fragmentation-limited Stokes number, lowering
\(\mathrm{St}_{\mathrm{avg}}\).  This also raises the dust radial
diffusivity, since the radial mixing parameter is initialized equal
to \(\alpha\) by default and is not overridden in our setup, enhancing
the diffusive smoothing that opposes the radial concentration of
solids at the pressure bump and lowering
\(\Sigma_{\mathrm{d,local}}\). Since
\(Q_{\mathrm{p}}\propto(\mathrm{St}_{\mathrm{avg}}\,
\Sigma_{\mathrm{d,local}})^{-1/2}\), both effects raise
\(Q_{\mathrm{p}}\) in the same direction, so two combinations sharing
the same \(\mathrm{St}_{\mathrm{frag}}\) need not reach the same
\(Q_{\mathrm{p}}\) value at a given time. \(\mathrm{St}_{\mathrm{frag}}\)
therefore controls the simulation outcomes to good approximation, but does not
fully reduce the two-parameter space into a single variable.

\begin{deluxetable}{lccc}
\tablecaption{Outcome of the calibration \((\alpha,\,v_{\mathrm{frag}})\)
grid for the Gaussian gap parameters \(A=2\) and \(w=2\). Bold entries
along the diagonal gave planets within \(\lesssim1\,\mathrm{Myr}\)
while keeping body counts computationally tractable.\label{tab:prelim_grid}}
\tablehead{
\colhead{$\alpha$} & \multicolumn{3}{c}{$v_{\mathrm{frag}}$} \\
\colhead{} & \colhead{$1~\mathrm{m\,s^{-1}}$} & \colhead{$3~\mathrm{m\,s^{-1}}$} & \colhead{$10~\mathrm{m\,s^{-1}}$}
}
\startdata
$10^{-4}$ & \textbf{Retained} & 1680 bodies by 0.3 Myr & Crashed ($10^4$ bodies by 30 kyr) \\
$5\times10^{-4}$ & Failed & \textbf{Retained} & 2263 bodies by 70 kyr \\
$10^{-3}$ & Failed & Failed & 1200 bodies by 0.3 Myr \\
\enddata
\end{deluxetable}

\begin{deluxetable}{lccc}
\tablecaption{$\mathrm{St}_{\mathrm{frag}}$ evaluated at
$r = 12.4\,\mathrm{au}$, for each $(\alpha,\,v_{\mathrm{frag}})$
combination in the calibration grid of Table~\ref{tab:prelim_grid}.
\label{tab:stfrag_grid}}
\tablehead{
\colhead{$\alpha$} & \multicolumn{3}{c}{$v_{\mathrm{frag}}$} \\
\colhead{} & \colhead{$1~\mathrm{m\,s^{-1}}$} & \colhead{$3~\mathrm{m\,s^{-1}}$} & \colhead{$10~\mathrm{m\,s^{-1}}$}
}
\startdata
$10^{-4}$        & \textbf{0.0148} & 0.1332 & 1.4799 \\
$5\times10^{-4}$ & 0.0030          & \textbf{0.0266} & 0.2960 \\
$10^{-3}$        & 0.0015          & 0.0133 & 0.1480 \\
\enddata
\end{deluxetable}

Configuration~1 and Configuration~2 (Table~\ref{tab:stfrag_grid}) are
each run across the full grid of substructure parameters described in
Section~\ref{ssec:setup} below.

\subsection{Numerical Setup and Parameter Space}
\label{ssec:setup}

Each simulation is run to \(t_{\mathrm{final}} = 5.0\,\mathrm{Myr}\), but
can terminate early if a body's gap-opening perturbation reaches the
grid boundary at \(r_{\mathrm{min}} = 0.9\,\mathrm{au}\), where our torque-deposition prescription can no longer be reliably evaluated. In that event, the disk model itself is not intended to apply (additional physics such
as magnetospheric truncation and star--disk interaction would need to
be included). 

Every body, regardless of mass, is removed from the $N$-body domain once it migrates inward of
$r_\mathrm{nbod}=1.47$~au (Sect.~\ref{ssec:nbody}), the radius inside which planetesimal formation does not occur by default. This is a
numerical necessity as with the boundary at the $0.9$~au inner edge of the DustPy grid, about $10\%$ of runs ended prematurely because a planet
above $\sim50\,M_\oplus$ migrated inwards and dragged its gap to the edge. Relocating the removal radius at $1.47$~au avoids the timestep collapse and
gap--boundary interactions that crash the integration and reduces failures to below $2\%$. The residual failures are runs in which
a body massive enough to carve a wide gap drags the gap's inner edge down to $r_\mathrm{min}$ before the body itself crosses
$1.47$~au.

$M_\mathrm{max}$ is the maximum mass reached by the most massive first-generation planet. This value is recorded whether that planet
is removed by inward migration or remains in the disk. Removal matters only for planets that leave the disk because their growth is no longer computed. For these planets, $M_\mathrm{max}$ is the mass at the moment of removal and is a mild lower bound if they would have kept accreting inside
$r_\mathrm{nbod}$.

Inward migration also frees pebbles and gas to accrete onto lower-mass bodies.  Thus,  after a dominant planet has been removed by inward migration, it no longer dominates the accretion of these materials which then becomes available for accretion onto the the next lower-mass group  of bodies (Sect.~\ref{ssec:growth_history}). After removal the
planet's torque is dropped from the gas evolution, so its gap and pressure bump relax viscously. The second generation is seeded by
the bump at the outer edge of a massive planet's gap, which forms while the planet is still in the $N$-body domain, so removal does
not undo a generation already seeded. What our setup excludes is seeding by planets that would linger at $r<r_\mathrm{nbod}$, where
planetesimal formation is switched off in our framework.

As we have discussed in Sect.~\ref{ssec:frag_turb}, the maximum size (or more precisely the Stokes number) that a grain can achieve is set by the fragmentation limit, wherein grain shattering occurs when the relative collision velocity of grains in the turbulent gas exceeds a threshold for grain fracture. Table~\ref{tab:stfrag_grid} summarizes the values of the global disk turbulence and grain fragility retained for the two configurations used in each simulation.

Configuration~1 describes a dynamically quiet disk in which grains fragment
at low collision speeds, restricting pebbles to small Stokes numbers.
Configuration~2 pairs stronger turbulence with more resilient grains,
allowing dust to grow to larger Stokes numbers before fragmenting. Each
configuration is run across a grid of substructure parameters:

\begin{itemize}
\item \textbf{Gap amplitude (\(A\))}: 1.0, 1.5, 2.0, 2.5, 3.0, 3.5, 4.0
\item \textbf{Gap width (\(w\))}: 1.0, 1.5, 2.0, 2.5, 3.0, 3.5, 4.0 in units of gas scale
heights,
\end{itemize}

\noindent
giving a \(7\times7 = 49\)-point grid per disk configuration, or 98 unique
parameter sets in total. Each set is simulated 4 times to account for the stochasticity inherent to the probabilistic planetesimal
formation framework and the associated \(N\)-body dynamics. Where particular combinations of the amplitude (\(A\)) and width parameter (\(w\)) did not initially produce any run that lasted at least 1.5 Myr (the minimum duration for a run to be considered in our analyses), we repeated the simulations to get at least two runs that reached the 1.5 Myr mark.

\section{Results}
\label{sec:results}

\subsection{A Minimum Amplitude Threshold for Planet Formation}
\label{ssec:amplitude_threshold}

The primary diagnostic we focus on throughout this section is the
maximum single planet mass in the first generation, which we
regard as the best measure of formation efficiency for a given
set of disk conditions. Unless otherwise stated, all quantitative
results (medians, scatter statistics, and trend fits) are computed
from simulations that ran for at least 1.5~Myr and produced at least
one planet, following the minimum-duration criterion established in
Section~\ref{sec:method}.

A key qualitative distinction between Configuration~1 and
Configuration~2 (Table~\ref{tab:stfrag_grid}) emerges once the full
\((A,w)\) grid is examined. In Configuration~2, all 28 runs at
\(A = 1.0\) fail to form any planet, and even at \(A = 1.5\), 8 out of
28 runs produce no planet within the simulation duration. A too
shallow gap thus produces a pressure bump does not
satisfy the two conditions required for planetesimal formation
(Section~\ref{ssec:plts_formation}). Configuration~2 therefore
demands a minimum gap amplitude before planet formation becomes
possible, with consistent formation only achieved for \(A \geq 2.0\).

This higher threshold is not simply a consequence of Configuration~2's
higher fragmentation Stokes number, \(\mathrm{St}_{\mathrm{frag},2}\approx0.0266\).
Taken on its own, a larger \(\mathrm{St}_{\mathrm{frag}}\) permits a
larger mass-averaged Stokes number \(\mathrm{St}_{\mathrm{avg}}\), which
eases both conditions: it lowers \(Q_{\mathrm{p}}\) directly
(Equation~\ref{eq:Qp}), and, through the settling-stirring balance of
Equation~\ref{eq:Hd}, it thins the dust scale height
\(H_{\mathrm{d}}\), concentrating solids into a denser midplane layer
and pushing the local dust-to-gas density ratio toward the threshold. If
\(\mathrm{St}_{\mathrm{frag}}\) were the only variable,
Configuration~2 should therefore trigger planetesimal formation more easily than Configuration~1, not less.

Instead, the higher amplitude threshold for Configuration~2 is due to its correspondingly higher \(\alpha\), which opposes both conditions
independently of \(\mathrm{St}_{\mathrm{frag}}\). Radially, a higher
\(\alpha\) enhances the dust's radial diffusivity, smooths out the
concentration of solids at the pressure bump and suppresses \(\Sigma_{\mathrm{d,local}}\), which raises \(Q_{\mathrm{p}}\)
(Section~\ref{ssec:plts_formation}). Vertically, the same higher \(\alpha\)
thickens the dust scale height via Equation~\ref{eq:Hd}, dilutes the
midplane density for a given surface density and pushes the local
dust-to-gas density ratio away from the threshold required for collapse. Both
effects counteract the advantage
Configuration~2 gains from its larger \(\mathrm{St}_{\mathrm{frag}}\),
so that a deeper gap and consequently a more massive accumulation of solids is needed to compensate.

Strictly speaking, \(\alpha\)'s role in Equation~\ref{eq:Hd} is not fully
separable from \(\mathrm{St}_{\mathrm{frag}}\): since
\(\mathrm{St}_{\mathrm{frag}} \propto v_{\mathrm{frag}}^2/\alpha\)
(Equation~\ref{eq:Stfrag}), a higher \(\alpha\) alone would also lower
\(\mathrm{St}_{\mathrm{frag}}\), thickening \(H_{\mathrm{d}}\). However, in Configuration~2 we raised \(v_{\mathrm{frag}}\) alongside \(\alpha\) such that \(\mathrm{St}_{\mathrm{frag},2}\) exceeds
\(\mathrm{St}_{\mathrm{frag},1}\) (Section~\ref{ssec:frag_turb}). The vertical and radial
suppression of the dust-to-gas ratio in Configuration~2 therefore
arises from \(\alpha\)'s direct role in Equation~\ref{eq:Hd} and in the
radial diffusivity.

In Configuration~1, by contrast, non-forming runs are confined to the
shallowest and widest configurations: all 4 runs at \(A = 1.0\),
\(w = 3.5\) and all 4 runs at \(A = 1.0\), \(w = 4.0\) produce no
planet, while all other parameter combinations yield at least one
planet-forming run. Configuration~1's lower \(\alpha\) weakens both
the radial diffusive smoothing and the vertical stirring that oppose
collapse, allowing planetesimal formation to proceed across almost the
full explored range of gap amplitudes and widths despite its lower
\(\mathrm{St}_{\mathrm{frag}}\).

\subsection{Achieving the Planetesimal-Formation Thresholds}
\label{ssec:si_trigger}

Before examining the growth of the
first generation of planets (Section~\ref{ssec:dust_trap_growth}), it is
useful to show explicitly how a simulation evolves from the first
snapshot of the imposed gap to the point where the planetesimal-formation
criteria are satisfied. 

\begin{figure*}[t]
\centering
\begin{subfigure}[t]{0.45\textwidth}
    (a)\par\vspace{2pt}
    \includegraphics[width=\linewidth]{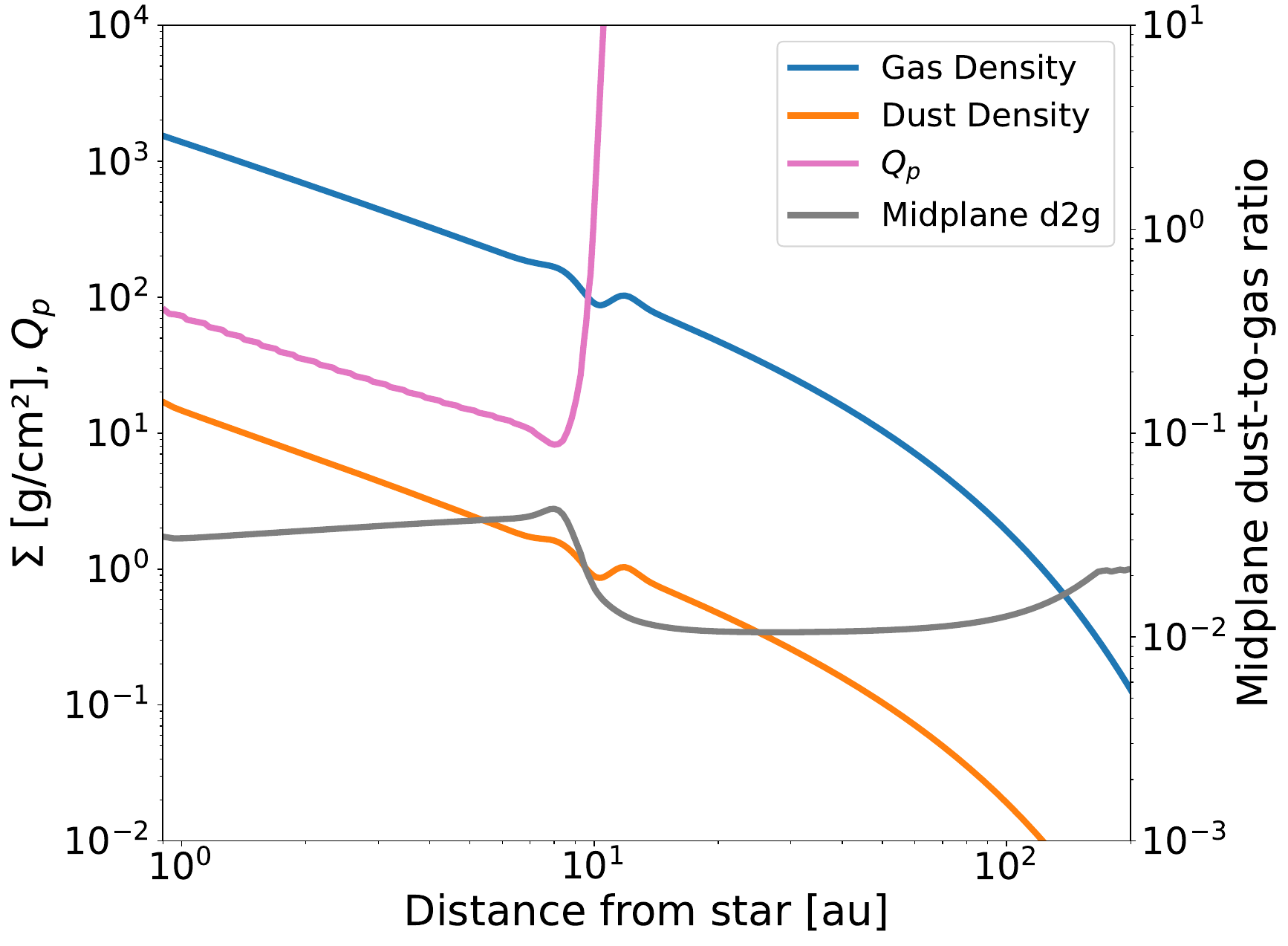}
    \label{fig:qp_trigger_a}
\end{subfigure}\hfill
\begin{subfigure}[t]{0.45\textwidth}
    (b)\par\vspace{2pt}
    \includegraphics[width=\linewidth]{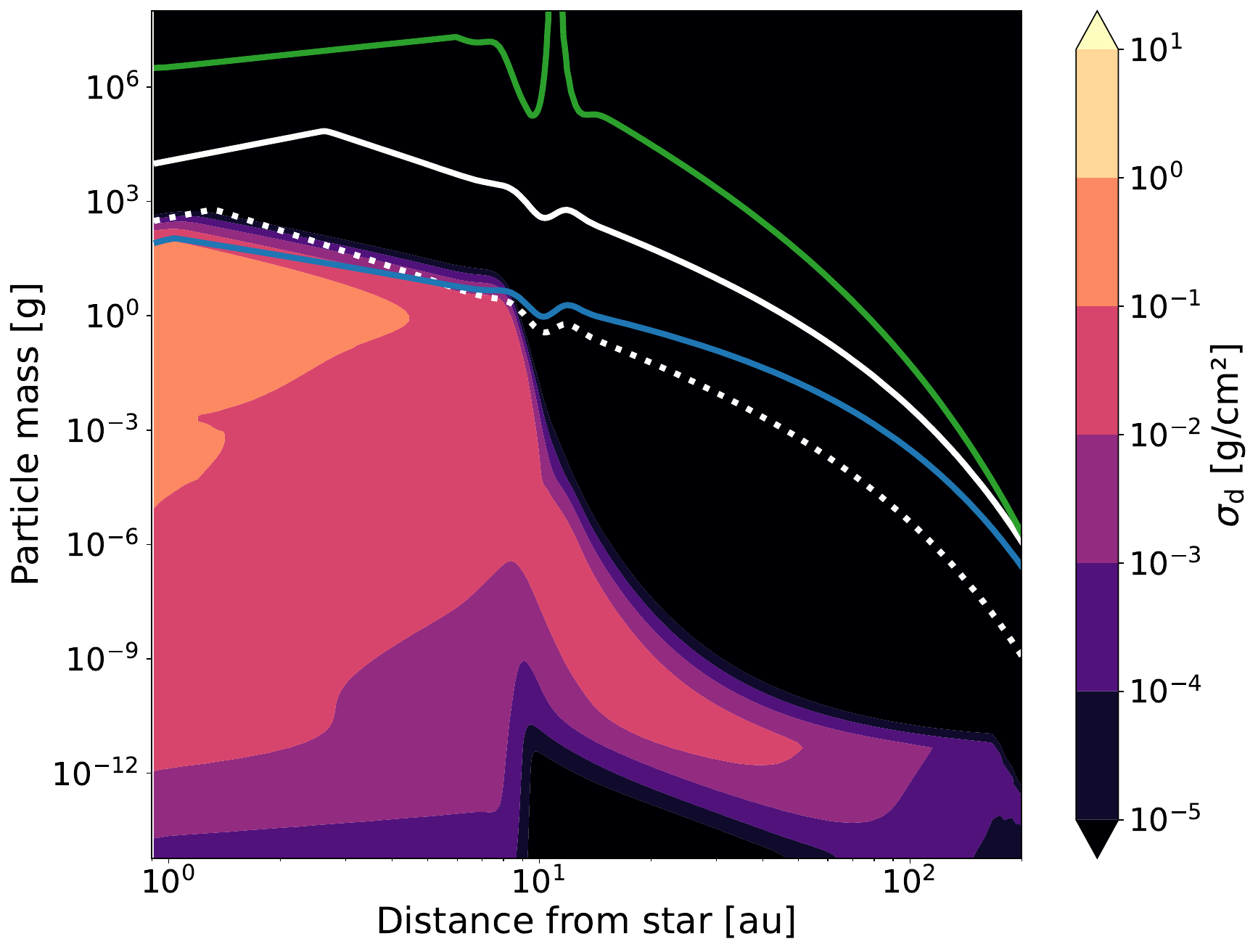}
    \label{fig:qp_trigger_b}
\end{subfigure}

\vspace{0.5em}

\begin{subfigure}[t]{0.45\textwidth}
    (c)\par\vspace{2pt}
    \includegraphics[width=\linewidth]{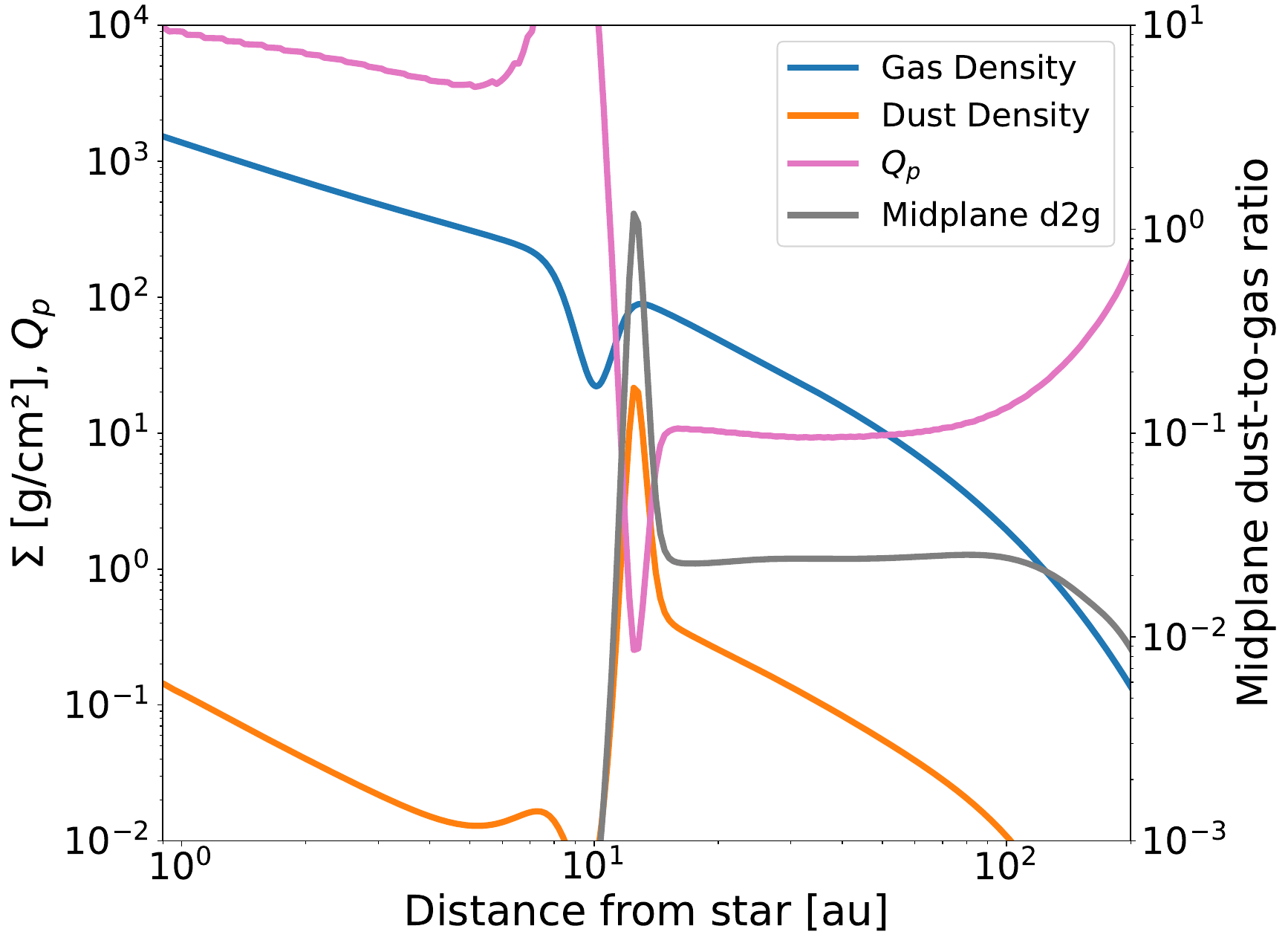}
    \label{fig:qp_trigger_c}
\end{subfigure}

\caption{Evolution of the disk from the first snapshot of the imposed gap
to the epoch at which the streaming-instability threshold is first
satisfied, for Configuration~1 (\(A=2\), \(w=2\)). (a) Surface
density and \(Q_{\mathrm{p}}\) at the first snapshot at which
the Gaussian gap is imposed by torque deposition
(Section~\ref{sssec:torque}). Gas surface density (blue), dust surface
density (orange), and \(Q_{\mathrm{p}}\) (pink) are plotted on the left
axis; the midplane dust-to-gas ratio (grey) is plotted on the right
axis. (b) Dust distribution at the same initial snapshot as
panel~(a), showing the midplane dust density \(\sigma_{\mathrm{d}}\) as
a function of distance from the star and particle mass
\(m_{\mathrm{d}}\). White curves: \(\mathrm{St}=0.1\) (solid) and
\(0.01\) (dotted); green and blue curves: drift and fragmentation
limits. (c) As panel~(a), but at \(t=0.69\,\mathrm{Myr}\), the
epoch at which the first Generation-1 planetesimals form.}
\label{fig:qp_trigger}
\end{figure*}

Figure~\ref{fig:qp_trigger}
illustrates this sequence for the representative case \(A=2\), \(w=2\) in
Configuration~1. In the first snapshot of torque deposition (panels a--b), the gap has
only just begun to form as a dip near \(10\,\mathrm{au}\), and
neither of the two conditions required for planetesimal formation are met: \(Q_{\mathrm{p}}\) remains well above unity everywhere and the midplane dust-to-gas ratio is well below unity
(panel~a); and the dust distribution remains close to its unperturbed radial profile (panel~b). As the simulation proceeds, solids drift inward and accumulate at the pressure maximum until, by \(t=0.69\,\mathrm{Myr}\)
(panel c), the midplane dust-to-gas ratio has risen to above unity at the pressure maximum while \(Q_{\mathrm{p}}\) has fallen below unity, simultaneously satisfying both conditions. This is the moment at which the activation function \(\mathcal{P}_{\mathrm{pf}}\) (Equation~\ref{eq:Ppf}) turns on and dust begins to be converted into planetesimals at the rate \(\zeta\).

\subsection{Dust Trapping and the Growth of the First Generation of Planets}
\label{ssec:dust_trap_growth}

\begin{figure*}
\centering
\begin{subfigure}[t]{0.47\textwidth}
    (a)\par\vspace{2pt}
    \includegraphics[width=\textwidth]{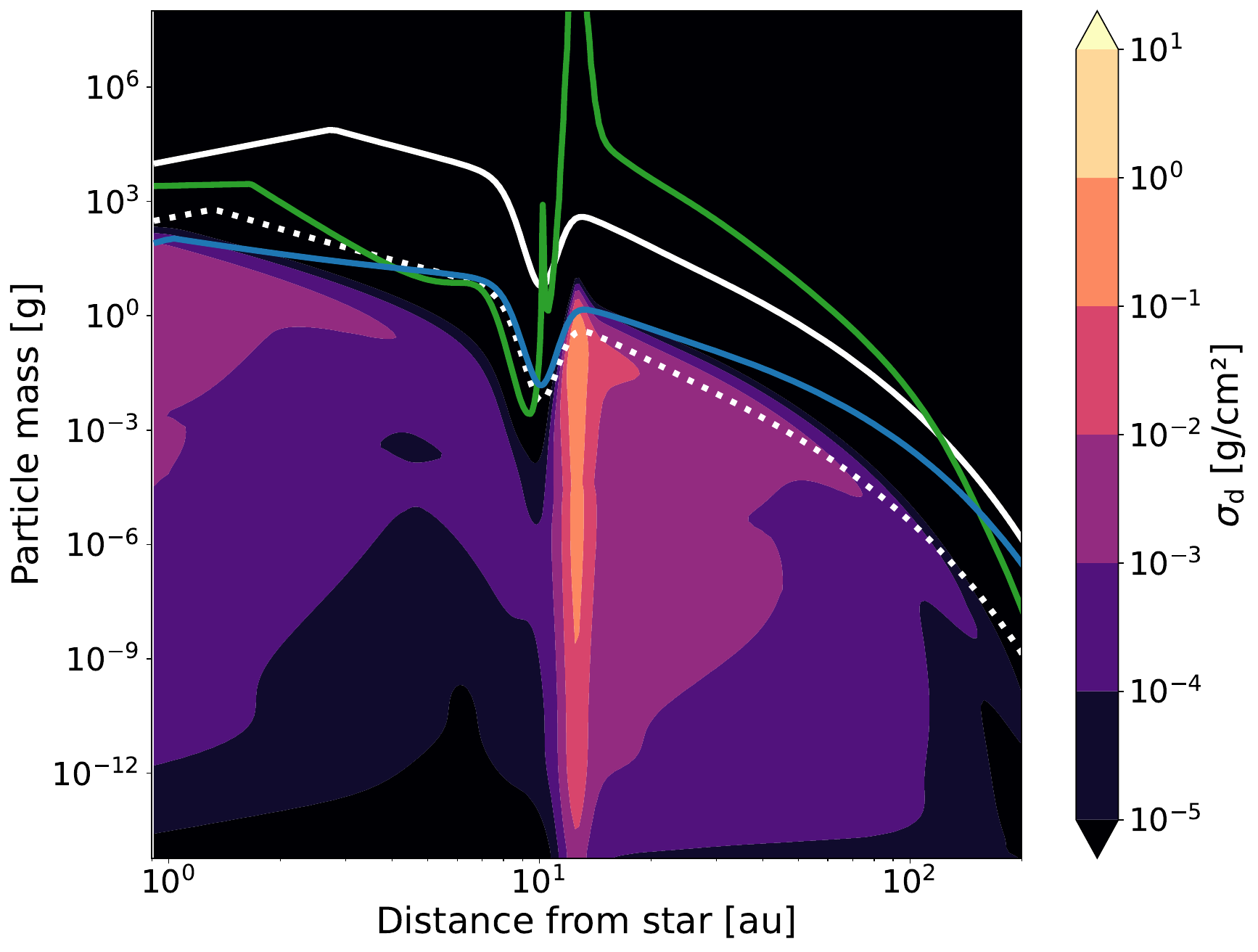}
    \label{fig:onset_a}
\end{subfigure}\hfill
\begin{subfigure}[t]{0.47\textwidth}
    (b)\par\vspace{2pt}
    \includegraphics[width=\textwidth]{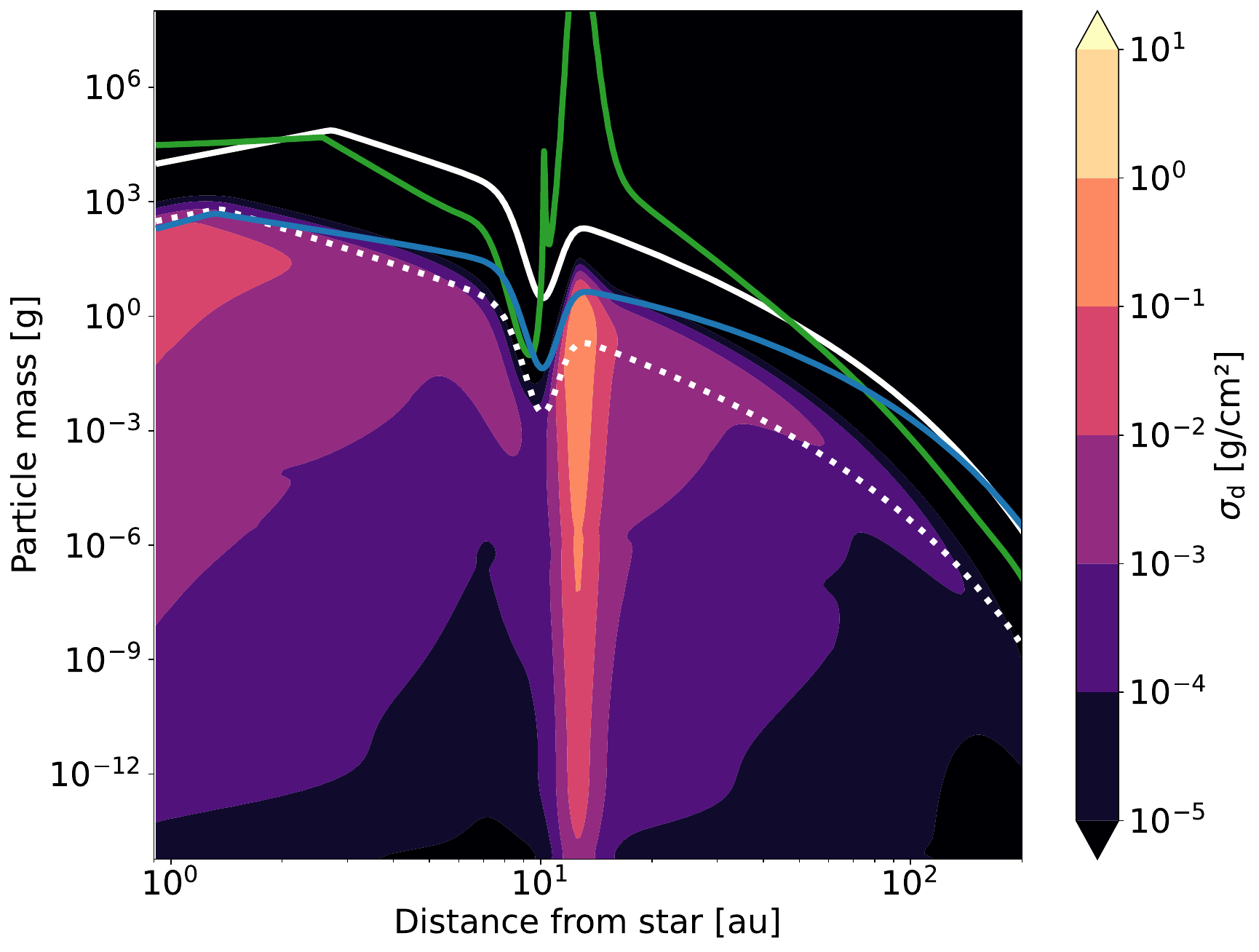}
    \label{fig:onset_b}
\end{subfigure}

\vspace{1em}

\begin{subfigure}[t]{0.47\textwidth}
    (c)\par\vspace{2pt}
    \includegraphics[width=\textwidth]{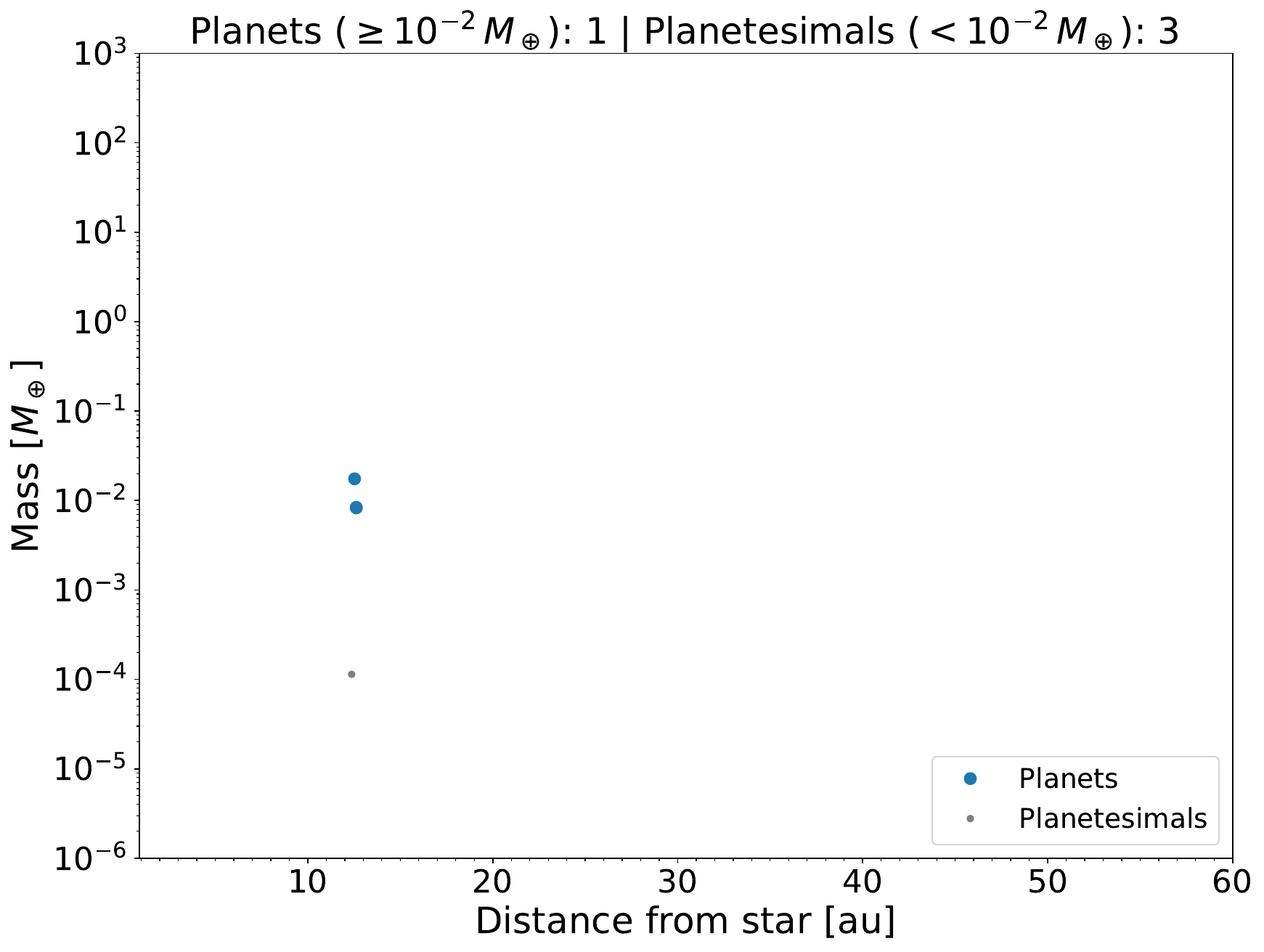}
    \label{fig:onset_c}
\end{subfigure}\hfill
\begin{subfigure}[t]{0.47\textwidth}
    (d)\par\vspace{2pt}
    \includegraphics[width=\textwidth]{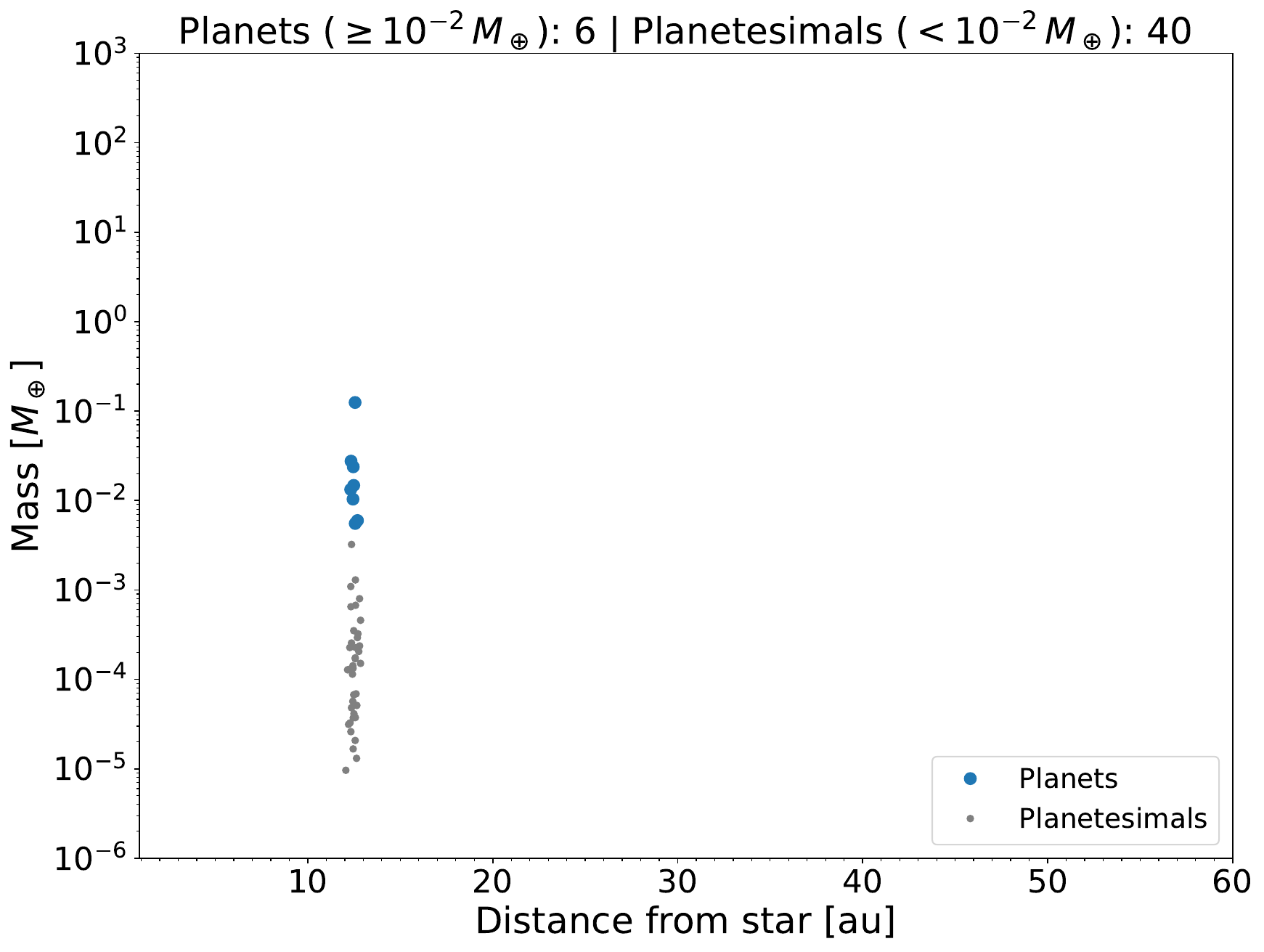}
    \label{fig:onset_d}
\end{subfigure}

\caption{Dust distribution and body population at the onset of planetesimal
formation, for Configuration~1 (left) and Configuration~2 (right), for \(A=2\), \(w=2\). (a) Midplane dust density \(\sigma_{\mathrm{d}}\) for Configuration~1, as a function of distance
from the star and particle mass \(m_{\mathrm{d}}\). White curves show the particle mass corresponding to Stokes number \(\mathrm{St}=0.1\) (solid)
and \(0.01\) (dotted); the green and blue curves show the drift and fragmentation limits, respectively. (b) Same as (a), but for Configuration~2.
(c) Body population at the same epoch as panel (a), showing mass (left axis) and radius (right axis) against distance from the star. (d) Same as (c), but for Configuration~2.}
\label{fig:dust_growth_onset}
\end{figure*}

The imposed gap traps drifting solids at its outer pressure maximum, and it is this dust concentration that triggers
planetesimal formation. Figure~\ref{fig:dust_growth_onset} compares this process in Configuration~1 versus Configuration~2 at the moment when the first planetesimals appear in the representative case \(A=2\), \(w=2\). In both configurations, the trap sits near 12.4~au, and the dust mass there is limited by fragmentation rather than by radial drift. There, the pressure bump
suppresses drift enough that grains continue to collide and coalesce until fragmentation limits the maximum grain size.

A key quantitative difference between the two configurations is the total dust mass accumulated in the trap immediately before planetesimal formation is triggered.
\footnote{This quantity, denoted \(M_{\mathrm{trap,1}}\), is computed as follows. The formation time of the first Generation-1 planetesimal, \(t_{\mathrm{form}}\), is identified
from the SyMBAp output as the moment its mass first crosses \(10^{-6}\,M_\oplus\). The DustPy snapshot immediately preceding \(t_{\mathrm{form}}\) is then selected, and the pressure bump is located
and integrated at that timestep: starting from the bump centre, the dust surface density profile is traced outward in both directions until it
falls to 10~per~cent of its peak value, and the dust mass enclosed within these boundaries is summed. \(M_{\mathrm{trap,1}}\) therefore represents
the fully loaded mass of the pressure bump at the instant just before it collapses to form the first generation of planetesimals.}
In Configuration~1, this trapped dust mass at the onset of planetesimal
formation is \(66.6\,M_\oplus\), reached at \(t=0.69\,\mathrm{Myr}\) with a bump width of \(3.14\,H_{\mathrm{g}}\). However, in Configuration~2 the trapped dust mass
reaches \(99.9\,M_\oplus\) at \(t=0.64\,\mathrm{Myr}\), with a bump width
of \(4.55\,H_{\mathrm{g}}\) --- 1.5 times larger in trapped mass. This
difference is consistent with the turbulence-driven suppression of dust concentration discussed in Section~\ref{ssec:amplitude_threshold}, where
Configuration~2's higher gap-amplitude threshold could not be
explained by \(\mathrm{St}_{\mathrm{frag}}\) alone. We have not,
however, decomposed the trapped-mass difference into separate
contributions from \(\alpha\) and \(\mathrm{St}_{\mathrm{frag}}\), nor
explored this comparison across the full \((A,w)\) grid. Rather, we present this single \(A=2\), \(w=2\) case as illustrative rather than as an
independent confirmation of that mechanism. Furthermore, the two
configurations reach different bump widths at trigger
(\(3.14\,H_{\mathrm{g}}\) versus \(4.55\,H_{\mathrm{g}}\)) despite
sharing the same imposed target profile. Thus, part of the larger trapped
mass in Configuration~2 may reflect a wider trapping region rather
than a higher peak concentration threshold alone.

The trapped mass alone does not explain the difference in the number of bodies as is summarized in the results shown in Table~\ref{tab:onset_comparison}. There we see that Configuration~2 holds only a factor of \(1.5\) more dust mass in the
trap than Configuration~1 prior to planetesimal formation, yet it begins with \(N=46\) bodies
compared to \(N=4\), a factor of \(\approx11\). The grains in the Configuration~2 trap are also larger:
the mean Stokes number in the bump region is \(\mathrm{St}_{\mathrm{avg}}\approx6.0\times10^{-3}\),
a factor of \(\approx2.2\) above the Configuration~1 value (\(2.7\times10^{-3}\)). Both values lie below the fragmentation limit
\(\mathrm{St}_{\mathrm{frag}}\), which is expected when taking an average over the whole bump. Configuration~2 therefore
has both more dust and larger particles, two factors that favour planetesimal formation. Their product,
\(\approx3.3\), is well below the factor of \(\approx11\) in the number of bodies.  Thus, neither the trapped mass nor the average Stokes number provide an explanation for the large difference in the number of bodies produced.  This confirms that the 
response of planetesimal formation to these quantities is strongly nonlinear.

\begin{table*}[t]
\centering
\caption{Comparison of the dust trap and first-generation bodies in Configurations~1 and 2 for
\(A=2\), \(w=2\). The upper block is evaluated at the onset of planetesimal formation (the
snapshot immediately preceding \(t_{\mathrm{form}}\)); the lower block at the epoch of maximum
first-generation body count. \(\mathrm{St}_{\mathrm{avg}}\) is the dust-mass-averaged Stokes
number of the particle size distribution at each radius, averaged over all cells of the bump
region used for \(M_{\mathrm{trap,1}}\). The last column is Configuration~2
divided by Configuration~1.}
\label{tab:onset_comparison}
\begin{tabular*}{\textwidth}{@{\extracolsep{\fill}}lccc}
\hline\hline
Quantity & Config.~1 & Config.~2 & Ratio (2/1) \\
\hline
\multicolumn{4}{l}{\textit{At onset of planetesimal formation}} \\
Time \(t_{\mathrm{form}}\) (Myr)                         & 0.69 & 0.64 & 0.93 \\
Trapped dust mass \(M_{\mathrm{trap,1}}\) (\(M_\oplus\))  & 66.6 & 99.9 & 1.5 \\
Bump width (\(H_{\mathrm g}\))                            & 3.14 & 4.55 & 1.4 \\
\(\mathrm{St}_{\mathrm{avg}}\)                            & \(2.7\times10^{-3}\) & \(6.0\times10^{-3}\) & 2.2 \\
\(\mathrm{St}_{\mathrm{frag}}\)                           & 0.0148 & 0.0266 & 1.8 \\
Number of bodies \(N\)                                   & 4 & 46 & 11.5 \\
\hline
\multicolumn{4}{l}{\textit{At maximum first-generation body count}} \\
Time (Myr)                                               & 0.84 & 0.73 & 0.87 \\
Number of bodies \(N\)                                   & 17 & 68 & 4.0 \\
\hline\hline
\end{tabular*}
\end{table*}

\begin{figure*}
\centering
\begin{subfigure}[t]{0.47\textwidth}
    (a)\par\vspace{2pt}
    \includegraphics[width=\textwidth]{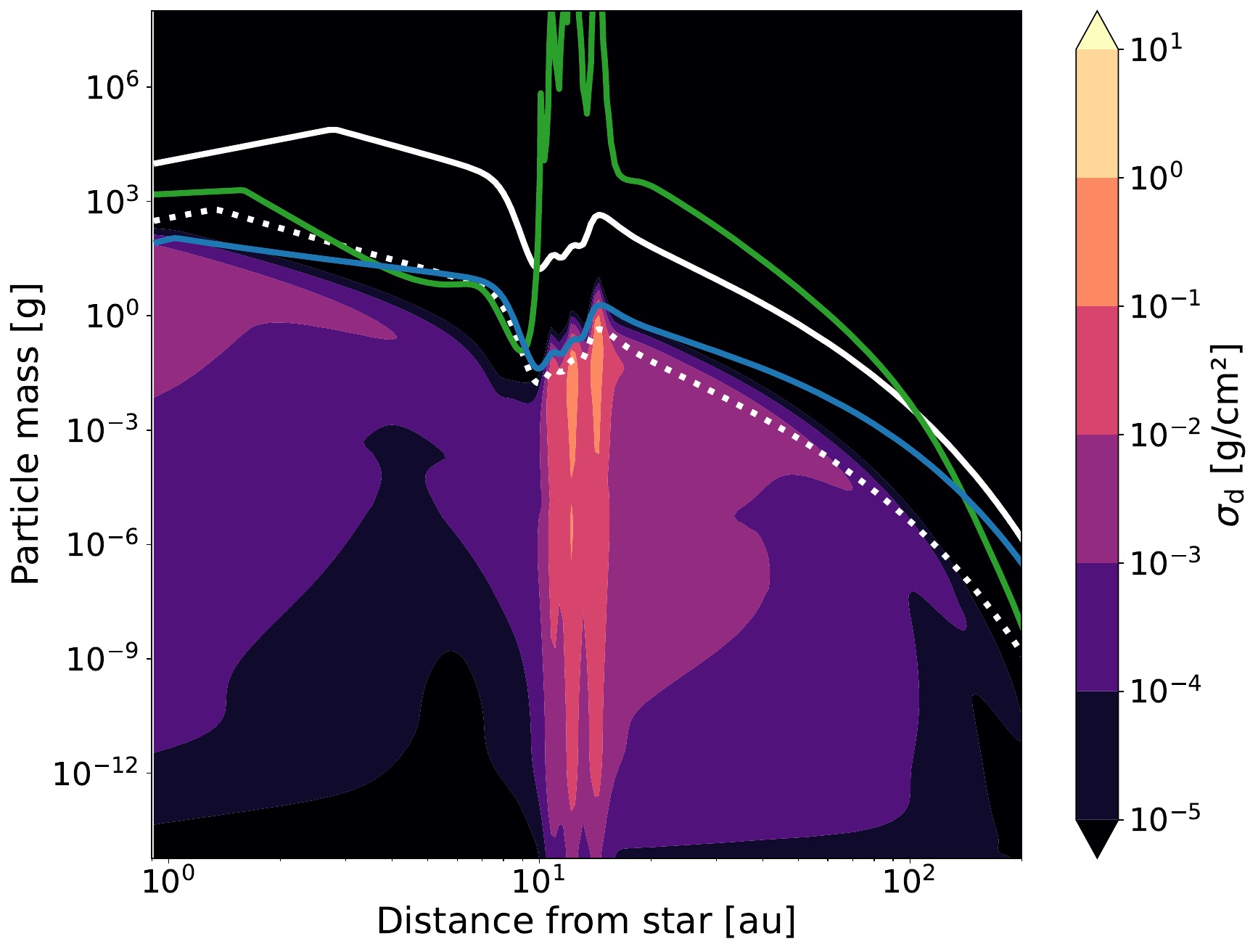}
    \label{fig:maxbodies_a}
\end{subfigure}\hfill
\begin{subfigure}[t]{0.47\textwidth}
    (b)\par\vspace{2pt}
    \includegraphics[width=\textwidth]{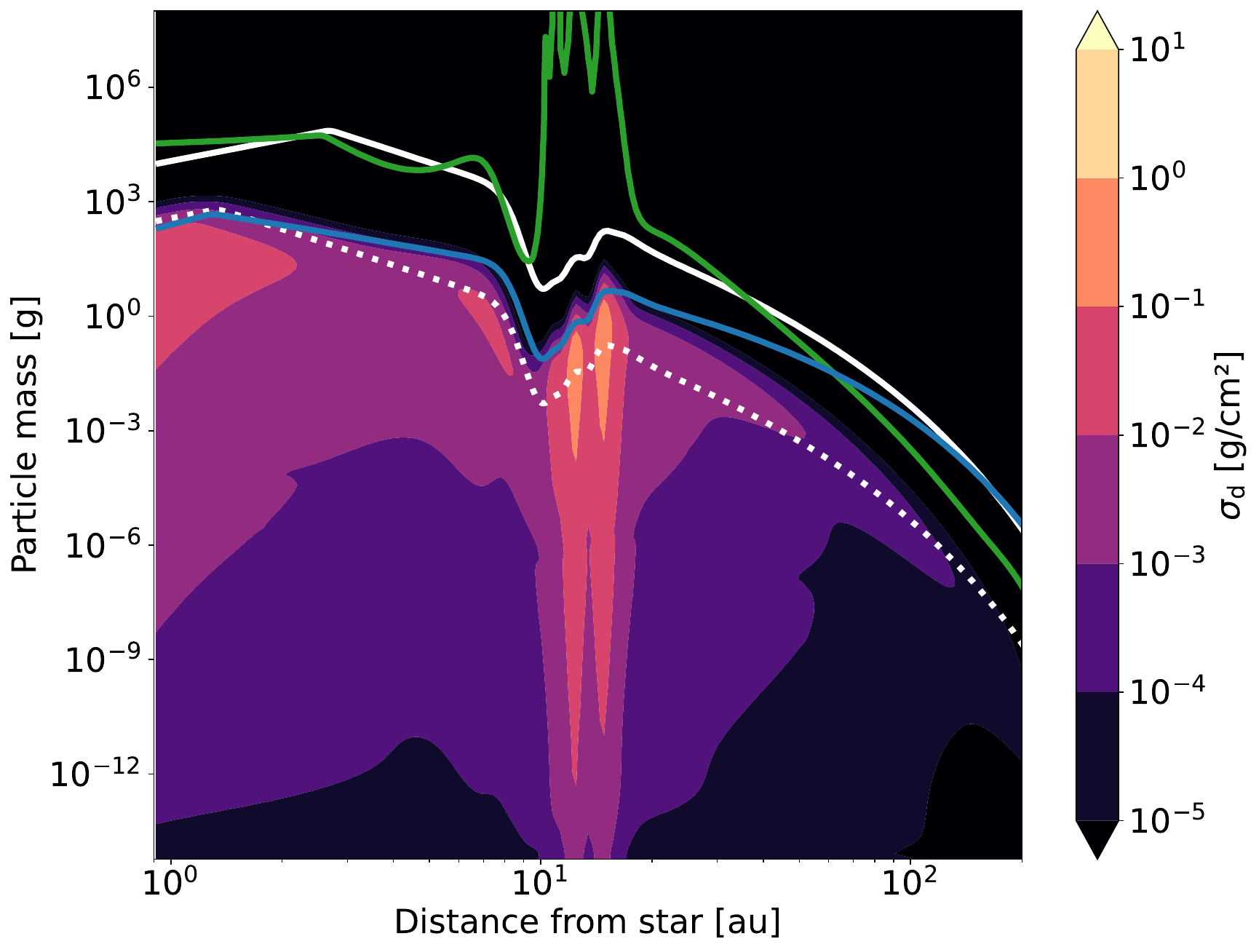}
    \label{fig:maxbodies_b}
\end{subfigure}

\vspace{1em}

\begin{subfigure}[t]{0.47\textwidth}
    (c)\par\vspace{2pt}
    \includegraphics[width=\textwidth]{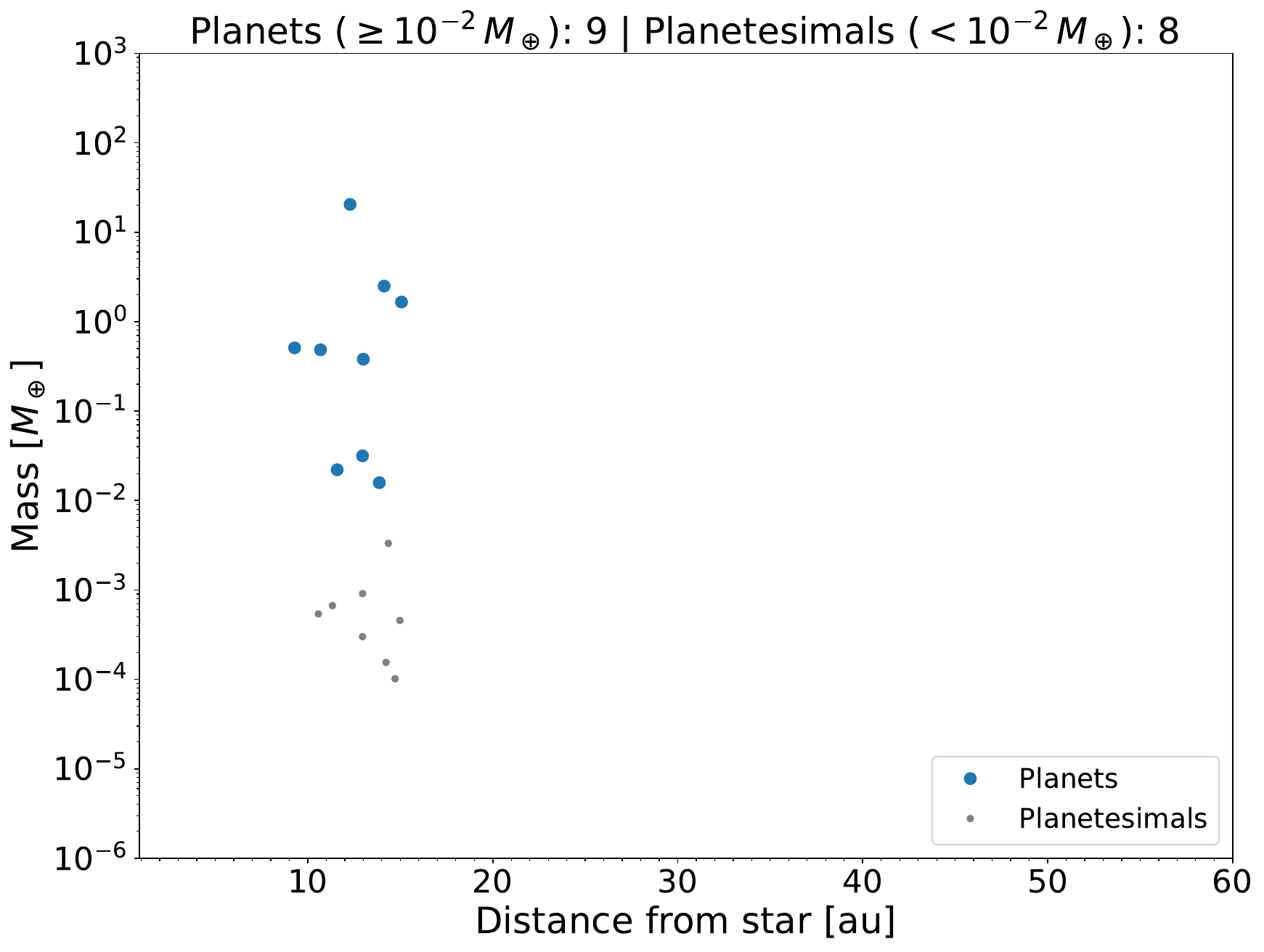}
    \label{fig:maxbodies_c}
\end{subfigure}\hfill
\begin{subfigure}[t]{0.47\textwidth}
    (d)\par\vspace{2pt}
    \includegraphics[width=\textwidth]{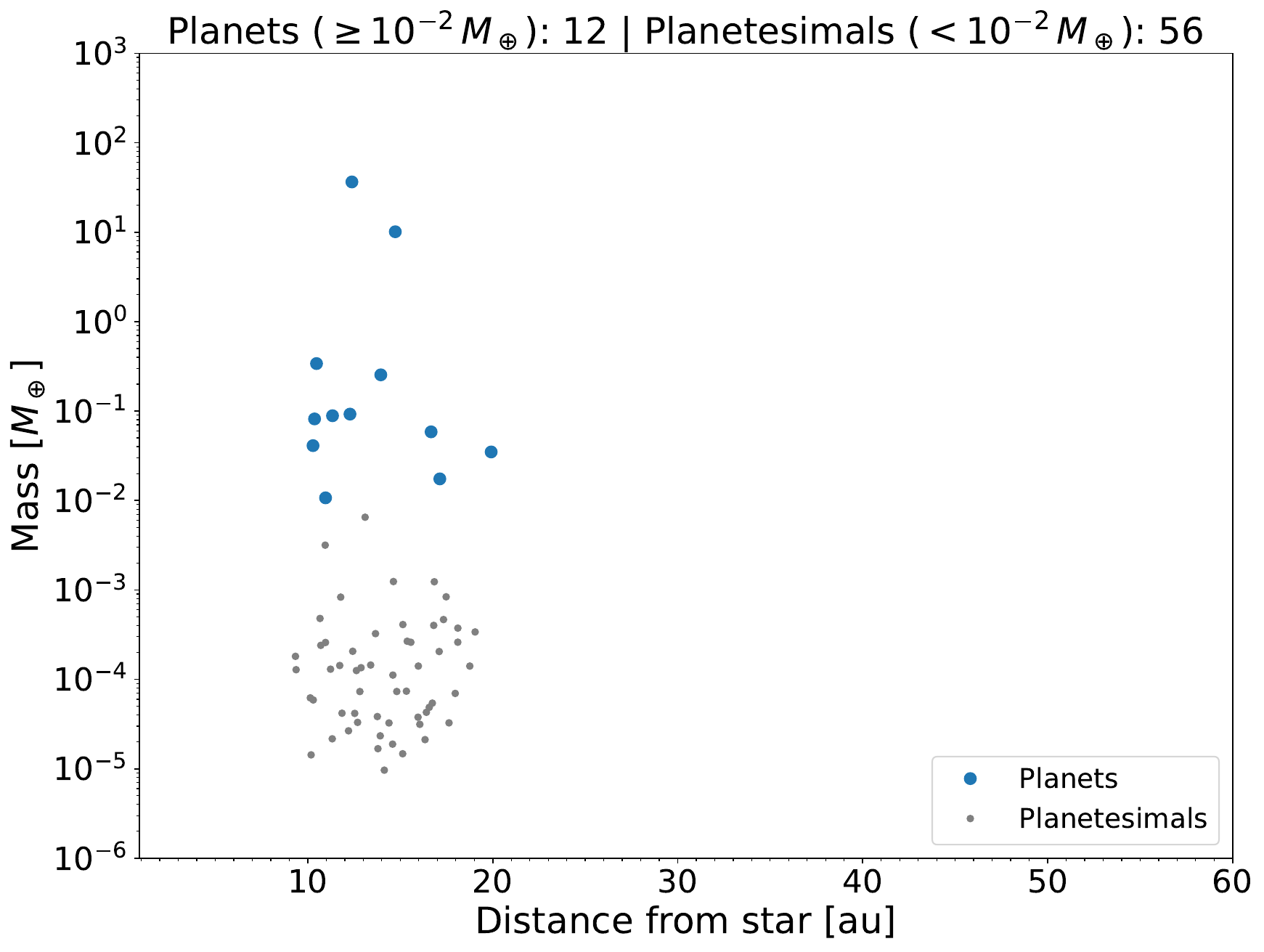}
    \label{fig:maxbodies_d}
\end{subfigure}

\caption{Dust distribution and body population at the epoch of maximum
first-generation body count, for Configuration~1 (left) and
Configuration~2 (right), \(A=2\), \(w=2\). Curve and colour conventions
are as in Figure~\ref{fig:dust_growth_onset}. (a) Configuration~1. (b)
Same as (a), but for Configuration~2. (c) Body population at the same epoch
as panel (a). (d) Same as (c), but for Configuration~2.}
\label{fig:dust_growth_maxbodies}
\end{figure*}

Figure~\ref{fig:dust_growth_maxbodies} presents similar diagnostics as in Figure~\ref{fig:dust_growth_onset} but applied to the later epoch when each configuration reaches the maximum number of first-generation bodies (planets plus planetesimals). By this point, the dust reservoir near the trap
has been substantially depleted in both cases. The solids are converted into planetesimals and consumed by ongoing accretion. In Configuration~1
(at \(t=0.84\,\mathrm{Myr}\)), the dust reservoir near the trap is more depleted and the distribution broader than at the onset of planetesimal formation, reflecting conversion of the initial \(66.6\,M_\oplus\) reservoir into planetesimals and planets. In Configuration~2 (at \(t=0.73\,\mathrm{Myr}\)), the same depletion is present, but starting from an initial reservoir of \(99.9\,M_\oplus\), the trap remains more diffuse and complete depletion is delayed, again reflecting Configuration~2's higher \(\alpha\).

The two configurations diverge markedly in
their outcomes. Configuration~1 grew its \(66.6\,M_\oplus\) initial reservoir
into a population of \(N=17\) bodies, while Configuration~2 grew its larger \(99.9\,M_\oplus\) initial reservoir into a substantially larger population of \(N=68\) bodies. Despite this larger population, the greater initial mass supply in Configuration~2 is not simply divided among more, smaller bodies. Section~\ref{ssec:second_gen} shows that both the maximum single-planet mass and the cumulative first-generation planetary mass are, in fact, roughly a factor of two higher in Configuration~2 than in Configuration~1 for the same gap geometry.

\subsection{Growth History}
\label{ssec:growth_history}

Having examined the state of the disk and the body population at two fixed epochs (the onset of planetesimal formation and the epoch of
maximum first-generation body count), it is useful to now look at the full time evolution of every individual body, from its formation to its eventual fate. 

\begin{figure*}
\centering
\begin{subfigure}[t]{0.49\textwidth}
    (a)\par\vspace{2pt}
    \includegraphics[width=\textwidth]{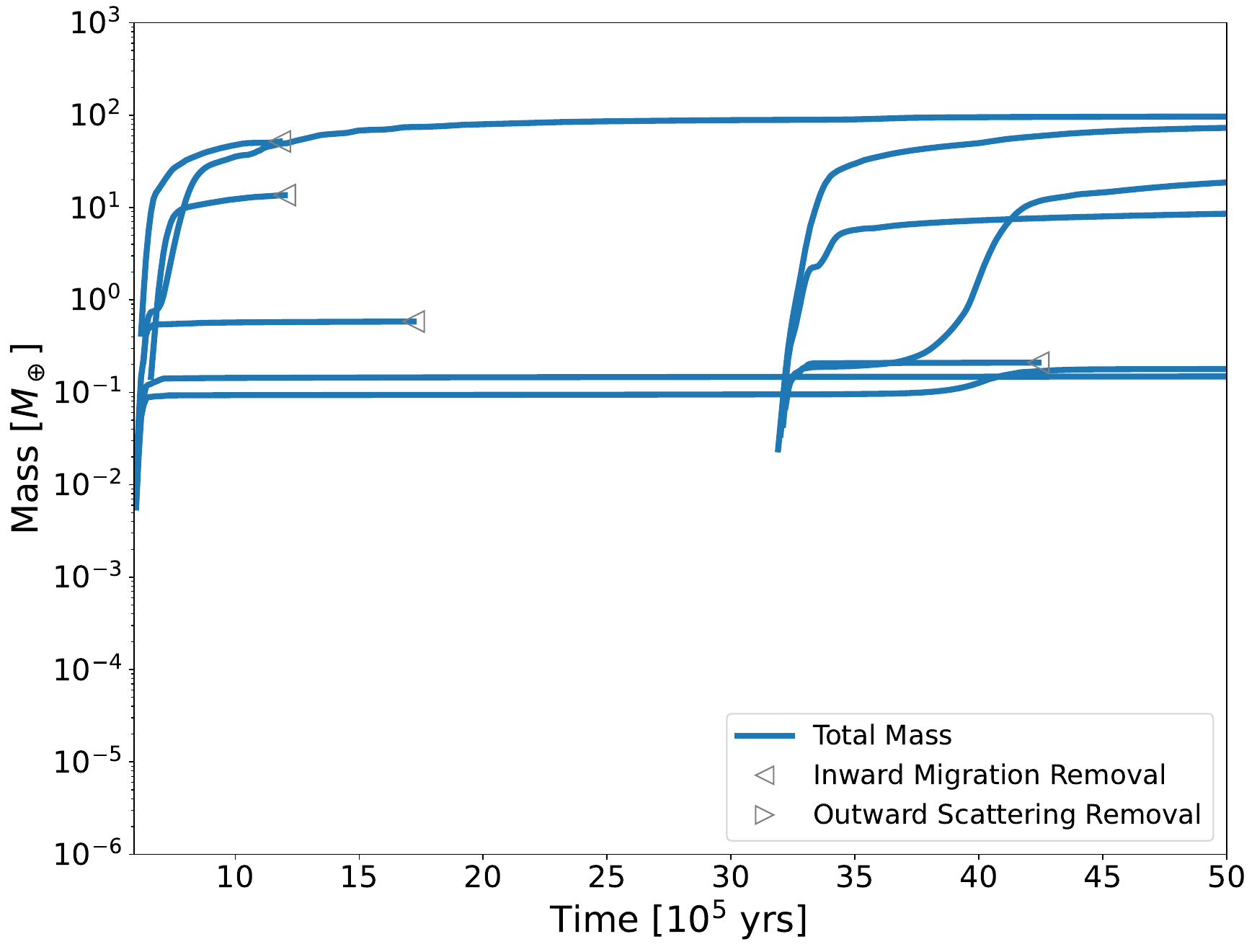}
    \label{fig:growth_history_low}
\end{subfigure}\hfill
\begin{subfigure}[t]{0.49\textwidth}
    (b)\par\vspace{2pt}
    \includegraphics[width=\textwidth]{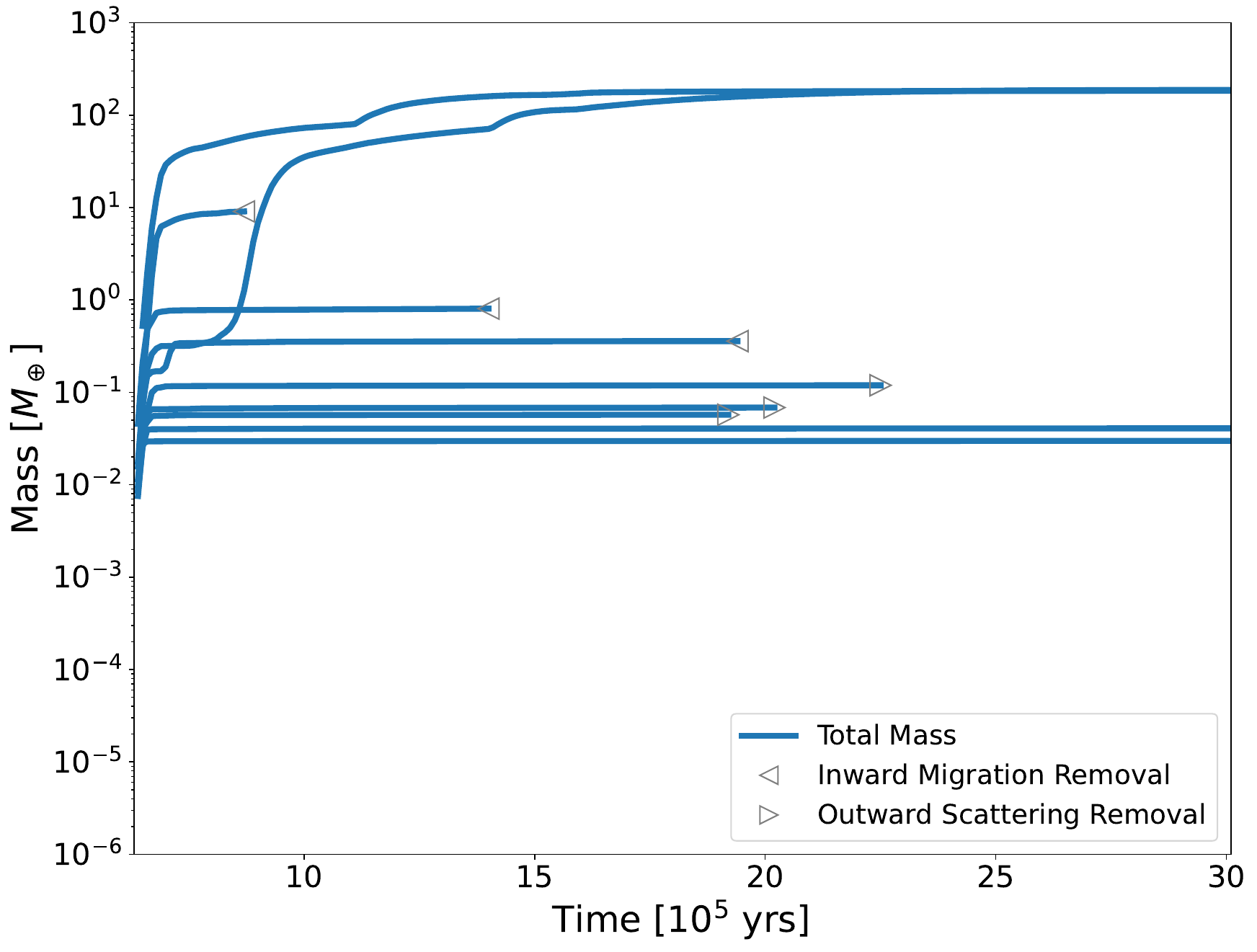}
    \label{fig:growth_history_high}
\end{subfigure}

\caption{Growth histories of the 10 most massive bodies for the representative
case \(A=2\), \(w=2\), comparing Configuration~1 (panel a) showing two generations and
Configuration~2 (panel b) showing one generation. For each body, the blue line shows the
total mass (pebbles and gas accretion). Left-pointing grey triangles
(\(\triangleleft\)) mark bodies removed after migrating inward past
\(r=1.47\,\mathrm{au}\); right-pointing grey triangles
(\(\triangleright\)) mark bodies dynamically scattered outward across
the outer boundary and lost from the simulation (see text for the
distinction between single-body removal and gap-driven crash
termination). Animations of the gas and dust surface densities and
bodies evolution are available online as Movie~2 (two-generation case, panel~a)
and Movie~1 (single-generation case, panel~b).}
\label{fig:growth_history}
\end{figure*}

Figure~\ref{fig:growth_history} shows these growth
tracks for the representative case \(A=2\), \(w=2\), comparing Configuration~1 (panel a) and Configuration~2 (panel b) over the full simulation duration (see the supplementary video Movie~2 and Movie~1 for the spatial and dynamical evolution of the bodies in panels a and b, respectively). Panel a of Figure~\ref{fig:growth_history} illustrates the
second-generation formation pattern: a first
generation of bodies spawns from the initial trapped dust
reservoir, a small number of these bodies pull ahead of the rest through
pebble accretion and mergers, and, once massive enough, one or more of
them triggers a second episode of planetesimal formation as it opens its
own gap and creates a pressure maximum further out. In Configuration~1
(Figure~\ref{fig:growth_history}a), this sequence is visible as two
distinct bursts of rapidly rising tracks, the first beginning at
\(t\approx0.59\,\mathrm{Myr}\) and the second at \(t\approx3.19\,\mathrm{Myr}\),
each corresponding to a distinct episode of dust trapping and planetesimal
formation. Configuration~2
(Figure~\ref{fig:growth_history}b), on the other hand, shows only a single generation for this particular realization, consistent with the much lower incidence of second-generation formation in the high-turbulence case reported in Section~\ref{ssec:second_gen}. The surviving bodies also reach systematically higher masses than their counterparts in Configuration~1, reflecting the larger trapped dust reservoir and larger first-generation planet masses discussed in Section~\ref{ssec:dust_trap_growth}.  Also, a larger fraction of the non-surviving population in this realization is lost through outward
scattering rather than inward removal.

\begin{figure}
\centering
\includegraphics[width=0.49\textwidth]{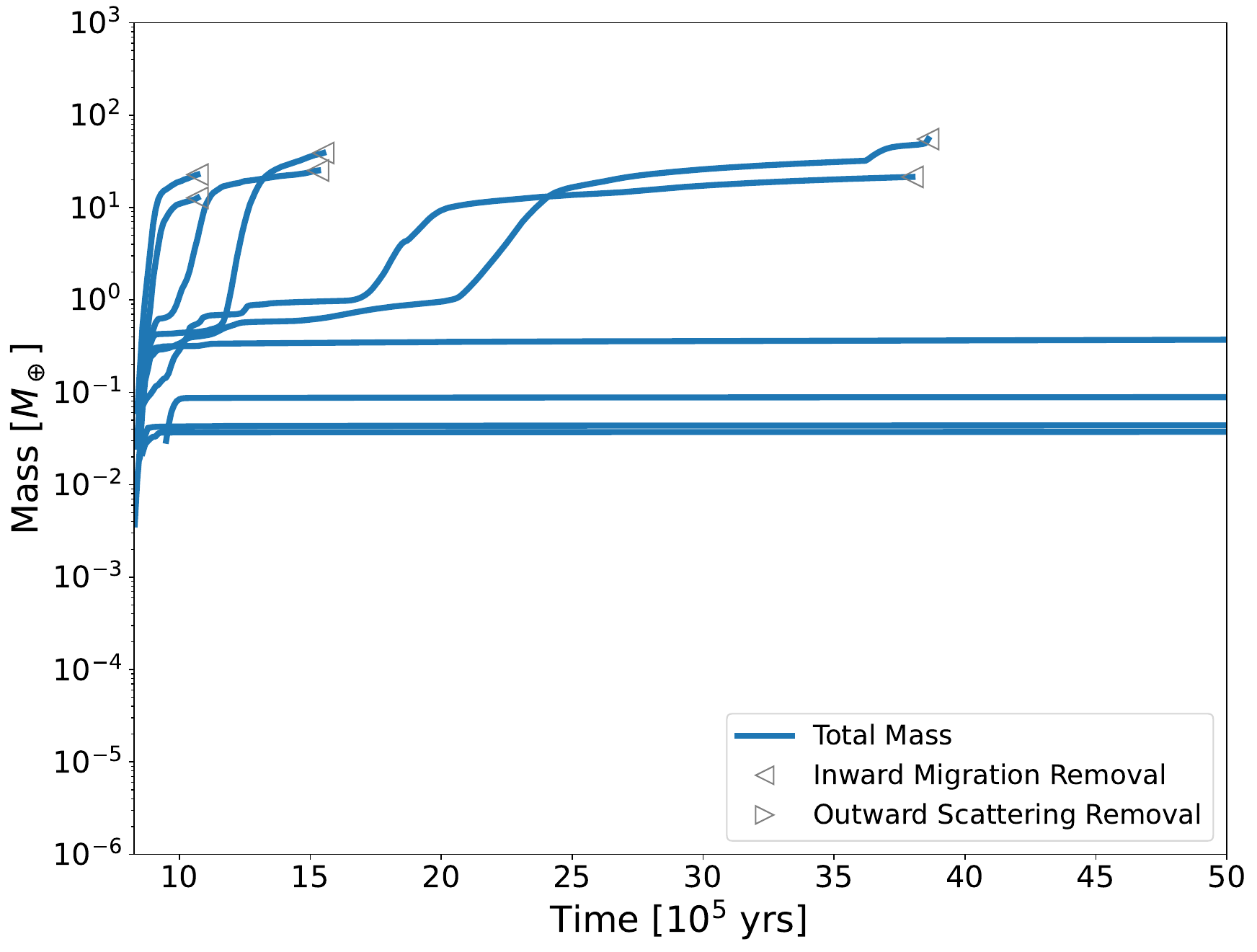}
\caption{Growth history for a single realisation with \(A=2\), \(w=3\)
in Configuration~1, illustrating the cycle
discussed in the text. Line, colour, and marker conventions are as in
Figure~\ref{fig:growth_history}.}
\label{fig:growth_history_starve}
\end{figure}

The removal of the most massive inward-migrating bodies can actively reshape the subsequent
growth of the surviving population. Figure~\ref{fig:growth_history_starve}
illustrates this for a run with \(A=2\), \(w=3\) in
Configuration~1. Early on, a pair of bodies grow to dominate the local
pebble and gas supply, effectively starving the remaining planetesimals
and smaller embryos, whose tracks remain flat at low mass while the
dominant pair rises steeply. Once each member of this dominant pair
migrates inward far enough to be removed at \(r=1.47\,\mathrm{au}\)
(left-pointing grey triangles), the pebble and gas reservoir they had
been monopolizing are suddenly freed. A second pair of previously
starved bodies then takes advantage of this newly available supply,
accretes rapidly, and rises to take the place of the first pair at the
top of the mass distribution, before migrating inward and being removed
in turn. The cycle repeats a second time within
the plotted duration, producing the staggered sequence of rising tracks
visible in the figure.   This shows that the competition for pebbles and
gas among first-generation bodies, and the eventual removal of the
temporary winners of that competition, are directly related: the inward migration that removes the most successful bodies is what allows
the next group of bodies to grow in their place.

\subsection{Eccentricity}
\label{ssec:eccentricity}

Beyond the growth tracks discussed in Section~\ref{ssec:growth_history},
the orbital eccentricity provides another way to characterize the
dynamical state of the population of bodies.

\begin{figure}
\centering
\includegraphics[width=0.50\textwidth]{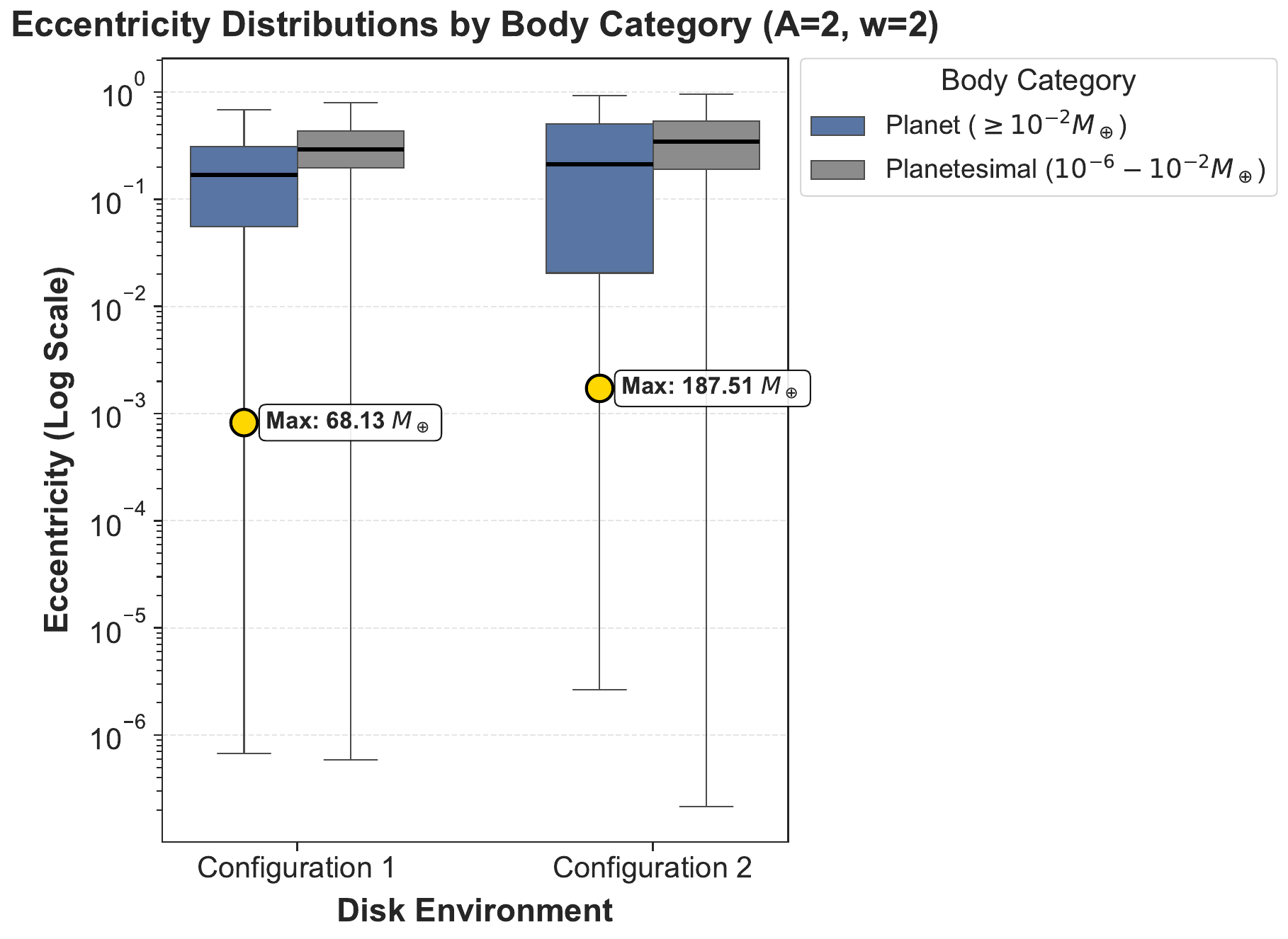}
\caption{Eccentricity distributions by body category for the fiducial
case \(A=2\), \(w=2\), comparing Configuration~1 and
Configuration~2, computed over the first-generation
simulation lifetime only. Boxes show the interquartile range with the
median marked by a solid black line; whiskers show the full range of
the data. The yellow circle in each panel represents the single most massive first-generation planet in that configuration.}
\label{fig:eccentricity_boxplot}
\end{figure}

Figure~\ref{fig:eccentricity_boxplot}
presents the statistics of the orbital eccentricity for the fiducial
case \(A=2\), \(w=2\) in each configuration. Importantly, we restrict
this analysis to the first generation of bodies only. This gives a
robust picture of the dynamical state within a single, well-defined
generation, distinguishing bodies that have settled into calmer,
near-circular orbits from those still being actively stirred. We split
the tracked bodies into planets (\(\geq10^{-2}\,M_\oplus\)) and
planetesimals (\(10^{-6}\text{--}10^{-2}\,M_\oplus\)), comparing
Configuration~1 and Configuration~2 environments, and additionally mark
the single most massive planet in each configuration
(\(68.13\,M_\oplus\) in Configuration~1 and \(187.51\,M_\oplus\) in
Configuration~2) to make explicit how far the leading body's
eccentricity sits below the bulk of its own mass category.

The lower-mass planetesimals have a
noticeably higher median eccentricity than the planets in both regimes
(see Table~\ref{tab:eccentricity}):
\(e\approx0.293\) versus \(e\approx0.168\) in Configuration~1, and
\(e\approx0.345\) versus \(e\approx0.212\) in Configuration~2. This
difference likely reflects two compounding effects rather than a single
mechanism. First, gas damping scales strongly with body mass, so once a
body grows large enough to interact strongly with the surrounding gas,
this damping is effective at driving its orbit toward lower
eccentricity, while the much smaller planetesimals do not benefit from
this damping to the same degree. Second, and plausibly the dominant
effect for the planetesimal population specifically, the growing
first-generation planets gravitationally stir and scatter their
smaller neighbours. As the leading bodies accrete mass, close
encounters and secular perturbations excite the random velocities of
nearby planetesimals and drive a fraction of them outward into wider,
more eccentric orbits. Meanwhile, the massive planets themselves --- aided
by dynamical friction and strong gas damping --- remain comparatively
stationary and dynamically cold \citep{eriksson2021aa}.

\begin{table*}[t]
\centering
\caption{Median eccentricity and interquartile range (IQR) by body
category and disk environment, computed over the first-generation
simulation lifetime for the fiducial case \(A=2\), \(w=2\).}
\label{tab:eccentricity}
\begin{tabular*}{\textwidth}{@{\extracolsep{\fill}}lcccc}
\hline\hline
 & \multicolumn{2}{c}{Planet (\(\geq 10^{-2}\,M_\oplus\))} &
   \multicolumn{2}{c}{Planetesimal (\(10^{-6}\text{--}10^{-2}\,M_\oplus\))} \\
Configuration & Median & IQR & Median & IQR \\
\hline
Configuration~1 & \(0.168\) & \(0.252\) & \(0.293\) & \(0.238\) \\
Configuration~2 & \(0.212\) & \(0.483\) & \(0.345\) & \(0.348\) \\
\hline\hline
\end{tabular*}
\end{table*}

Comparing the two configurations, the median eccentricities for both mass
groups are consistently higher in Configuration~2 than in
Configuration~1 (Table~\ref{tab:eccentricity},
Figure~\ref{fig:eccentricity_boxplot}). Configuration~2's higher
\(\alpha\) plausibly contributes directly, since turbulent gas motions
stir embedded bodies stochastically even as gas drag, dynamical
friction, and gas-planet interactions act to damp them back down.
\(\alpha\) may also contribute indirectly: Configuration~2 produces
systematically more massive first-generation planets than
Configuration~1 through the same trapped-mass mechanism identified in
Section~\ref{ssec:dust_trap_growth}, and a more massive perturber
drives correspondingly stronger gravitational stirring of its
surrounding planetesimals. These two channels are not mutually
exclusive, and disentangling how much of the elevated Configuration~2
eccentricities is due to direct turbulent stirring versus indirect,
planet-mass-driven scattering is difficult from this comparison alone.
In our simulations, planetesimals migrate to larger orbital radii as
the leading planets grow, while the planets themselves remain
relatively fixed in their orbits.

The planet population spans a wider range of eccentricities than the
planetesimal population in both configurations, as measured by the
interquartile range (IQR): \(0.252\) versus \(0.238\) in
Configuration~1, and \(0.483\) versus \(0.348\) in Configuration~2
(Table~\ref{tab:eccentricity}). This spread is only marginal in
Configuration~1 but becomes pronounced in Configuration~2, where enhanced stirring acts more unevenly across the planet population.

\begin{figure}[t]
\centering
\includegraphics[width=\columnwidth]{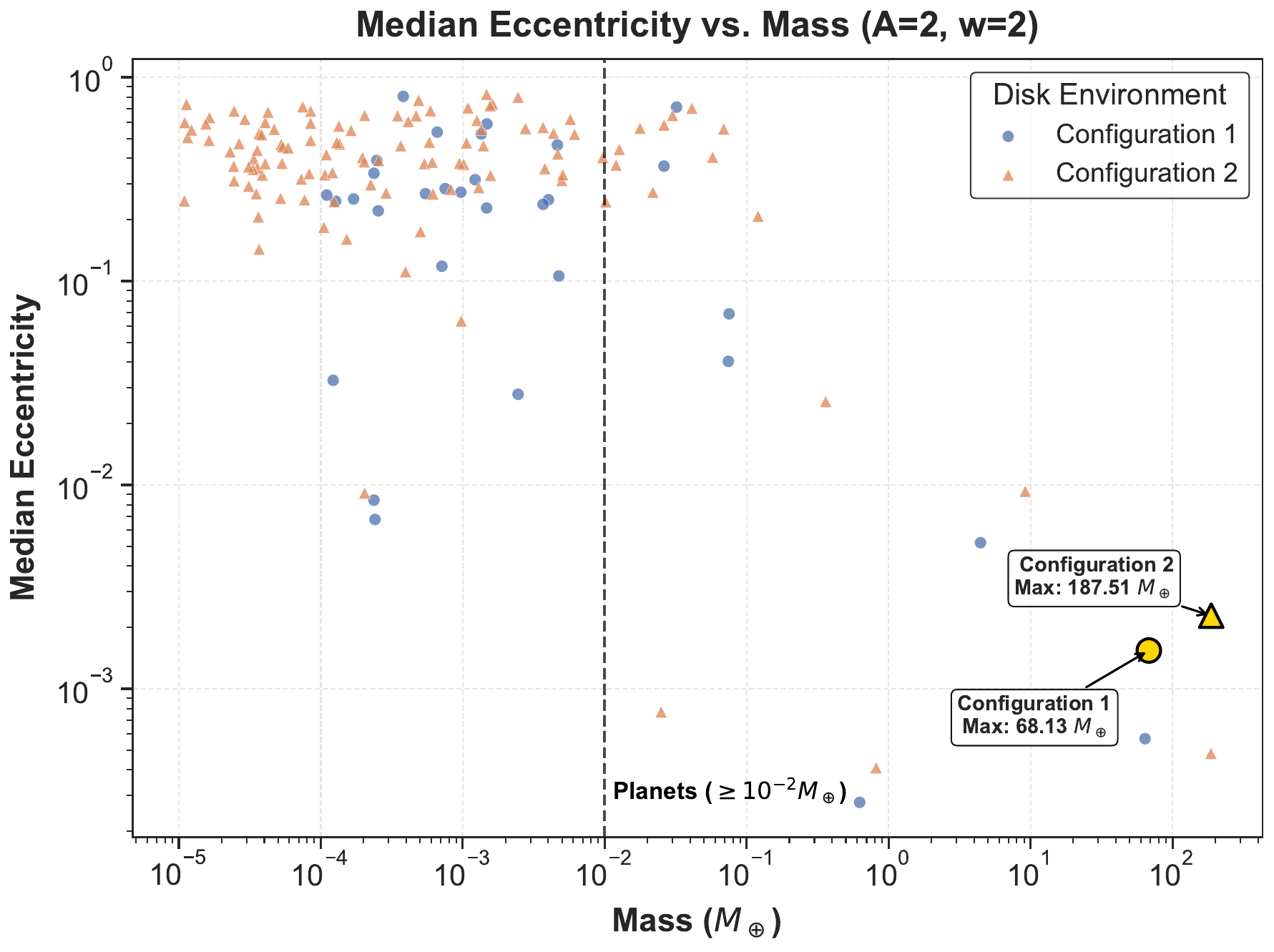}
\caption{Median eccentricity versus peak mass for each
individual first-generation body in Configuration~1 (blue
circles) and Configuration~2 (orange triangles) in one run for the fiducial case
\(A=2\), \(w=2\). The vertical dashed line marks the planet boundary
(\(10^{-2}\,M_\oplus\)), and the yellow markers highlight the most massive
first-generation planet in each configuration.}
\label{fig:eccentricity_vs_mass}
\end{figure}

Figure~\ref{fig:eccentricity_vs_mass} shows each individual first-generation body's lifetime median
eccentricity against its peak mass in one run. Unlike
Figure~\ref{fig:eccentricity_boxplot} and Table~\ref{tab:eccentricity} which group instantaneous eccentricities across all recorded timesteps and runs, this plot reduces each body's eccentricity to a single median value. Planetesimals have high median eccentricities ($e \sim 0.1\text{--}1$), whereas
the few massive planets ($\gtrsim 30\,M_\oplus$) that can open deep gaps drop to
$e \sim 10^{-3}\text{--}10^{-2}$ as gas damping and dynamical friction
circularize their orbits. In particular, the leading planets
($68.13\,M_\oplus$ in Configuration~1 and $187.51\,M_\oplus$ in
Configuration~2) maintain low median eccentricities of
$e \sim 1\text{--}2 \times 10^{-3}$, consistent with their instantaneous values in Figure~\ref{fig:eccentricity_boxplot}.

\subsection{Second-Generation Planet Formation}
\label{ssec:second_gen}

The formation of a second generation of planets as a consequence of the
formation of sufficiently massive planets in the first generation is of great
potential interest for the formation of entire planetary systems. In
the framework of \citet{lau2024aa}, a sufficiently massive
first-generation planet opens a gap whose outer edge can become a new
pressure maximum, providing a site where dust can accumulate again and
eventually trigger a second batch of planetesimal formation. Although our
emphasis in this work is in characterizing the formation of 
first-generation planets, our simulations also allow us to determine
under what conditions and how reliably this second generation forms.

Across the 196 runs in each configuration, we find that the two configurations behave
very differently. In Configuration~1, 64 runs, or
32.7~per~cent, produce two generations of planets. In Configuration~2 on the other hand,
only 15 runs, or 7.7~per~cent, have the same outcome. Neither configuration forms a third generation within the simulation time.

\begin{figure*}
\centering
\begin{subfigure}[t]{0.49\textwidth}
    (a)\par\vspace{2pt}
    \includegraphics[width=\textwidth]{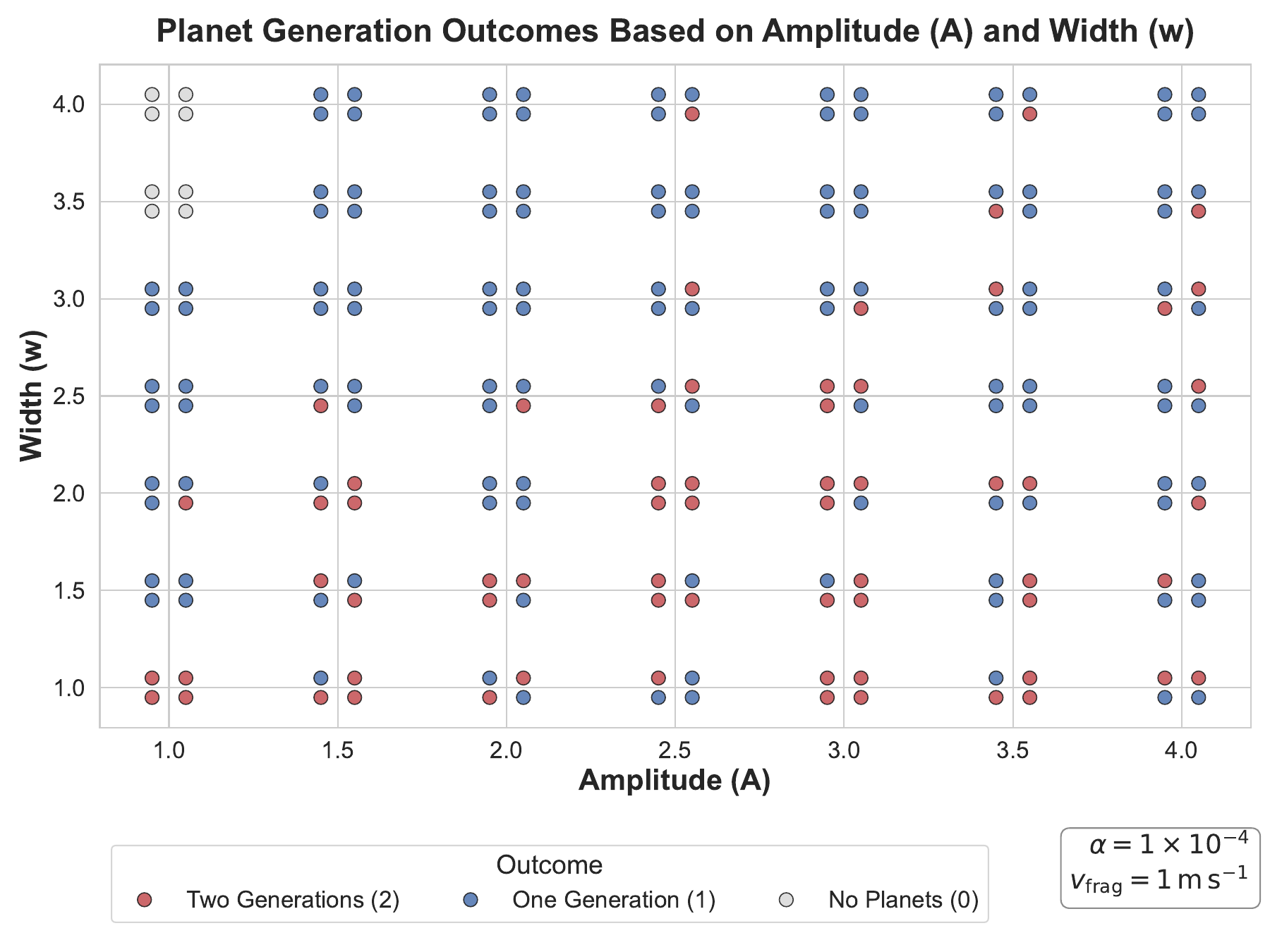}
    \label{fig:multigen_jitter_low}
\end{subfigure}\hfill
\begin{subfigure}[t]{0.49\textwidth}
    (b)\par\vspace{2pt}
    \includegraphics[width=\textwidth]{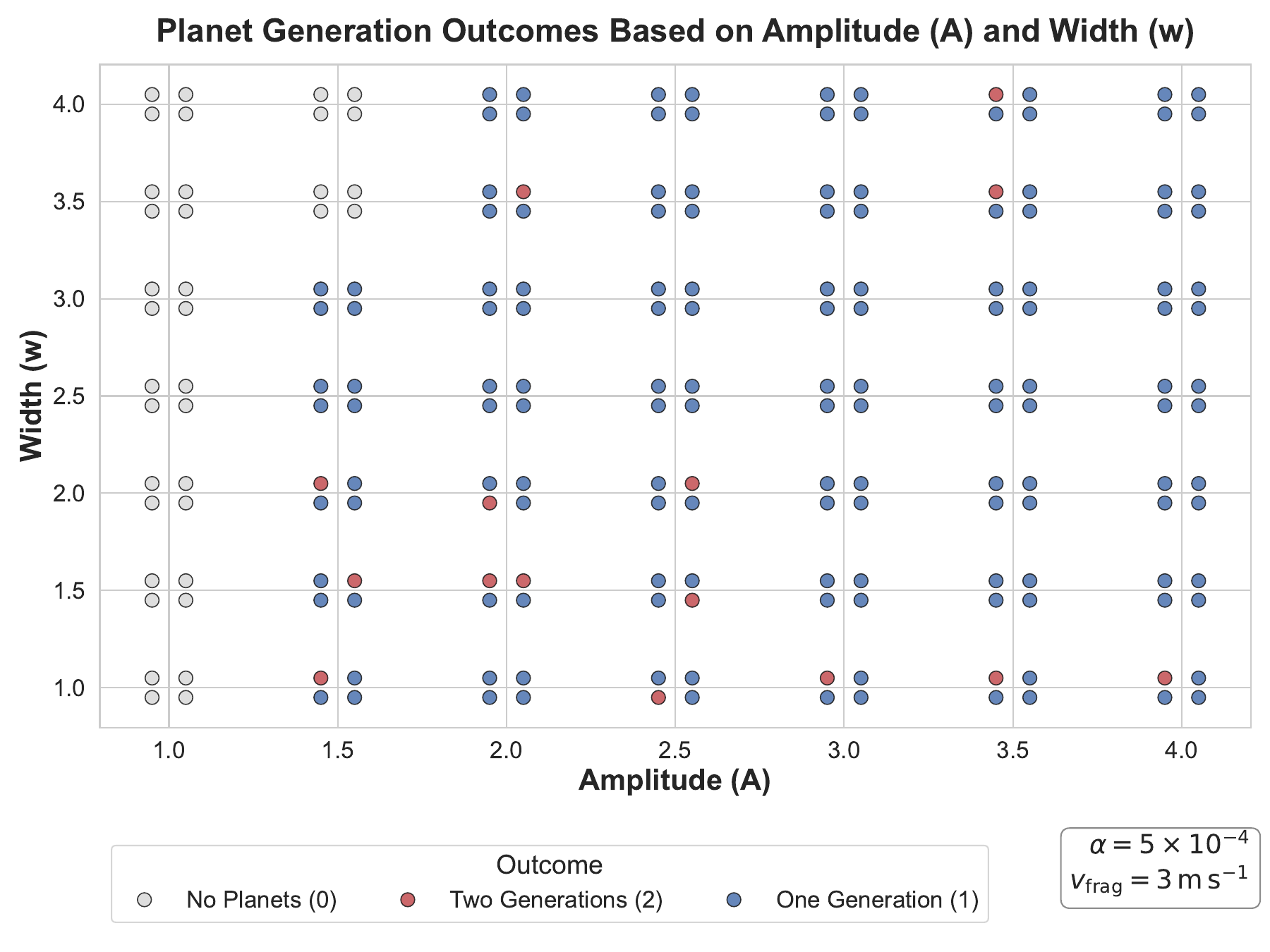}
    \label{fig:multigen_jitter_high}
\end{subfigure}

\vspace{1em}

\begin{subfigure}[t]{0.49\textwidth}
    (c)\par\vspace{2pt}
    \includegraphics[width=\textwidth]{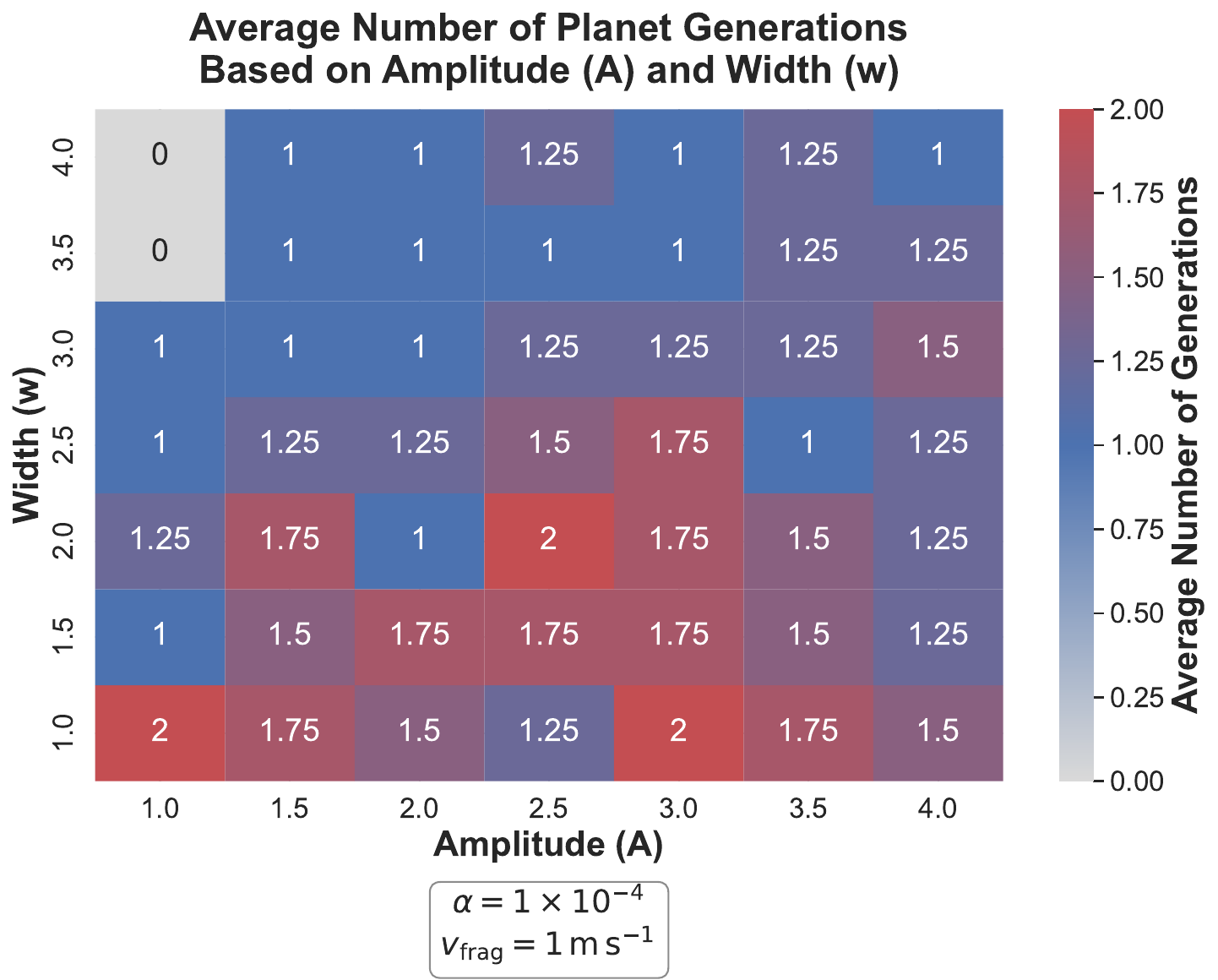}
    \label{fig:multigen_ave_low}
\end{subfigure}\hfill
\begin{subfigure}[t]{0.49\textwidth}
    (d)\par\vspace{2pt}
    \includegraphics[width=\textwidth]{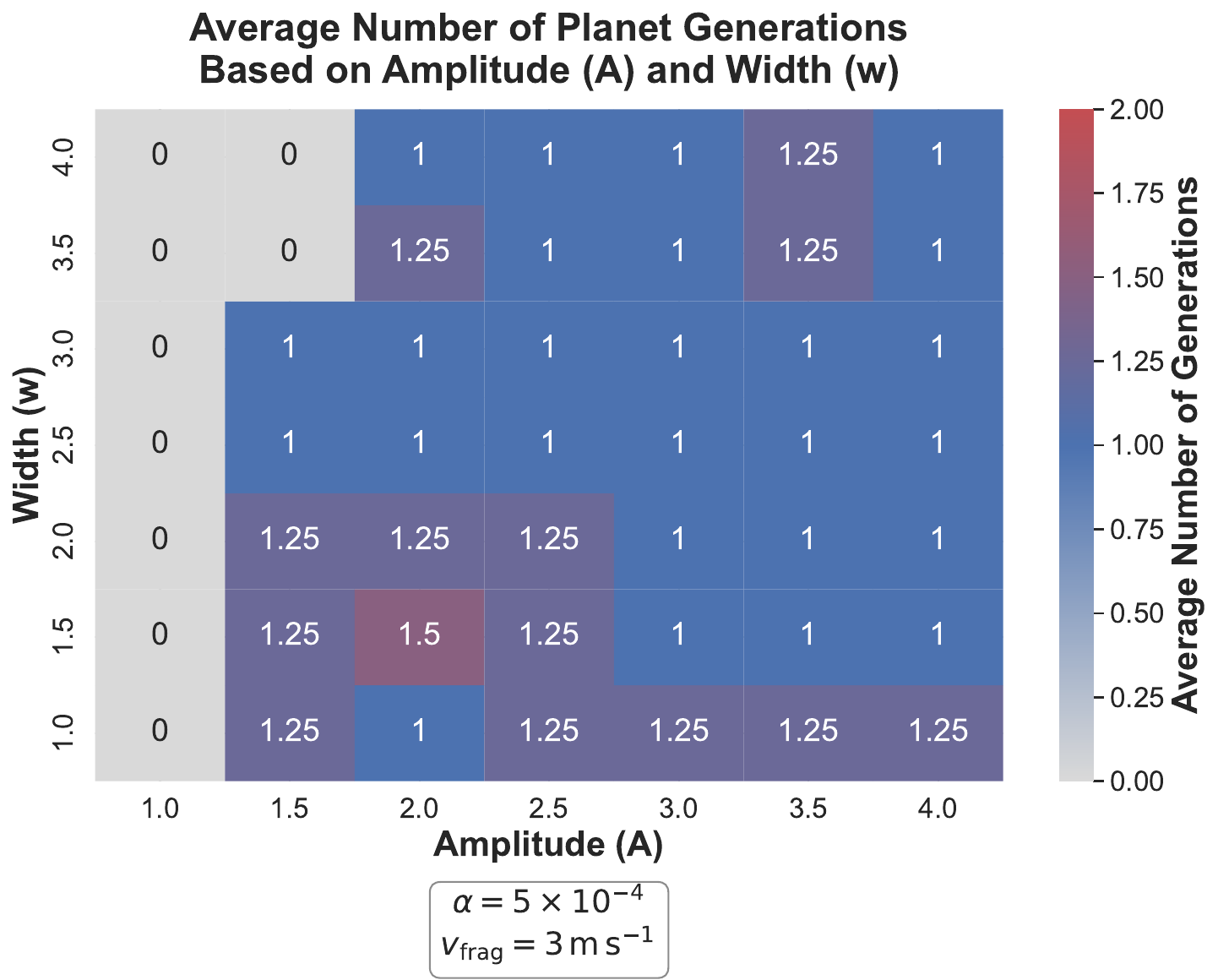}
    \label{fig:multigen_ave_high}
\end{subfigure}

\caption{Second-generation planet formation outcomes as a function of gap
amplitude \(A\) and width parameter \(w\), compared between Configuration~1 (left
column) and Configuration~2 (right column). (a) Outcome of each
individual realisation, Configuration~1, with points jittered around
their \((A,w)\) position. Grey: no planets; blue: one generation;
red: two generations.  (b) Same as (a), but for Configuration~2. (c) Average
number of planet generations per \((A,w)\) grid point, Configuration~1.
0: no planets; 1: single generation; 2: every realisation reached a
second generation. (d) Same as (c), but for Configuration~2.}
\label{fig:second_gen_outcomes}
\end{figure*}

Figure~\ref{fig:second_gen_outcomes} shows the outcome of every individual
run in the \((A,w)\) plane for Configuration~1 (left) and Configuration~2
(right), together with the corresponding average number of planet
generations formed at each grid point. Since each \((A,w)\) combination
is simulated four times (Section~\ref{ssec:setup}) and each individual
run can produce zero, one, or two generations of planets, this average
ranges from \(0\) --- indicating that none of the four runs at that
grid point formed any planet at all --- up to \(2\), indicating that all
four runs reached a second generation. Intermediate values reflect a
mix of outcomes across the four runs: for example, an average of
\(1.5\) can arise from two runs producing one generation each and two
runs producing two generations each
(\((1+1+2+2)/4=1.5\)). Another way to interpret the values between 1 and 2 is as a percentage of the four individual runs that spawned a second generation: a value of 1.5 is equivalent to 50 percent of the four runs for that \((A,w)\) pair giving two generations.

In Configuration~1 (Figure~\ref{fig:second_gen_outcomes}a), the results of
two generations are widely distributed across the grid, but are most
frequent at small to intermediate \(w\). In Configuration~2
(Figure~\ref{fig:second_gen_outcomes}b), the results of two generations
are rarer and restricted to a narrower region of the parameter space than in Configuration~1,
while the no-planet cases are occurring for low amplitudes and large
widths. The average number of generations per grid point
(Figure~\ref{fig:second_gen_outcomes}c--d) reflects the same pattern: in
Configuration~1, most values \(\gtrsim1.5\) span intermediate to high
amplitudes and small to moderate widths, whereas in Configuration~2 most
average values above 1 are confined to a small number of grid points at
low to intermediate widths, with no point approaching an average of 2.

The difference in outcomes between the two configurations is consistent
with the same turbulence-driven mechanism identified in
Section~\ref{ssec:amplitude_threshold}: Configuration~2's higher
\(\alpha\) opposes the concentration of solids at the secondary
pressure maximum just as it does at the primary one, so the midplane
dust-to-gas ratio and \(Q_{\mathrm{p}}\) cross the
planetesimal-formation thresholds there less often, despite
Configuration~2's larger \(\mathrm{St}_{\mathrm{frag}}\). At the same
time, the first-generation planets in Configuration~2 grow more
massive and accrete pebbles more efficiently
(Section~\ref{ssec:dust_trap_growth}), leaving less solid material
available to feed a second generation.

\begin{figure*}
\centering
\begin{subfigure}[t]{0.49\textwidth}
    (a)\par\vspace{2pt}
    \includegraphics[width=\textwidth]{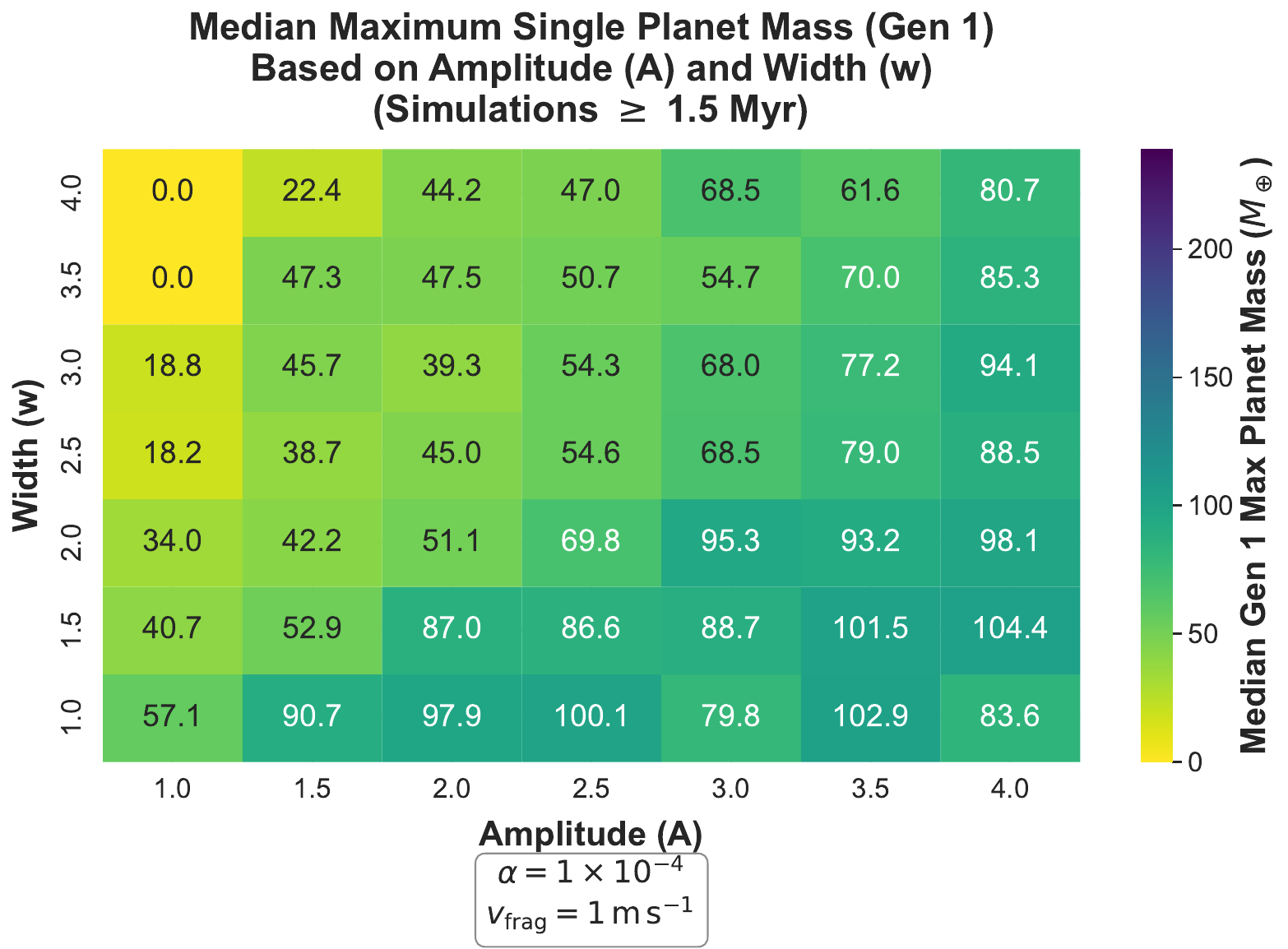}
    \label{fig:max_single_low}
\end{subfigure}\hfill
\begin{subfigure}[t]{0.49\textwidth}
    (b)\par\vspace{2pt}
    \includegraphics[width=\textwidth]{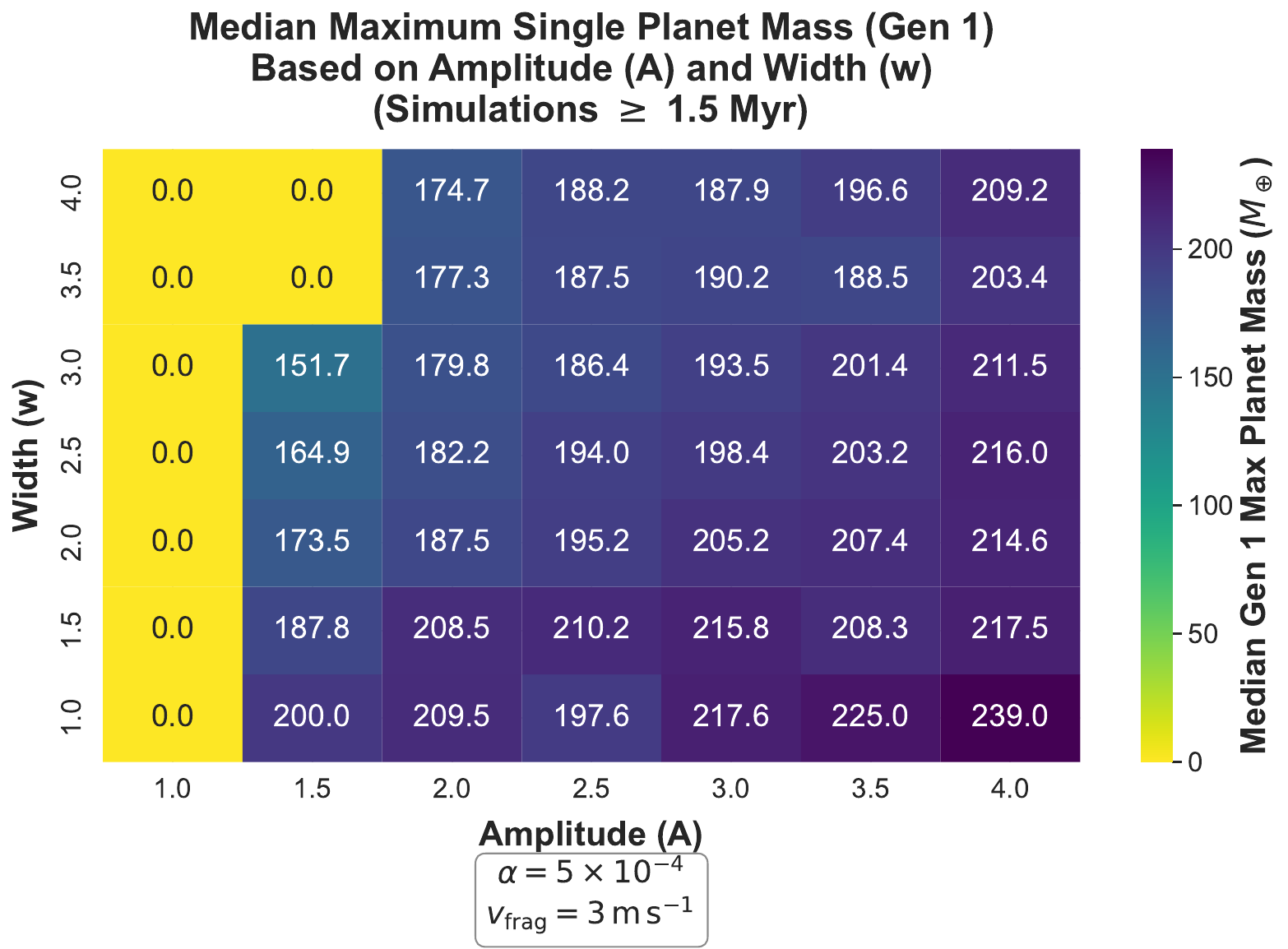}
    \label{fig:max_single_high}
\end{subfigure}

\vspace{1em}

\begin{subfigure}[t]{0.49\textwidth}
    (c)\par\vspace{2pt}
    \includegraphics[width=\textwidth]{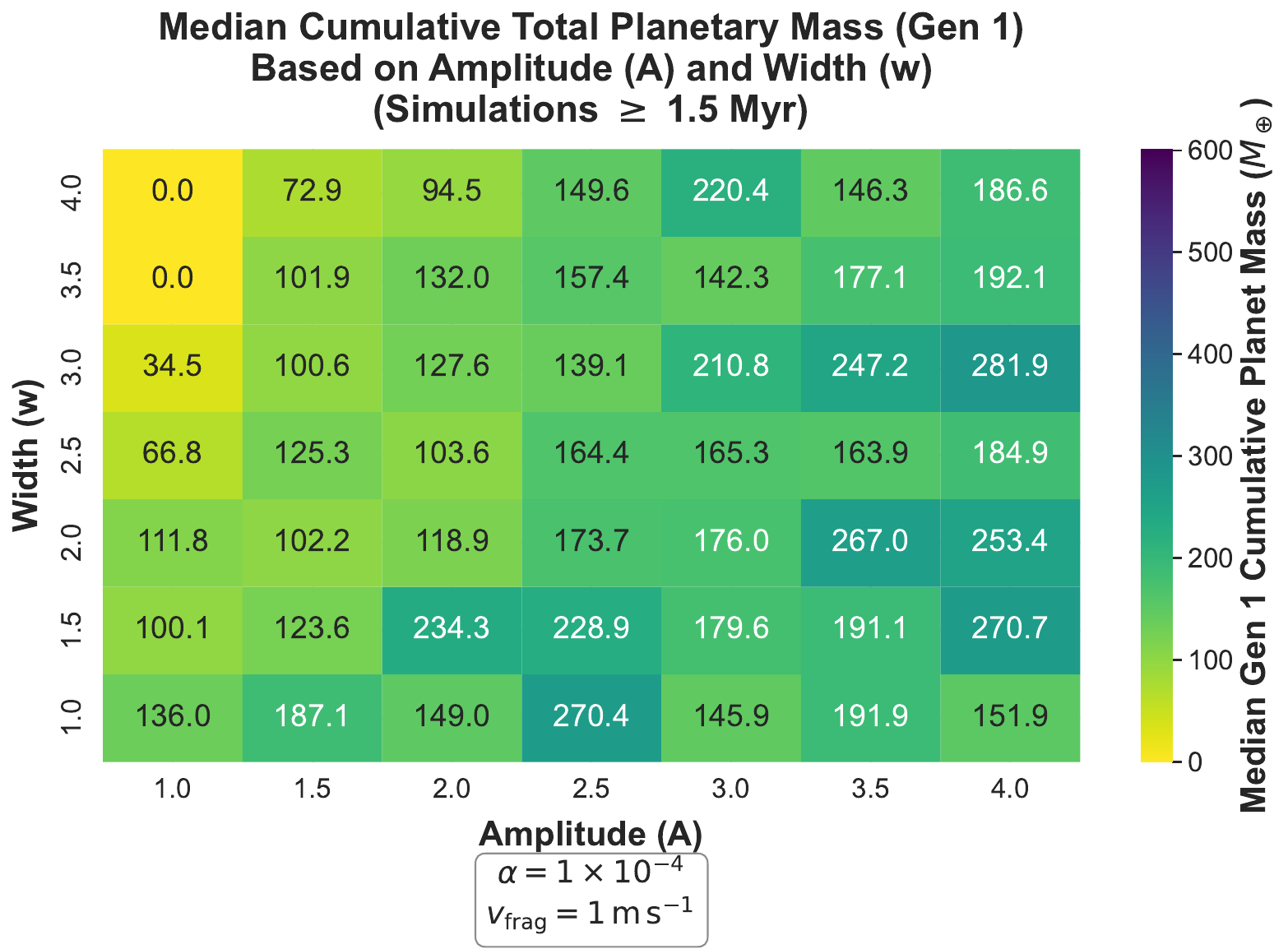}
    \label{fig:cumul_low}
\end{subfigure}\hfill
\begin{subfigure}[t]{0.49\textwidth}
    (d)\par\vspace{2pt}
    \includegraphics[width=\textwidth]{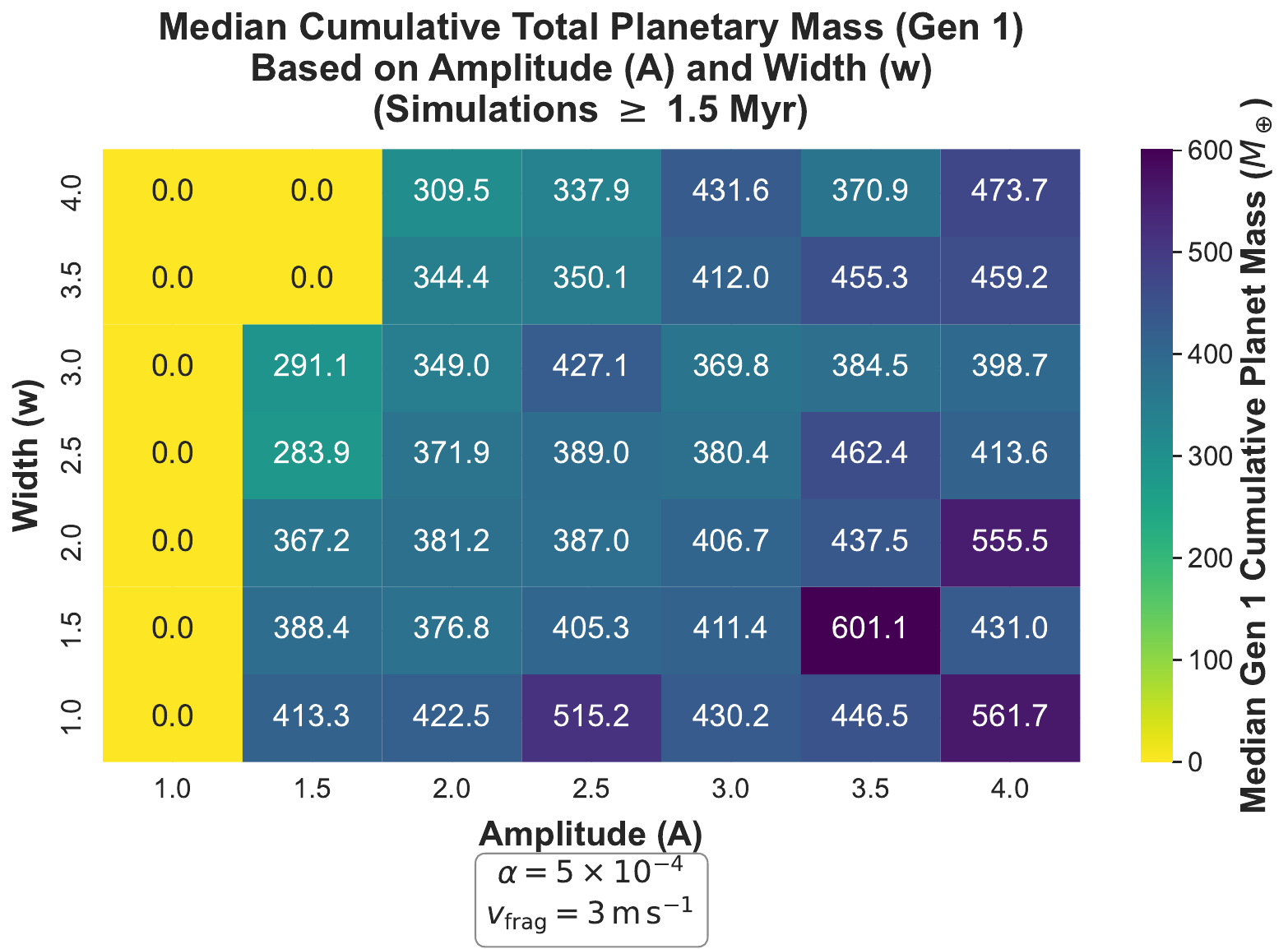}
    \label{fig:cumul_high}
\end{subfigure}

\caption{Median first-generation planet mass as a function of
gap amplitude \(A\) and width parameter \(w\), compared between Configuration~1
(left) and Configuration~2 (right), for runs \(\geq 1.5\,\mathrm{Myr}\).
(a) Median maximum first-generation single-planet mass, Configuration~1.
(b) Same as (a), but for Configuration~2. (c) Median cumulative first-generation
planetary mass, Configuration~1. (d) Same as (c), but for Configuration~2.}
\label{fig:second_gen_mass}
\end{figure*}

This effect is illustrated by
Figure~\ref{fig:second_gen_mass}, which shows the median maximum
single-planet mass and the median cumulative first-generation planetary
mass for both configurations. In Configuration~1 (Figure~\ref{fig:second_gen_mass}a), no planets form
at \(A=1.0\) for \(w\geq3.5\), while all other \((A,w)\) pairs with  
\(A=1.0\) produce at least one planet. In Configuration~2 (Figure~\ref{fig:second_gen_mass}b), median masses are systematically
higher across most of the grid, and the region of complete planet-formation
failure now extends up to \(A=1.5\) for \(w\geq3.5\), rather than being confined to
\(A=1.0\) as in Configuration~1. More broadly, our main result is that the 
median values for the maximum mass of single-planets generally increase with \(A\) and decrease with \(w\). 

The cumulative planetary mass shows a
similar pattern: in Configuration~1
(Figure~\ref{fig:second_gen_mass}c), mass generally increases with \(A\). In Configuration~2 (Figure~\ref{fig:second_gen_mass}d), cumulative masses are higher across nearly the entire grid, indicating that more of the mass budget is consumed by the first generation, leaving less mass available to
seed a second generation. Both maximum single planet mass and cumulative planetary mass are higher in Configuration~2 than in Configuration~1, although in the latter, the
increase in mass with respect to amplitude is usually steeper. 

We conclude that in Configuration~2 the secondary pressure maxima are
both more weakly supplied and more strongly opposed by \(\alpha\)-driven
diffusion and stirring, making renewed planetesimal formation
comparatively rare, in the same way that Configuration~2's higher
\(\alpha\) raised the minimum gap amplitude for first-generation
formation (Section~\ref{ssec:amplitude_threshold}). By contrast,
Configuration~1's lower \(\alpha\) and less massive first-generation
planets leave the secondary bump better supplied with solids, so it
more often crosses the threshold for a second generation.

This behaviour is consistent with previous work showing that planet
formation can proceed in multiple consecutive phases when earlier
generations reshape the disk environment, although later generations tend
to be less massive once the solid reservoir has been depleted
\citep{voelkel2022a}.

%----------------------------------------------------------------------
\subsection{Dependence on Gap Amplitude}
\label{ssec:results_amplitude}
%----------------------------------------------------------------------

\begin{figure*}
\centering
\begin{subfigure}[t]{0.49\textwidth}
    (a)\par\vspace{2pt}
    \includegraphics[width=\textwidth]{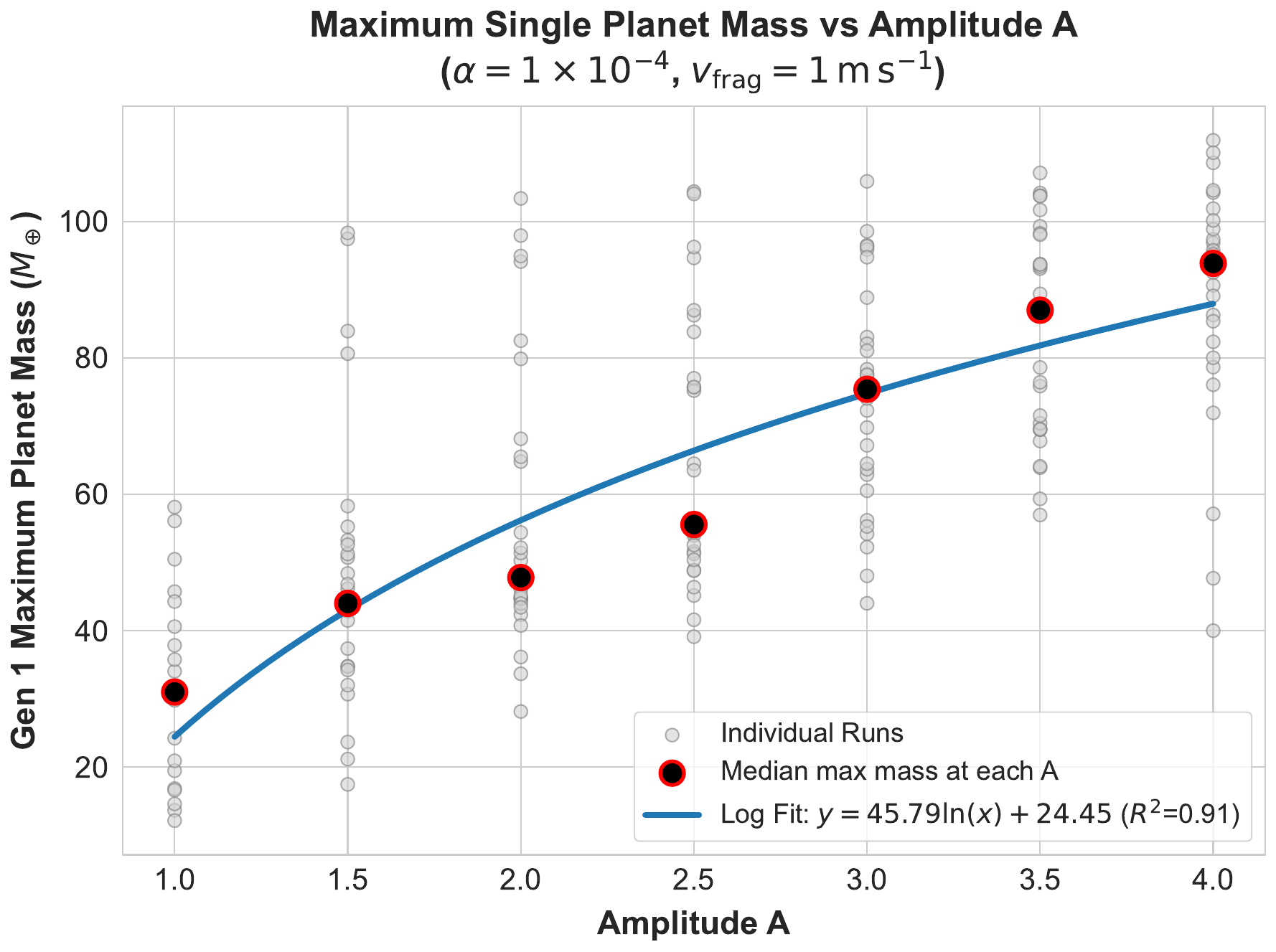}
    \label{fig:mass_vs_A_low}
\end{subfigure}\hfill
\begin{subfigure}[t]{0.49\textwidth}
    (b)\par\vspace{2pt}
    \includegraphics[width=\textwidth]{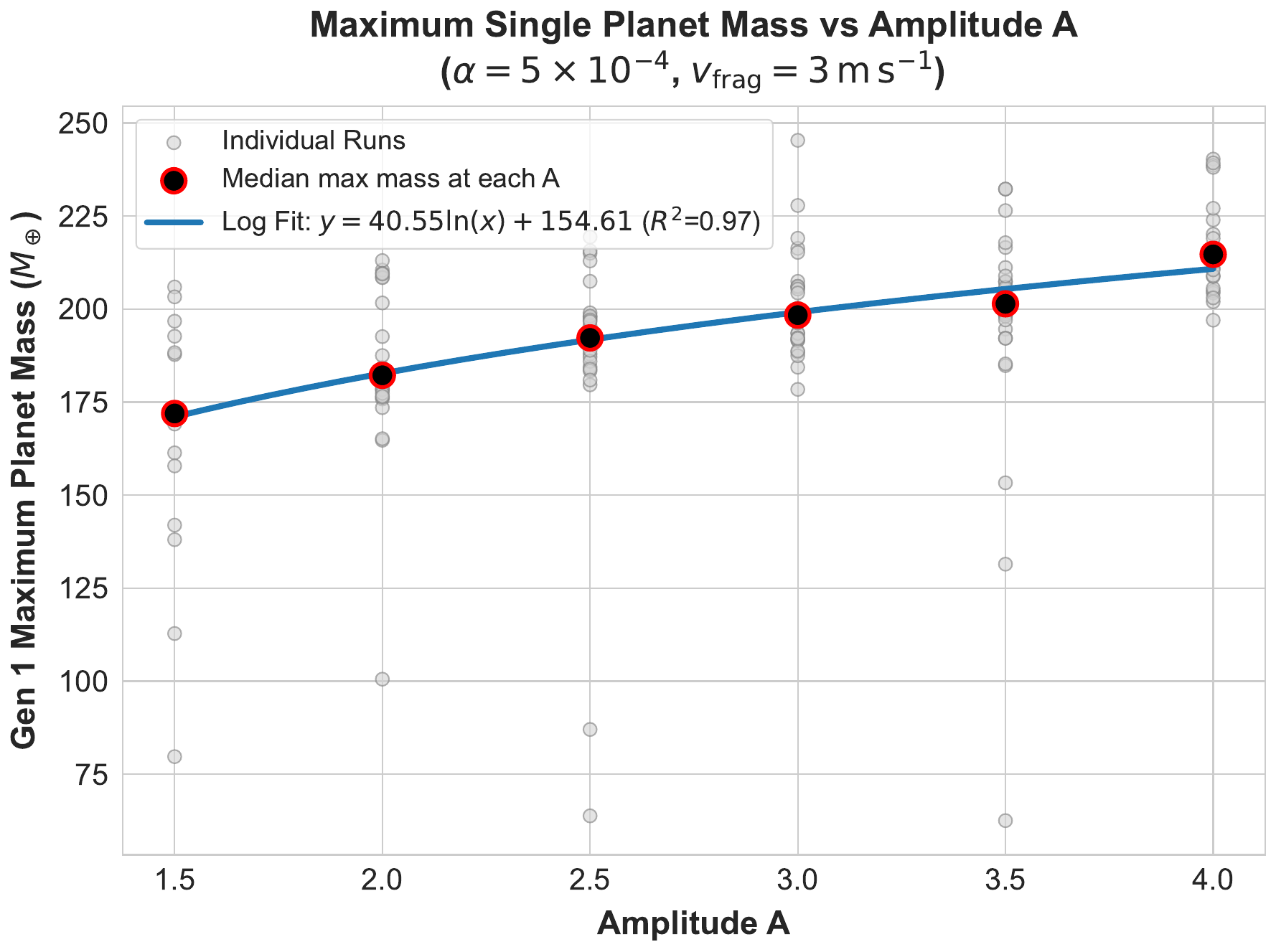}
    \label{fig:mass_vs_A_high}
\end{subfigure}
\caption{Maximum first-generation single-planet mass as a function of
gap amplitude \(A\), for runs with simulation duration
\(\geq1.5\,\mathrm{Myr}\). Grey circles show individual runs; filled
black circles with red outlines show the median at each \(A\); the
blue curve shows the best-fit logarithmic relation, with fit equation
and \(R^2\) given in the legend. (a) Configuration~1. (b)
Configuration~2.}
\label{fig:mass_vs_A}
\end{figure*}

\begin{figure*}
\centering
\begin{subfigure}[t]{0.49\textwidth}
    (a)\par\vspace{2pt}
    \includegraphics[width=\textwidth]{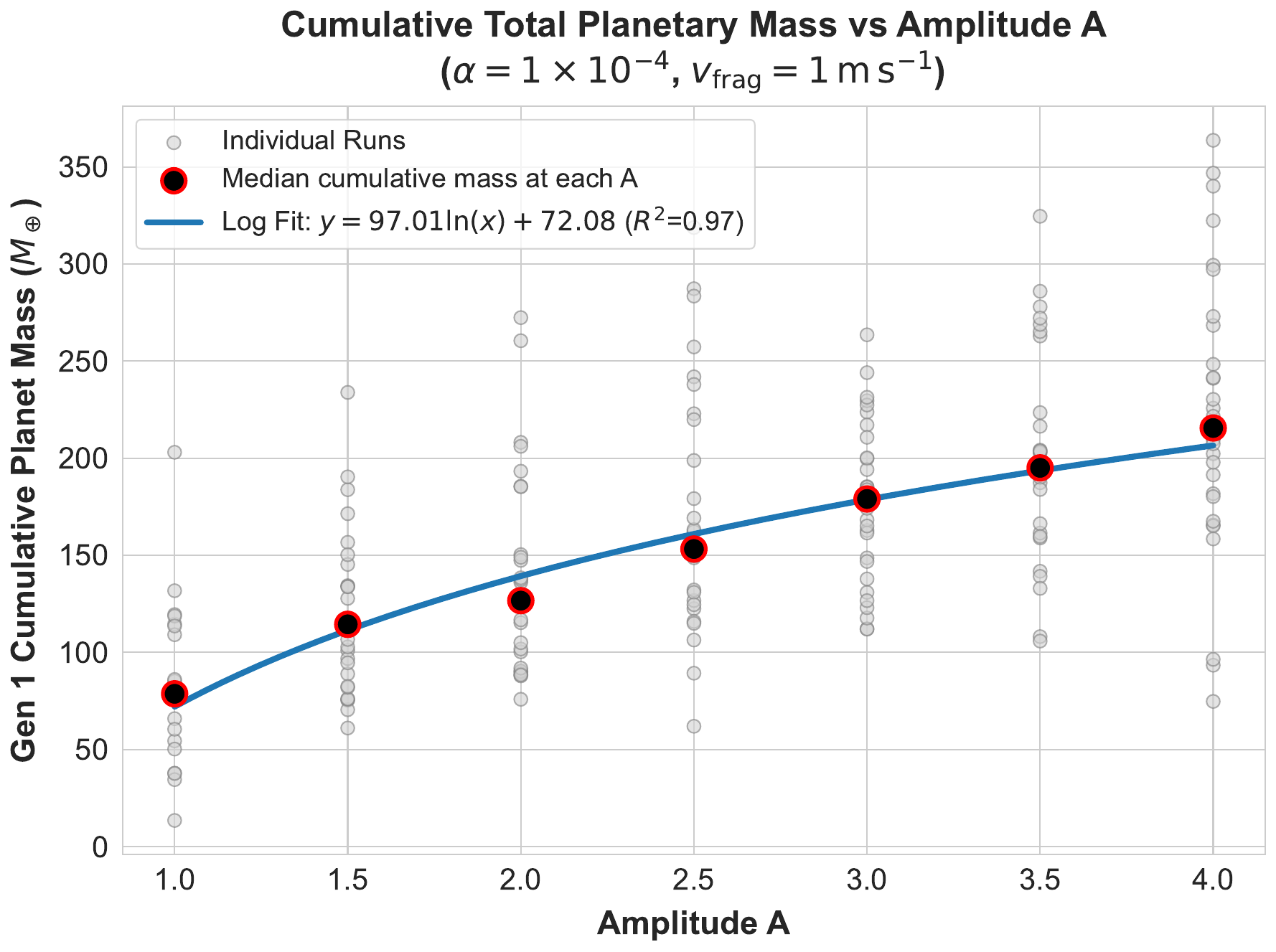}
    \label{fig:cumul_mass_vs_A_low}
\end{subfigure}\hfill
\begin{subfigure}[t]{0.49\textwidth}
    (b)\par\vspace{2pt}
    \includegraphics[width=\textwidth]{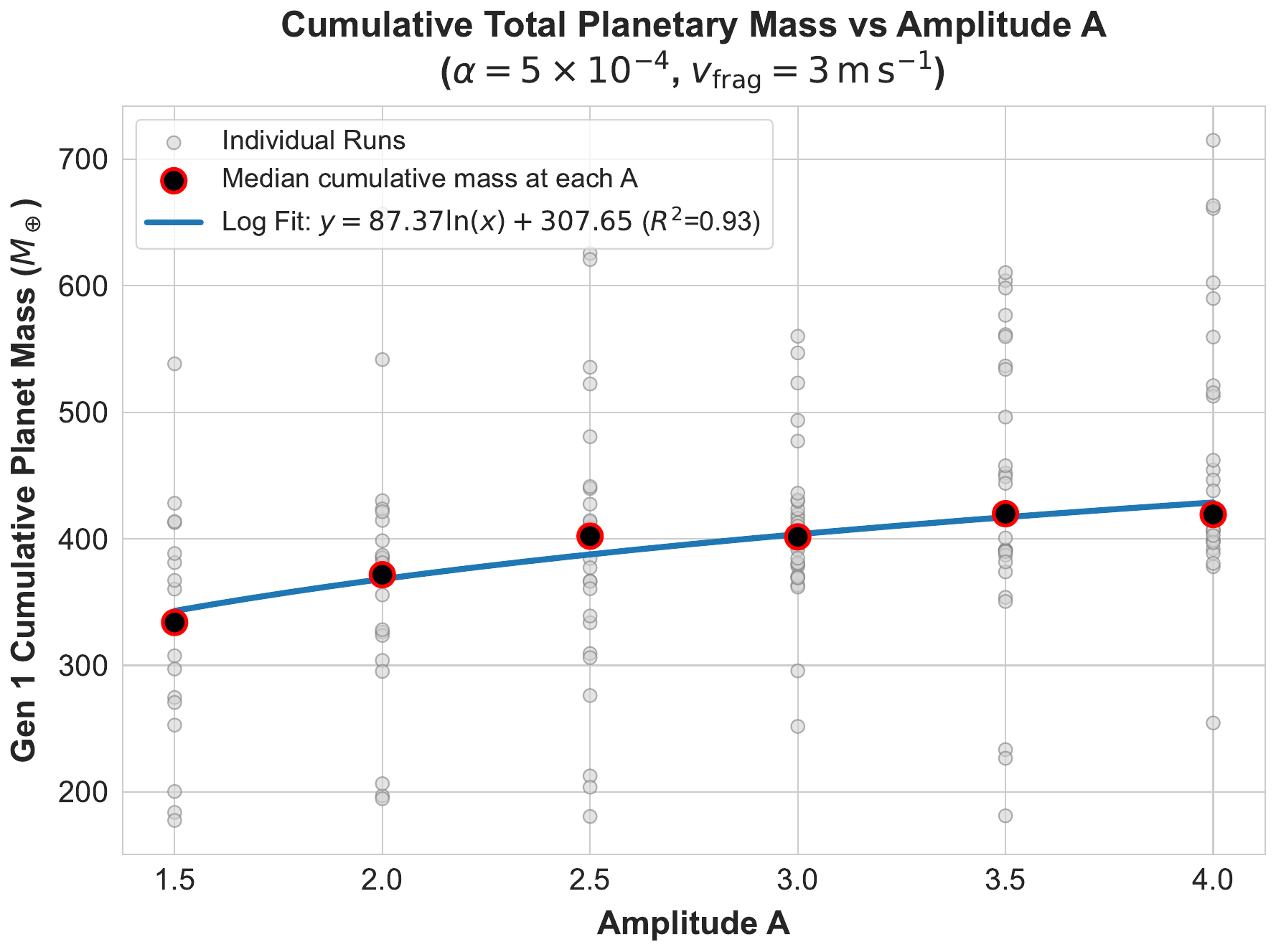}
    \label{fig:cumul_mass_vs_A_high}
\end{subfigure}
\caption{Cumulative first-generation planetary mass (summed over all
bodies \(\geq10^{-2}\,M_\oplus\) in a given run) as a function of gap
amplitude \(A\). Panel layout and symbols follow
Figure~\ref{fig:mass_vs_A}. (a) Configuration~1. (b) Configuration~2.}
\label{fig:cumul_mass_vs_A}
\end{figure*}

The most physically significant trend across both parameter
configurations is the strong positive correlation between the gap
amplitude \(A\) and the first-generation planetary mass. We first
examine this trend in the maximum single-planet mass,
\(M_{\mathrm{max}}\) (Figure~\ref{fig:mass_vs_A}), and then in the
cumulative planetary mass, \(M_{\mathrm{cum}}\)
(Figure~\ref{fig:cumul_mass_vs_A}).

\subsubsection{Maximum single-planet mass}

In Configuration~1 (Figure~\ref{fig:mass_vs_A}a), the median maximum
single-planet mass \(M_{\mathrm{max}}\) rises from \(\sim30\,M_\oplus\)
at \(A=1.0\) to \(\sim94\,M_\oplus\) at \(A=4.0\). This is a factor of
\(\sim3\) increase, well fit by a logarithmic relation
(\(M_{\mathrm{max}}(A)=45.79\ln(A)+24.45\,M_\oplus\), \(R^2=0.91\)). Here,
$R^2$ is the coefficient of determination for the linear regression of
$M_{\mathrm{max}}$ against $\ln(A)$, and the fit accounts for 91\% of
the variance in the median $M_{\mathrm{max}}$ values across the
sampled amplitudes.

In Configuration~2 (Figure~\ref{fig:mass_vs_A}b), the same trend is
present but the masses are shifted upward. No planet formation occurs
at \(A=1.0\) in this regime, so the plot starts at \(A=1.5\). The median
\(M_{\mathrm{max}}\) rises from \(\sim171\,M_\oplus\) at \(A=1.5\) to
\(\sim214\,M_\oplus\) at \(A=4.0\), again well fit by a logarithmic
relation (\(M_{\mathrm{max}}(A)=40.55\ln(A)+154.61\,M_\oplus\),
\(R^2=0.97\)). Both configurations show a steeper rise at low \(A\)
followed by a flattening at high \(A\). This is a trend of diminishing
returns: once the pressure bump is strong enough to trap dust
efficiently, further increases in amplitude yield progressively
smaller gains in the single most massive body.

\subsubsection{Cumulative planetary mass}

In Configuration~1 (Figure~\ref{fig:cumul_mass_vs_A}a), the cumulative
planetary mass \(M_{\mathrm{cum}}\) follows the same qualitative shape
as \(M_{\mathrm{max}}\), rising from \(\sim78\,M_\oplus\) at \(A=1.0\)
to \(\sim215\,M_\oplus\) at \(A=4.0\), well fit by a logarithmic
relation (\(M_{\mathrm{cum}}(A)=97.01\ln(A)+72.08\,M_\oplus\),
\(R^2=0.97\)). As with \(M_{\mathrm{max}}\), this trend shows
diminishing returns: the rise is steepest at low \(A\) and flattens as \(A\) increases. In Configuration~2
(Figure~\ref{fig:cumul_mass_vs_A}b), \(M_{\mathrm{cum}}\) shows the
same upward offset seen in \(M_{\mathrm{max}}\), rising from
\(\sim333\,M_\oplus\) at \(A=1.5\) to \(\sim419\,M_\oplus\) at
\(A=4.0\) (logarithmic fit
\(M_{\mathrm{cum}}(A)=87.37\ln(A)+307.65\,M_\oplus\), \(R^2=0.93\)).
The trend starts to flatten beyond \(A\approx3.0\), where the
median \(M_{\mathrm{cum}}\) changes slightly between \(A=3.0\) and
\(A=4.0\). The consistency between the \(M_{\mathrm{max}}\) and
\(M_{\mathrm{cum}}\) trends is an interesting result: it shows that
Configuration~2's higher masses are not driven by one exceptionally
massive outlier, but reflect a systematic shift in the entire mass
budget converted into planets.

\subsubsection{Physical interpretation}

Configuration~2 shows roughly twice the \(M_{\mathrm{cum}}\) of
Configuration~1 at fixed \(A\). Part of this offset is already
accounted for by a result established in Section~\ref{ssec:dust_trap_growth}: for identical gap
parameters, Configuration~2 accumulates more mass in the pressure bump
than Configuration~1 does prior to collapse. A larger pre-collapse
reservoir at the same trap geometry directly supports a larger and more massive post-collapse planetesimal and planet population.

This larger reservoir is compounded once collapse occurs: the higher value of \(\mathrm{St}_{\mathrm{frag}}\)
for Configuration~2 results in more efficient accretion onto the planetesimals, allowing them to achieve
greater final masses before the local pebble supply is exhausted
\citep{lambrechts2012aa,liu2018aa}. The combination of these two effects --- a
larger dust reservoir available at collapse, and more efficient accretion
once collapse occurs --- gives rise to a twofold \(M_{\mathrm{cum}}\) offset which likely explains Configuration~2's larger cumulative mass.

\subsection{Dependence on Gap Width}
\label{ssec:results_width}

\begin{figure*}
\centering
\begin{subfigure}[t]{0.49\textwidth}
    (a)\par\vspace{2pt}
    \includegraphics[width=\textwidth]{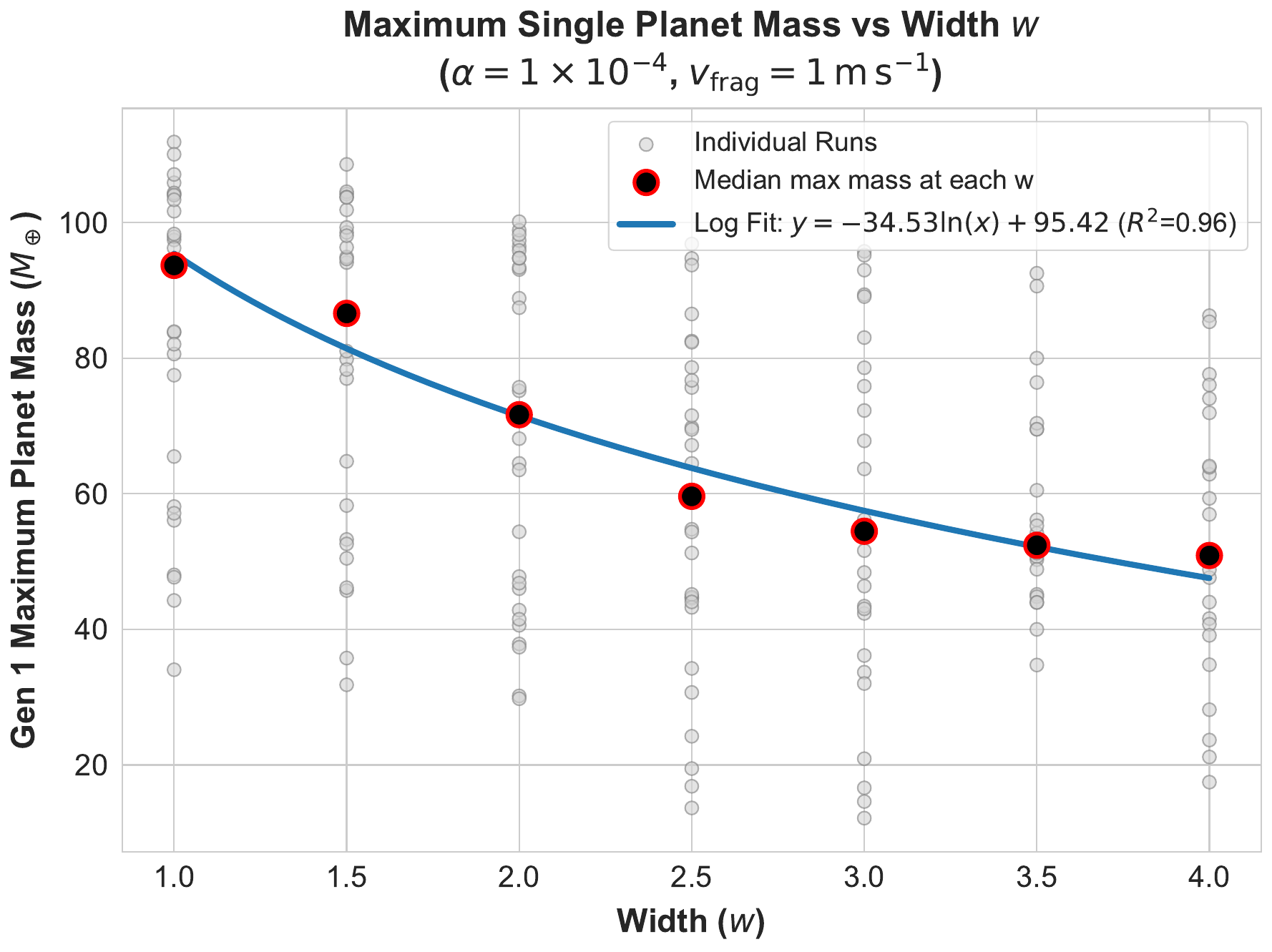}
    \label{fig:mass_vs_w_low}
\end{subfigure}\hfill
\begin{subfigure}[t]{0.49\textwidth}
    (b)\par\vspace{2pt}
    \includegraphics[width=\textwidth]{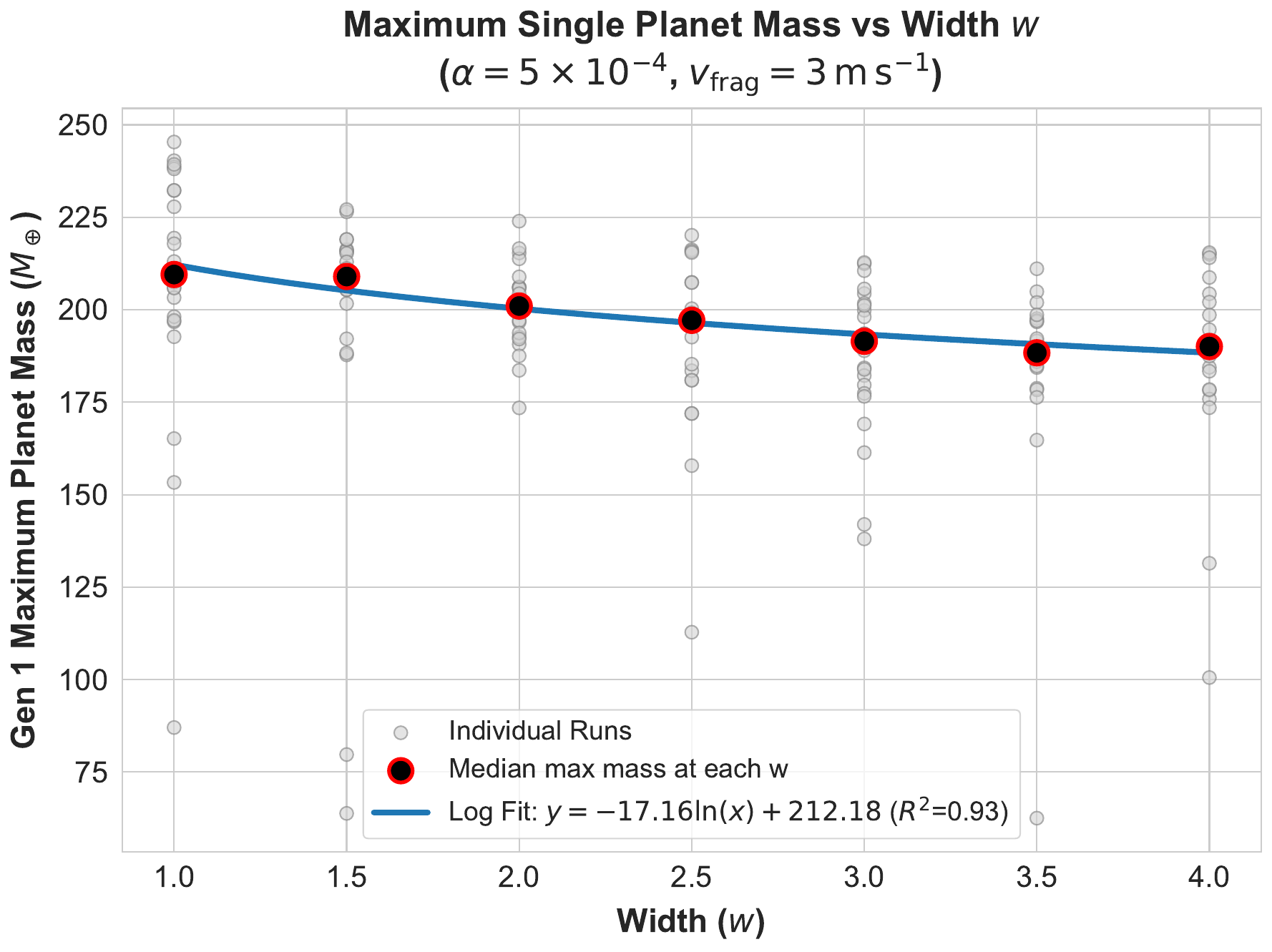}
    \label{fig:mass_vs_w_high}
\end{subfigure}
\caption{Maximum first-generation single-planet mass as a function of
gap width parameter \(w\). (a)
Configuration~1. Symbols as in Figure~\ref{fig:mass_vs_A};
the blue curve shows the best-fit logarithmic relation to the binned
medians. (b) Same as (a), but for Configuration~2.}
\label{fig:mass_vs_w}
\end{figure*}

\begin{figure*}
\centering
\begin{subfigure}[t]{0.49\textwidth}
    (a)\par\vspace{2pt}
    \includegraphics[width=\textwidth]{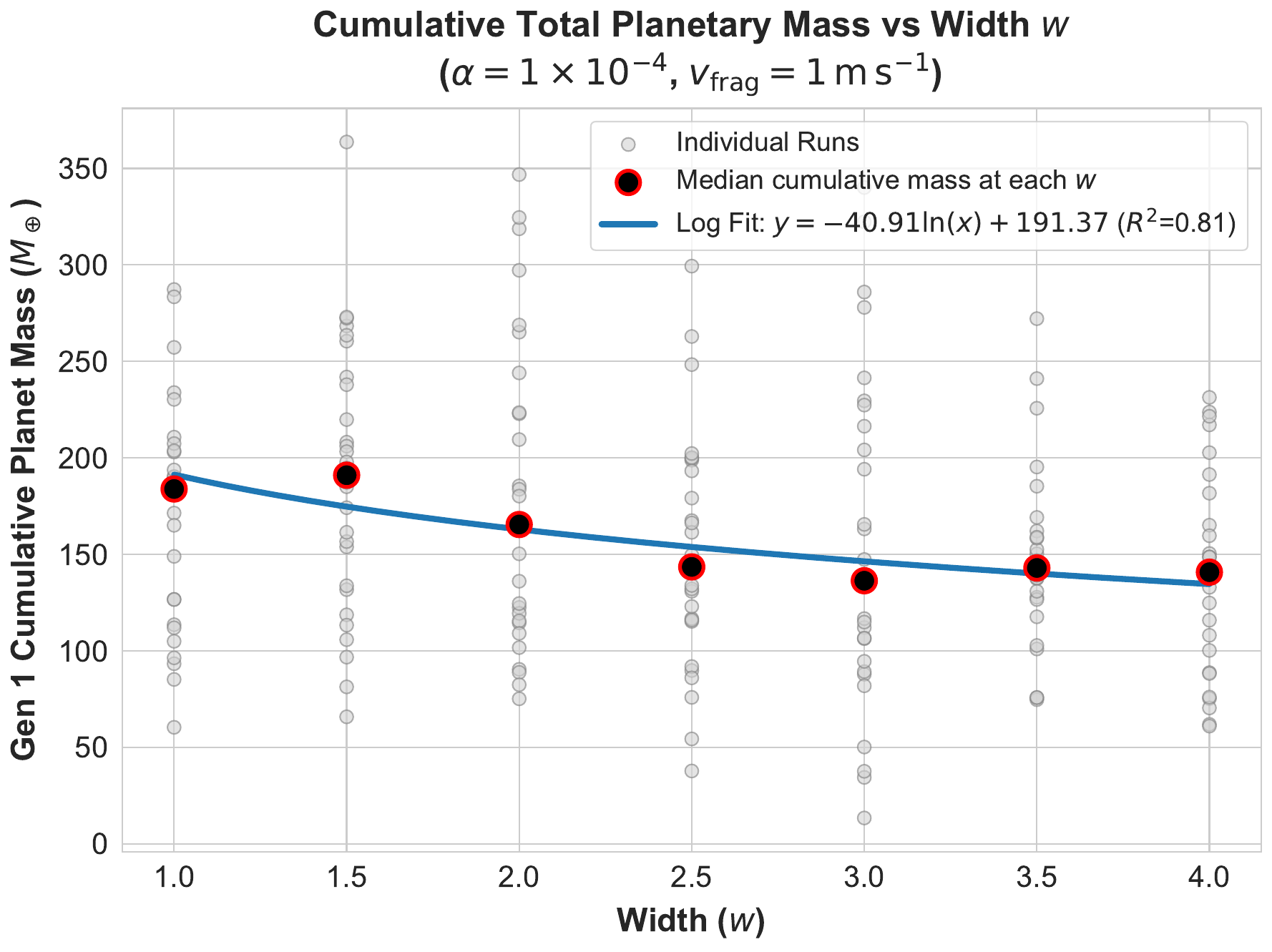}
    \label{fig:cumul_mass_vs_w_low}
\end{subfigure}\hfill
\begin{subfigure}[t]{0.49\textwidth}
    (b)\par\vspace{2pt}
    \includegraphics[width=\textwidth]{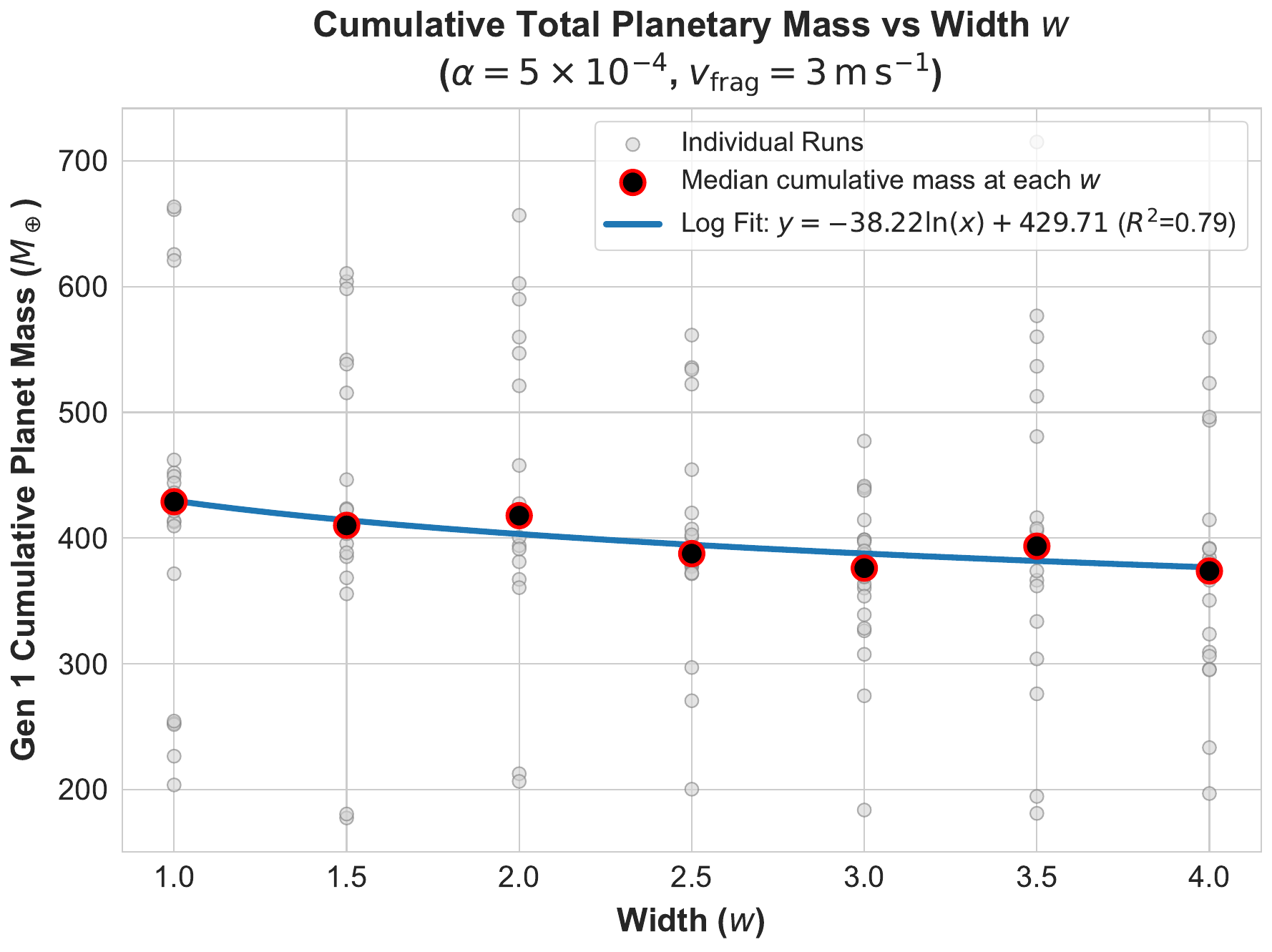}
    \label{fig:cumul_mass_vs_w_high}
\end{subfigure}
\caption{Cumulative first-generation planetary mass as a function of
gap width parameter \(w\). Panel layout and symbols follow
Figure~\ref{fig:mass_vs_w}. (a) Configuration~1. (b)
Configuration~2.}
\label{fig:cumul_mass_vs_w}
\end{figure*}

The gap width parameter \(w\) exerts a secondary but monotonically negative influence
on the first-generation planetary mass. We first examine this trend in
the maximum single-planet mass, \(M_{\mathrm{max}}\)
(Figure~\ref{fig:mass_vs_w}), then in the cumulative planetary mass,
\(M_{\mathrm{cum}}\) (Figure~\ref{fig:cumul_mass_vs_w}), using the same
notation introduced in Section~\ref{ssec:results_amplitude}.

\subsubsection{Maximum single-planet mass}

In Configuration~1 (Figure~\ref{fig:mass_vs_w}a), the median
\(M_{\mathrm{max}}\) drops from \(\sim93.5\,M_\oplus\) at \(w=1.0\)
to \(\sim50.5\,M_\oplus\) at \(w=4.0\), a reduction of
\(\sim46\)~per~cent. This is well described by a logarithmic fit
(\(M_{\mathrm{max}}(w)=-34.53\ln(w)+95.42\,M_\oplus\), \(R^2=0.96\)).
In Configuration~2 (Figure~\ref{fig:mass_vs_w}b), the anti-correlation
is shallower. The median \(M_{\mathrm{max}}\) falls from
\(\sim210\,M_\oplus\) at \(w=1.0\) to \(\sim190\,M_\oplus\) at
\(w=4.0\), a decline of only \(\sim9\)~per~cent, well fit by a
logarithmic relation
(\(M_{\mathrm{max}}(w)=-17.16\ln(w)+212.18\,M_\oplus\), \(R^2=0.93\)).

\subsubsection{Cumulative planetary mass}

In Configuration~1 (Figure~\ref{fig:cumul_mass_vs_w}a), \(M_{\mathrm{cum}}\)
shows a similar but much weaker decline than \(M_{\mathrm{max}}\), from
\(\sim183\,M_\oplus\) at \(w=1.0\) to \(\sim140\,M_\oplus\) at
\(w=4.0\), a \(\sim23\)~per~cent reduction. The logarithmic fit to
this trend is comparatively poor
(\(M_{\mathrm{cum}}(w)=-40.91\ln(w)+191.37\,M_\oplus\), \(R^2=0.81\)),
reflecting the non-monotonic trend: the cumulative mass rises slightly
from \(w=1.0\) to \(w=1.5\) before declining. In Configuration~2
(Figure~\ref{fig:cumul_mass_vs_w}b), \(M_{\mathrm{cum}}\) again shows
a weaker and similarly noisy trend than \(M_{\mathrm{max}}\), from
\(\sim429\,M_\oplus\) at \(w=1.0\) to \(\sim373\,M_\oplus\) at
\(w=4.0\), a \(\sim13\)~per~cent reduction
(\(M_{\mathrm{cum}}(w)=-38.22\ln(w)+429.71\,M_\oplus\), \(R^2=0.79\)),
with a similar non-monotonic decrease as seen in Configuration~1.

\subsubsection{Physical interpretation}

The dependence on gap amplitude \(A\) is stronger than that on gap width parameter \(w\). Varying \(A\) from 1.0 to 4.0 changes
the median \(M_{\mathrm{max}}\) by a factor of \(\sim3\) in
Configuration~1, while varying \(w\) over the same range produces a
decline of only \(\sim46\)~per~cent in that same diagnostic, and a weaker \(\sim23\)~per~cent decline in
\(M_{\mathrm{cum}}\). This result has a physical
basis as \(A\) directly sets the depth of the gas depletion and hence
the peak height of the pressure maximum, while \(w\) only changes the
spatial extent of the bump without altering its peak value. Within the width
dependence itself, the effect of \(w\) is also more consistent for
\(M_{\mathrm{max}}\) than for \(M_{\mathrm{cum}}\), as reflected in
the weaker fits for the latter in both configurations
(\(R^2\approx0.93\text{--}0.96\) versus \(R^2\approx0.79\text{--}0.81\)).
This suggests that \(w\) primarily modulates the formation
timescale and the spatial concentration of the dominant growing
seed --- controlling when and how efficiently the streaming
instability threshold is first reached at a given location --- rather
than uniformly suppressing the total solid mass available for
accretion, which remains more intrinsically set
by the amplitude \(A\) of the pressure bump.

The width dependence itself is also markedly weaker in Configuration~2
than in Configuration~1: the decline in \(M_{\mathrm{max}}\) over
\(w=1.0\)--\(4.0\) is only \(\sim9\)~per~cent in Configuration~2,
versus \(\sim46\)~per~cent in Configuration~1, with a similar
narrowing seen in \(M_{\mathrm{cum}}\) (\(\sim13\)~per~cent versus
\(\sim23\)~per~cent). This difference is plausibly connected to the
same \(\alpha\)-driven radial diffusivity established in
Section~\ref{ssec:amplitude_threshold}: enhanced diffusion in
Configuration~2 tends to smooth the dust density profile within the
trap, partially erasing the imprint of the imposed gap width and
making the achieved concentration less sensitive to \(w\) than in the
lower-\(\alpha\) Configuration~1. We have not, however, decomposed
this effect from Configuration~2's accompanying larger
\(\mathrm{St}_{\mathrm{frag}}\), which permits larger grains that are
themselves less strongly coupled to gas diffusion and could act to
partially offset the smoothing effect of higher \(\alpha\). A full
quantitative treatment of how \(\alpha\) and \(\mathrm{St}_{\mathrm{frag}}\)
jointly set the sensitivity to \(w\) is left for future work.

%======================================================================
\subsection{Better Combined Metrics of Pressure Trap Potential for Planet Formation?}
\label{ssec:results_combined}
%----------------------------------------------------------------------

Sections~\ref{ssec:results_amplitude} and \ref{ssec:results_width}
showed that \(A\) and \(w\) exert opposing influences on the
first-generation planetary mass, with \(w\) showing a clear negative
correlation with both \(M_{\mathrm{max}}\) and \(M_{\mathrm{cum}}\)
but a weaker effect than just \(A\). Therefore, it is natural to ask whether
some other quantity, combining information about the gap's
depth and extent, better predicts \(M_{\mathrm{max}}\) and
\(M_{\mathrm{cum}}\) than \(A\) alone. 

We consider two such candidate
quantities: the maximum log-pressure gradient
\(G_{\mathrm{max}}\equiv\max(|\partial \ln P/\partial \ln r|)\),
derived from the Gaussian gap profile (Section~\ref{app:grad_derivation}), and the amplitude-to-width ratio \(A/w\).

Our choice to test the log-pressure gradient is motivated by the
pebble isolation mass framework of \citet{bitsch2018aa}, in particular their equation 11, that showed
that the mass at which a growing core shuts off further pebble
accretion depends primarily on the aspect ratio of the disk but also,
to some degree, on the local radial pressure gradient
\(\partial\ln P/\partial\ln r\). This provides a first-principles
reason to expect that the same gradient, computed instead for the
externally imposed bump, might outperform \(A\) alone in quantifying
the efficiency with which our bump concentrates solids and seeds the
first generation of bodies via the streaming instability. The exoALMA program \citep{stadler2025apjl} has shown that \(G_{\mathrm{max}}\)
is a quantity that can be calculated from observational velocity data, so we investigate it here as a predictor.

For our imposed Gaussian gap, however, \(G_{\mathrm{max}}\) is not an independent
quantity. In Appendix~\ref{app:grad_derivation} we show analytically that, for
\(W\ll r_0\), the steepest outer gradient is
\(G_{\mathrm{max}}\approx11.4\,(A/w)-3.0\) for our fixed \(r_0\), \(H_g(r_0)\) and \(R_c\),
so \(G_{\mathrm{max}}\) is, up to a constant offset and a small \(A\)-dependent
correction, a linear function of \(A/w\). A linear fit to the numerically computed
\(G_{\mathrm{max}}\) over our \((A,w)\) grid gives a slightly larger slope and intercept
(\(\approx11.9\) and \(\approx-2.0\)).
\(G_{\mathrm{max}}\) therefore carries no information beyond the combination \(A/w\) of the two
gap parameters, and \(A/w\) is a trivial proxy for it.

The relation also gives a way to translate a measured gradient into a gap amplitude.
Inverting the fit, \(A\approx w\,(G_{\mathrm{max}}+2.0)/11.9\). For the extreme values of
\(G_{\mathrm{max}}\) spanned by our grid, the narrowest gap (\(w=1\)) with the
largest gradient (\(G_{\mathrm{max}}\approx45\)) returns \(A\approx4.0\), as input, and the widest
gap (\(w=4\)) with the shallowest gradient (\(G_{\mathrm{max}}\approx0.5\)) returns
\(A\approx0.84\), compared with the input \(A=1.0\). The linear relation therefore recovers the
input amplitude to better than about 20\% across the full range, with the largest
deviation at the low-gradient end, where the \(A\)-only term in
Equation~\eqref{eq:Gmax_scaling} matters most.

\section{Discussion}
\label{sec:discussion}

\subsection{Inferring $A$ and $w$ with Observations}
\label{ssec:discussion_observables}

Turning a measured dust ring into estimates
of $A$ and $w$ requires two separate steps, following
\citet{dullemond2018apjl}.  First, the observed dust ring width $w_{\mathrm{d}}$ is always narrower
than the true gas pressure bump width $w$, following $w_{\mathrm{d}} = w\sqrt{\alpha/(\alpha+\mathrm{Sc}\,\mathrm{St})}$. Since
$\alpha$ and $\mathrm{St}$ are both poorly constrained,
\citet{dullemond2018apjl} could only bracket $w$ between a $w_{\min}$
and $w_{\max}$ for each DSHARP ring, rather than pin down a single
value. Second, converting the ring's peak brightness into a gas
amplitude $A$ requires assuming the local dust-to-gas ratio. But that
ratio is exactly what dust trapping is expected to enhance.

However, there is a workaround. Section~\ref{app:grad_derivation}
shows that $A$ and $w$ enter our model almost entirely through their
ratio: $A/w$ is nearly perfectly related with the maximum
log-pressure gradient $G_{\max}$ across our full
grid. Gas kinematic observations -- deviations from Keplerian rotation
-- measure $\partial\ln P/\partial\ln r$. This
gives an empirical estimate of $A/w$.

This alone is not enough to recover $A$ and $w$ separately, since
$G_{\max}$ depends on their ratio. A
full explanation needs two measurements: a kinematically measured
pressure gradient, which fixes $A/w$, and an independent bound on $w$
from the dust ring width plus an assumed $\alpha$--$\mathrm{St}$
combination, following \citet{dullemond2018apjl}

\subsection{Prospects for a Third Planetary Generation}
\label{ssec:discussion_gen3}
%----------------------------------------------------------------------

No simulation in our fiducial parameter study, where we set \(r_0\) = 10~au  in both configurations, produces a third generation of planets.  This raises the question of what ultimately limits the number of sequential formation cycles a disk can sustain. There are several possible explanations of this. The first is that the solid reservoir is exhausted by the second generation before a new pressure maximum can be adequately resupplied. Related to this lack of building materials is our choice of the initial gap position \(r_0\) at 10 au. An initial position at smaller orbital radii allows pressure bumps to access much more building material at the outset. Another possibility is that the processes needed to build a third generation --- dust trapping, growth, and eventual streaming-instability collapse --- simply take longer than the \(5.0\,\mathrm{Myr}\) maximum simulated disk lifetime to complete at this
orbital radius.

To explore this question, we elected the first possibility and re-centred our initial gap position at a smaller initial disk radius, \(r_0 = 5\) au.  With this choice, we then selected runs that used a subset of gap parameters from Configuration~1 --- the configuration that already yielded a second generation in 32.7\% of our fiducial 10~au runs, and was therefore the more promising candidate for sustaining a third
formation cycle --- and reran them with the initial gap centred at 5~au instead. The results were successful in producing three generations. 

Several of these exploratory realizations, spanning
\(A=2,\,w=1\), \(A=2,\,w=2\), \(A=3,\,w=1\), and \(A=3,\,w=2\), yielded a
third planetary generation within the simulated disk lifetime. In contrast, all runs at \(A=1,\,w=4\) failed to produce any planets whatsoever. The important point here is that the minimum amplitude required to overcome the formation threshold is not eliminated simply by relocating the trap closer to the star; a
sufficiently shallow, wide gap remains unable to concentrate solids to the critical density regardless of orbital radius.

\begin{figure}[t]
\centering
\includegraphics[width=\columnwidth]{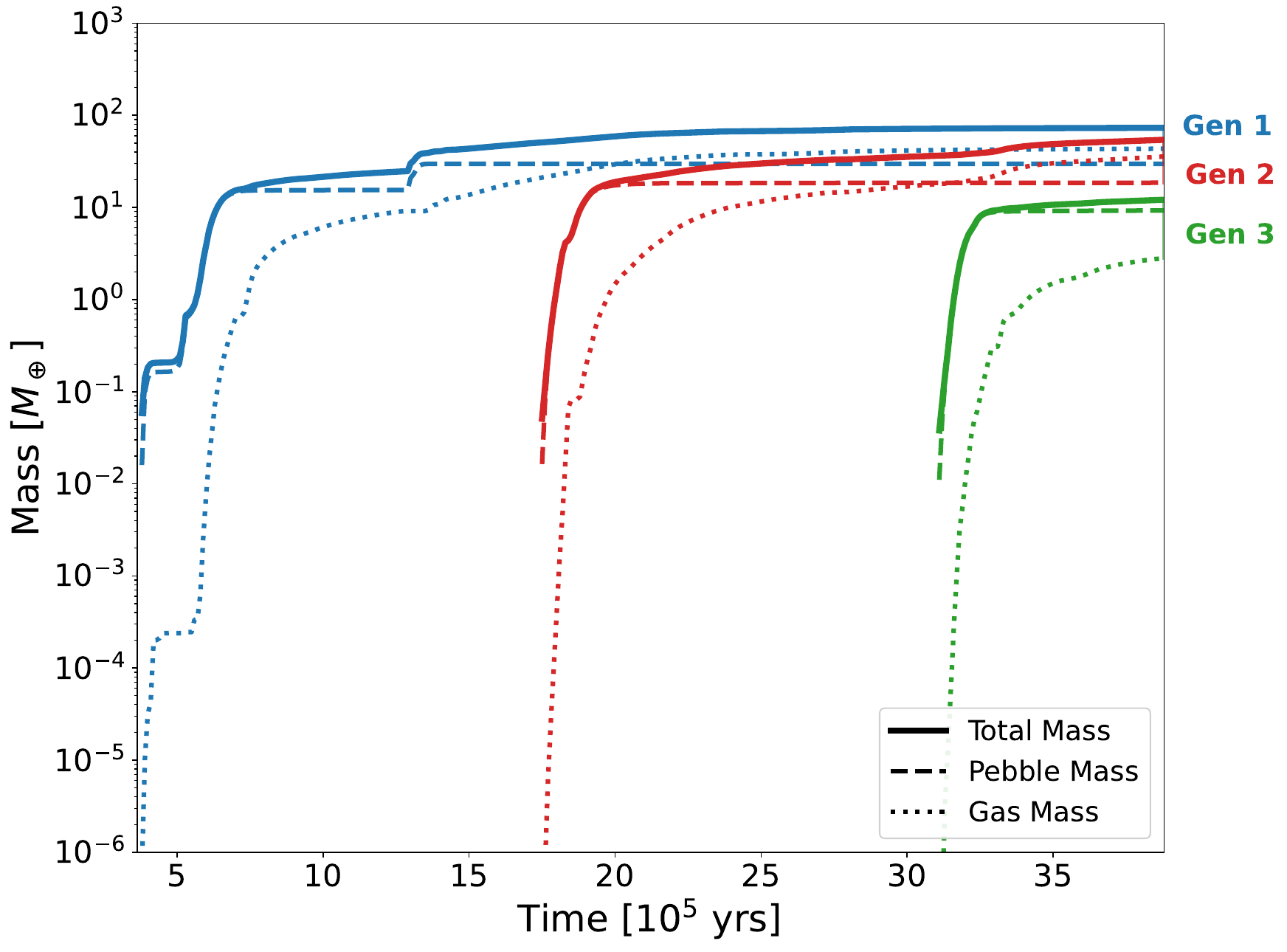}
\caption{Growth tracks of the most massive planet in each generation in a Configuration~1 run with the gap centred at 5~au, for \(A=3\), \(w=1\). Three distinct
generational growth episodes are visible, each triggered as the
previous generation opens its own gap and seeds a new pressure maximum
farther out. An animation illustrating the evolution of all three generations is available online as Movie~3.}
\label{fig:three_gens}
\end{figure}

Figure~\ref{fig:three_gens} shows one of these successful runs for the specific case of \(A=3,\,w=1\) (the evolution of the gas and dust surface densities and all three generations of bodies is shown in the supplementary video Movie~3).  We note that in each case the initial rapid growth of the rocky planetary core to around 10 Earth masses occurred. In several instances, particularly of Gen 1 but also for Gen 2 tracks, sudden upticks mark merger events that increase the mass of the growing core. Further growth, especially for the Gen 1 planet, occurs by the much slower accretion of a gas envelope. The most massive planet in Gen 3 reaches a low sub-Neptune mass with a small gas envelope, as indicated.   

Although a complete parameter space exploration of 5~au subset is beyond the scope of the \(A\)--\(w\) grid presented
in this parameter study, the emergence of a third generation in this case is suggestive. It will require many more simulations to establish whether a firm trend exists. If confirmed by such a dedicated parameter study, it would imply that the radial location of the trap is an independent and important dimension of the parameter space, distinct from \(A\) and \(w\).  The central question then becomes what determines where in the disk the first successful pressure bump becomes established - without the prior existence of a perturbing planet of course.

There are at least two compounding physical reasons why relocating the trap
closer to the star favours the formation of an additional generation of planets. First, since
orbital and collisional timescales both scale with the local Keplerian
frequency, a pressure bump located deeper in the potential well is
expected to accumulate dust, trigger streaming-instability collapse,
and open a secondary gap on a shorter timescale than an
equivalent bump farther out, potentially allowing an additional
formation cycle to complete before the gas disk disperses. This
prediction is directly supported by our exploratory runs: the onset of
first-generation planet formation in the three-generation 5~au runs
occurs at \(\sim\!4\times10^{5}\,\mathrm{yr}\), roughly
\(2\times10^{5}\,\mathrm{yr}\) earlier than the onset of first-generation
formation in the two-generation runs at the 10~au location. Second, because the initial gas
surface density in our disk model follows the self-similar profile of
\citet{lyndenbell1974mnras} (Equation~\ref{eq:gas_init}), which
declines monotonically with radius at fixed characteristic radius
\(R_c\), the local gas --- and hence dust --- reservoir available to
resupply a new pressure maximum is intrinsically larger at 5~au than
at 10~au. For our adopted \(R_c = 50\)~au, Equation~\ref{eq:gas_init}
gives \(\Sigma_{\mathrm{g,init}}(5\,\mathrm{au})/\Sigma_{\mathrm{g,init}}(10\,\mathrm{au})
\approx 2.2\), so the trap relocated to 5~au begins with roughly double
the local solid budget available to a bump of identical shape at
10~au.

Thus, a trap located closer to the star benefits from both a shorter dynamical timescale and a larger local mass budget to draw from,
and these two effects reinforce each other. Since \(A/w\) and
the  maximum log-pressure gradient
\(G_{\mathrm{max}}\) are both dimensionless by
construction --- none of these quantities carries any explicit information about the physical timescale on which a trap operates or the mass reservoir it can draw upon. Two bumps with identical
\(A\), \(w\), and \(G_{\mathrm{max}}\) but located at different
orbital radii will still evolve on different timescales, set by the
local Keplerian frequency \(\Omega_{\mathrm{K}}(r_0)\), and will have
access to different gas and dust reservoirs, set by the
background surface density profile \(\Sigma_{\mathrm{g,init}}(r_0)\)
(Equation~\ref{eq:gas_init}). Neither of these radius-dependent effects
is captured by \(A\), \(w\), \(A/w\), or \(G_{\mathrm{max}}\) alone. Extending this
coupled dust-gas-\(N\)-body framework to explore the radial dependence
of multi-generational planet formation, alongside the amplitude and
width dependence already established here, is a direction for future work.

%----------------------------------------------------------------------
\subsection{The Role of Turbulence and Fragmentation Velocity}
\label{ssec:discussion_turbulence}
%----------------------------------------------------------------------

Beyond the morphological constraints of the pressure bump, our results
show that the disk conditions---turbulence \(\alpha\)
and fragmentation velocity \(v_{\mathrm{frag}}\) --- do not merely
rescale planetary masses.  The disk conditions fundamentally redirect the system's
generational architecture, strongly favouring initial massive and dominant cores
in Configuration 2 and permitting sequential
formation in Configuration 1. As established in
Section~\ref{ssec:amplitude_threshold}, this outcome is not simply a
consequence of \(\alpha\) or \(v_{\mathrm{frag}}\) individually, or
even of the fragmentation-limited Stokes number
\(\mathrm{St}_{\mathrm{frag}}\) they jointly set. Configuration~2 has
the larger \(\mathrm{St}_{\mathrm{frag}}\) of the two
configurations, which on its own would ease the streaming-instability
collapse criterion, yet Configuration~2 is consistently the harder
configuration to trigger. This is only possible because \(\alpha\)'s direct role
in enhancing radial diffusivity and vertical stirring, something that outweighs the
indirect benefit of a larger \(\mathrm{St}_{\mathrm{frag}}\)
(Section~\ref{ssec:frag_turb}). This raises three questions
that our two-configuration approach was not designed to
answer directly, but which bear on how far the result can be
generalised.

Throughout this work, \(\alpha\) is treated as a free, spatially uniform
parameter following the standard \citet{shakura1973aa} prescription, rather
than a quantity derived self-consistently from an underlying
turbulence-driving mechanism such as the magnetorotational instability
\citep[MRI;][]{2022A&A...658A..97D,2023A&A...674A.190D} or the vertical
shear instability \citep{latter2018mnras, manger2020mnras}. This is a deliberate simplification common to global
disk-evolution models, but it means our results are linked to the effects of
bulk turbulence strength rather than to any specific physical origin of
that turbulence.

The first concerns whether a single, spatially and temporally uniform
value of \(\alpha\) is an adequate proxy for turbulence in real disks.
Turbulence levels are expected to vary not only from disk to
disk but with height and radius within a single disk \citep[e.g. for the MRI,][]{2022A&A...658A..97D,2023A&A...674A.190D}. A disk with a turbulent surface layer but a
quiescent midplane could, in principle, decouple the two effects we
have tied together here: efficient first-generation growth in a
locally calm trap, without the suppression of a
subsequent generation that our uniform high-\(\alpha\) case
predicts.

The second concerns an internal modelling choice that could itself be
responsible for part of the effect we attribute to turbulence. The
small-scale turbulent diffusion coefficient \(\delta\) entering the
streaming-instability criterion (Equation~\ref{eq:Qp}) is held fixed
at \(5\times10^{-6}\) regardless of \(\alpha\), even though \(\alpha\)
also sets the disk's bulk turbulent diffusivity elsewhere in the
model. We noted this decoupling when calibrating the exploratory
\(\alpha\)--\(v_{\mathrm{frag}}\) grid, where it explained why two
combinations with close fragmentation-limited Stokes numbers could yield opposite formation outcomes. We regard the qualitative direction that higher turbulence disfavours a second generation as solid, but the 7.7\% versus 32.7\% split should not be taken
as a tightly calibrated prediction.

The third and perhaps most important point concerns the lifetime of protoplanetary disks rather than turbulence per se. Every run in
this study omits photoevaporative dispersal of the disk.  Therefore, a first-generation
core in the low-turbulence configuration is, in effect, given
a time to grow and migrate that is limited by the accretion time-scale onto the star. Disks with substructure, consistent with pressure bumps, retain millimeter dust-reservoirs up to $\sim$10~Myr \citep{vandermarel2021aj}, and the second-generation episode
in our own representative Configuration 1 run does not begin
until \(t \approx 1.5\,\mathrm{Myr}\) after the first. Including disk winds
or photoevaporation could remove the mass reservoir needed to sustain a secondary trap before this second episode can begin.

That said, the recent exciting observations of the late accretion of material onto disks of advanced age by means of accretion streamers
\citep{pineda2020natast, gupta2023aa} acts in the opposite sense: planet formation could be replenished for many Myrs depending on this
supply. Clearly, this is an important consideration for our future simulations.

A further caveat concerns the fragmentation velocity. Many dust-evolution studies have adopted $v_\mathrm{frag}=10$~m\,s$^{-1}$ for icy particles beyond the water snow line. In our calibration grid (Table~\ref{tab:prelim_grid}) this value gives planetesimal formation so
efficient and so early that it exceeds the capacity of our $N$-body integrator. For example, for $\alpha=10^{-4}$, the run reached $10^4$ bodies by
$30$~kyr, and, for $\alpha=5\times10^{-4}$, it had $2263$ bodies by $70$~kyr, whereas planetesimal formation in
Configurations~1 and~2 begins only after $\sim0.6$~Myr. The most tractable case, with $\alpha=10^{-3}$, formed its first planetesimals at
$80$~kyr, about seven times earlier than in our retained configurations. It reached $0.3$~Myr after about three weeks of wall-clock
time, with $\sim1200$ bodies, of which four exceed $1\,M_\oplus$ (two just above $1\,M_\oplus$ and two near $50\,M_\oplus$) and
thirteen lie between $0.01$ and $1\,M_\oplus$. Massive planets therefore already form within $0.3$~Myr in this regime. Our results should
therefore not be extrapolated to $v_\mathrm{frag}=10$~m\,s$^{-1}$ at low $\alpha$, where we expect the first generation to form much
earlier and to deplete the dust sooner with its much greater number of bodies. Whether the multi-generational planetary architecture found in our parameter study would occur in that regime
remains untested and requires a faster dust and planetesimal evolution framework.

%----------------------------------------------------------------------
\subsection{Connecting Gap Geometry to Observational Signatures}
\label{ssec:discussion_observations}
%----------------------------------------------------------------------

The ubiquitous presence of narrow, concentric dust rings and depleted
gaps revealed by ALMA surveys such as DSHARP demonstrates that dust
trapping in axisymmetric pressure maxima is a feature of
protoplanetary disks \citep{andrews2018apjl, long2018apj,
dullemond2018apjl}. Our exploration of gap amplitude (\(A\)) and width parameter (\(w\)) maps qualitatively onto the physical properties of these
observed pressure bumps, though we emphasize that our gaps are
mathematically imposed rather than physically sculpted. \citet{stadler2022} show that the evolution of a pressure bump directly shapes the resulting dust pile-up visible in continuum emission, a picture broadly consistent with our own finding that the
depth of the imposed depletion, more than its radial extent, sets the
efficiency of solid concentration.

This finding is not simply a qualitative impression: across our full
parameter grid, the amplitude parameter \(A\) alone correlates
strongly and consistently with first-generation planet mass, while
the width parameter \(w\) plays only a secondary, spatial-modulation
role (Sections~\ref{ssec:results_amplitude}--\ref{ssec:results_width}).
We also tested
whether a measurable physical predictor of trap strength --- the
maximum log-pressure gradient \(G_{\mathrm{max}}\), motivated by the
pebble-isolation-mass framework of \citet{bitsch2018aa} --- could
improve on this purely geometric description. Once compared at matched sample sizes
(Section~\ref{app:grad_dependence}), \(G_{\mathrm{max}}\) does not offer a consistent advantage over \(A\) alone, with fit
quality being comparable for both
mass diagnostics and both disk configurations. We further find that \(A/w\) and
\(G_{\mathrm{max}}\) are themselves nearly perfectly related. The physically motivated
pressure gradient and the purely geometric ratio are therefore encoding the same physical information.

In our simulations, gap depth acts as the dominant control on the mass of the dominant planet as well as on the cumulative planetary mass. This carries an observational implication: disks exhibiting high-contrast,
narrow rings --- indicative of deep and steep gaps --- are
probably the systems in which the trapped solid reservoir has been
most efficiently converted into a massive core. This connection is
particularly informative in disks with independently constrained high
turbulence \citep[e.g., via non-thermal line broadening;][]{flaherty2018apj}.
Our high-turbulence configuration failed to form any planet at
shallow gap amplitudes despite its larger fragmentation-limited
Stokes number (Section~\ref{ssec:amplitude_threshold}), so the
presence of a deep, well-defined ring in such a disk would imply that
the system has overcome an elevated diffusive barrier to trapping,
making it a candidate host for an early-forming, massive planet.

\subsection{Implications for Exoplanetary System Architectures}
\label{ssec:discussion_architectures}
%----------------------------------------------------------------------

We have seen how the interplay between gap geometry and dust physics imprints the resulting architecture of the planetary system itself. In high-turbulence environments, the trap must accumulate a large
solid reservoir before the conditions for triggering the streaming instability and collapse become favourable. When collapse is finally triggered in the trap, the resulting few dominant cores are massive and efficiently accrete the remaining pebbles. This pathway effectively starves the surrounding disk of solids and suppresses the formation of subsequent planetary generations. Such a scenario is broadly consistent with the existence of isolated massive giants lacking close planetary companions, though we note that dynamical instability and planet--planet scattering after formation can also produce single-giant systems by other routes \citep{chatterjee2008apj}. However, cold gas giants are observed to be more common in systems that also host inner super-Earths than around
field stars
\citep{bryan2024apjl}.

Conversely, in low-turbulence disks the leading cores that form are smaller, leaving a larger dust reservoir behind. As a massive planet opens its own secondary gap, the surviving dust accumulates at the new
pressure maximum and, in more than 32\% of our Configuration~1 runs, sequentially builds a second generation \citep[e.g.,][]{lau2024aa}.
This sequential pathway offers one route toward the compact,
multi-planet architectures observed by radial-velocity and transit
surveys, suggesting that the turbulent state of the original disk may
leave a lasting imprint on the final planetary population.
%----------------------------------------------------------------------
%----------------------------------------------------------------------
\subsection{Limitations of the Scaling Relations}
\label{ssec:discussion_limitations}
%----------------------------------------------------------------------

The logarithmic scaling relations we derived describe the median trend
well, but they are statements about a central tendency, not about what
any single simulation will do. \(N\)-body scattering, early mergers,
and competitive accretion among growing bodies inject scatter that never fully settles down. Part of this is simply a sampling problem:
with only four realizations at each \((A, w)\) point, our medians and
fit coefficients still carry more noise than a larger ensemble, and tightening the uncertainties on the fit parameters
themselves would require running considerably more simulations at
fixed \((A, w)\). This same small-sample limitation also means that
the fit-quality comparisons between \(A\) and
\(G_{\mathrm{max}}\) presented in Section~\ref{app:grad_dependence}
should be read as indicating broad comparison rather than a
precise ranking, since the number of points underlying each fit
(\(n=6\)--\(7\) per configuration) is too small to resolve differences in \(R^2\) with confidence.

\section{Conclusions}
\label{sec:conclusions}

Using the coupled Dustpy-SyMBAp framework, we ran a \(7\times7\) grid
of Gaussian pressure-bump geometries, spanning amplitude \(A\) and
width parameter \(w\), under two disk configurations (Configuration~1:
\(\alpha=10^{-4}\), \(v_{\mathrm{frag}}=1\,\mathrm{m\,s^{-1}}\);
Configuration~2: \(\alpha=5\times10^{-4}\),
\(v_{\mathrm{frag}}=3\,\mathrm{m\,s^{-1}}\)). Below, we summarize our main conclusions:

\begin{itemize}
\item The number of planetary generations a disk can produce is mainly determined by the combination of \(\alpha\),  \(v_{\mathrm{frag}}\) and the initial location of the gap \(r_0\). Configuration~2's stronger
turbulent stirring raises the bar for forming any planet at all ---
nothing forms below \(A=1.5\) --- but once that threshold is reached,
its more vigorous growth consumes the available material so quickly that a second
generation forms in only 7.7\% of the 196 runs, compared with 32.7\% for
Configuration~1's more composed growth in its 196 runs. This outcome runs
counter to what Configuration~2's larger fragmentation-limited
Stokes number \(\mathrm{St}_{\mathrm{frag}}\) would predict in
isolation, underscoring that \(\alpha\)'s direct role in enhancing
radial diffusivity and vertical stirring, not only \(\mathrm{St}_{\mathrm{frag}}\), governs this outcome.

\item The amplitude parameter \(A\), which sets the depth of the imposed pressure
trap, correlates with sustained growth in both the largest first-generation
body and the total mass assembled across the generation.

\item The gap width parameter \(w\) works in the opposite direction to \(A\): making the gap wider costs
the largest planet 46\% of its mass in Configuration~1 and 9\% in
Configuration~2, and costs the generation's total mass 23\% and 13\%
, respectively, over the same range. In fact, \(w\) dictates how thin the trapped material spreads 
and how long it takes to reach the density needed to trigger collapse.

\item The maximum logarithmic pressure gradient \(G_{\mathrm{max}}\), a physical predictor of trap strength, and the ratio \(A/w\) carry essentially the same information. Once compared on equal footing,
fit quality across \(A\) and \(G_{\mathrm{max}}\)
is broadly similar for both the maximum single-planet mass and the
cumulative first-generation mass, in both disk configurations.

\end{itemize}

Taken as a whole, these results can help link the contrast of an observed
dust ring to how much planetary mass it should be expected to build,
and the turbulence of its host disk to whether mass ends
up in a few dominant planets or spread across a multi-generation
system.

Our results have several important observational applications. The gap width is directly measurable from
resolved ring widths while the pressure gradient (the parameter $\eta$)  can be
recovered independently using observed deviations of the gas rotation curve
from Keplerian motion. This was demonstrated for
HD~163296 \citep{teague2018apjl} and, more recently, across the exoALMA sample
\citep{stadler2025apjl}. As $G_{\mathrm{max}}$ tracks the amplitude-to-width ratio $A/w$ closely in our simulations, a measured width combined with a kinematically inferred
$G_{\mathrm{max}}$ can be inverted to recover the gap amplitude $A$
itself. This would let
one flag disks whose inferred amplitude appears too shallow to have
plausibly built a giant planet through the mechanisms modeled here,
making such systems natural targets for testing alternative
gap-opening mechanisms.

%% Please use the acknowledgment and contribution environments. This will 
%% be anonomyized when the "anonymous" style option is used. 
\begin{acknowledgments}
The authors thank Til Birnstiel for insightful discussions that improved this work and James Wadsley for helpful comments on the manuscript.
RM is supported by McMaster University. REP is supported by a Discovery Grant from the National Science and Engineering Research Council (NSERC) of Canada. TND is supported by The Royal Society Career Development Fellowship (grant number CDF\textbackslash R1\textbackslash 241766). The computing for this project was supported by a grant to REP from Alliance Canada and carried out on the Fir Cluster of the Digital Research Alliance of Canada.
\end{acknowledgments}

\begin{contribution}
%%This section gives authors the space to recognize author contributions. The text inside this environment is NOT counted towards the total word quanta. At a minimum, manuscripts are expected to include this text:

RM ran the exploratory simulations to come up with the specific grid of parameters on which to run the main parameter study, wrote scripts to extract, process, and analyze all relevant data from the raw simulation files and wrote the first draft of the manuscript. REP provided academic supervision and refined the draft of the manuscript. TCHL co-developed the numerical framework and provided refinements to the manuscript. TND gave feedback and comments that helped further refine the manuscript.

%% But authors are expected to provide more specific details, e.g. 
%%
%%SC was responsible for writing and submitting the manuscript.
%%WWM came up with the initial research concept and edited the manuscript.
%%OTS obtained the funding and edited the manuscript.
%%EBF provided the formal analysis and validation. He also edited the manuscript.
%%GEH Supervised the undergraduates, wrote the software and administers the project github and Zenodo repositories.
%%
%% Authors can use the Contributor Role Taxonomy (CRediT) at
%% for ideas on how write a good statement tailored to their needs.

\end{contribution}


\software{DustPy \citep{stammler2022apj} and SyMBAp \citep{lau2023rnaas}}


\appendix

\section{Combined Predictors of Pressure Trap Strength}
\label{app:AoverW_grad}

%----------------------------------------------------------------------
\subsection{Derivation and Numerical Solution of the Maximum Log-Pressure Gradient}
\label{app:grad_derivation}
%----------------------------------------------------------------------

Here we derive the logarithmic pressure gradient \(\partial\ln P/\partial\ln r\) starting
from the vertically isothermal equation of state \(P=\rho c_s^2\),
where the midplane gas volume density is related to the surface
density by
\[
\rho = \frac{\Sigma_{g,\mathrm{bump}}}{\sqrt{2\pi}\,H_g},
\]
with gas scale height \(H_g = c_s/\Omega_K\). Substituting,
\[
P = \left(\frac{\Sigma_{g,\mathrm{bump}}}{\sqrt{2\pi}\,(c_s/\Omega_K)}\right)c_s^2 .
\]
The Keplerian frequency is \(\Omega_K=\sqrt{GM_*/r^3}\propto r^{-3/2}\),
and the sound speed follows from \(c_s=\sqrt{k_BT/\mu}\) together with
a midplane temperature profile \(T\propto r^{-1/2}\), giving
\(c_s\propto r^{-1/4}\). Combining these two scalings,
\[
\Omega_K c_s \propto r^{-3/2}\cdot r^{-1/4} = r^{-3/2-1/4} = r^{-7/4},
\]
so that
\[
P(r) = C_1\, r^{-7/4}\,\Sigma_{g,\mathrm{bump}}(r),
\]
where \(C_1\) absorbs all constants that are independent of \(r\).

The perturbed gas surface density is written as the product of the
unperturbed background disk profile and a Gaussian gap centred at
\(r_0\) with amplitude \(A\) and standard deviation
\(W=w\,H_g(r_0)\) (Equation~\ref{eq:gap_profile}):
\[
\Sigma_{g,\mathrm{bump}}(r) = \Sigma_{g,\mathrm{init}}(r)\,
\exp\!\left[-A\exp\!\left(-\frac{(r-r_0)^2}{2W^2}\right)\right],
\]
with the unperturbed background surface density taken to be
\[
\Sigma_{g,\mathrm{init}}(r) = \frac{M_{\mathrm{disk}}}{2\pi R_c^2}
\left(\frac{r}{R_c}\right)^{-1}\exp\!\left(-\frac{r}{R_c}\right).
\]
Absorbing the radius-independent prefactor
\(M_{\mathrm{disk}}/(2\pi R_c^2)\) and the extra factor of \(R_c\) from
\((r/R_c)^{-1}\) into a single constant \(C_2\), this can be rewritten
compactly as
\[
\Sigma_{g,\mathrm{init}}(r) = C_2\, r^{-1}\exp\!\left(-\frac{r}{R_c}\right),
\]
so that the full perturbed surface density is
\[
\Sigma_{g,\mathrm{bump}}(r) = C_2\, r^{-1}\exp\!\left(-\frac{r}{R_c}\right)
\exp\!\left[-A\exp\!\left(-\frac{(r-r_0)^2}{2W^2}\right)\right].
\]

Substituting this into \(P(r)=C_1\,r^{-7/4}\,\Sigma_{g,\mathrm{bump}}(r)\)
and combining the two radius-independent constants into
\(C_3\equiv C_1 C_2\), we obtain
\[
P(r) = C_3\, r^{-7/4}\, r^{-1}\exp\!\left(-\frac{r}{R_c}\right)
\exp\!\left[-A\exp\!\left(-\frac{(r-r_0)^2}{2W^2}\right)\right]
= C_3\, r^{-11/4}\exp\!\left(-\frac{r}{
R_c}\right)
\exp\!\left[-A\exp\!\left(-\frac{(r-r_0)^2}{2W^2}\right)\right],
\]
where the exponent \(-11/4\) follows from combining the powers of
\(r\) from the pressure scaling (\(r^{-7/4}\)) and the surface density
scaling (\(r^{-1}\)) already present before the gap modulation is
applied.

Taking the natural logarithm of both sides and using the fact that
the logarithm of a product is a sum of logarithms,
\[
\ln P(r) = \ln C_3 + \ln\!\left(r^{-11/4}\right)
+ \ln\!\left[\exp\!\left(-\frac{r}{R_c}\right)\right]
+ \ln\!\left[\exp\!\left(-A\exp\!\left(-\frac{(r-r_0)^2}{2W^2}\right)\right)\right],
\]
which simplifies to
\[
\ln P(r) = \ln C_3 - \frac{11}{4}\ln r - \frac{r}{R_c}
- A\exp\!\left(-\frac{(r-r_0)^2}{2W^2}\right).
\]

To obtain the logarithmic derivative, we use the identity
\(\partial/\partial\ln r = r\,\partial/\partial r\).

For the gap term, applying the chain rule to
\(-A\exp\!\left(-\dfrac{(r-r_0)^2}{2W^2}\right)\), and noting that
\(\dfrac{\partial}{\partial r}\!\left[-\dfrac{(r-r_0)^2}{2W^2}\right] = -\dfrac{(r-r_0)}{W^2}\),
gives
\begin{align*}
\frac{\partial}{\partial r}\!\left[-A\exp\!\left(-\frac{(r-r_0)^2}{2W^2}\right)\right]
&= -A\exp\!\left(-\frac{(r-r_0)^2}{2W^2}\right)\times\left(-\frac{(r-r_0)}{W^2}\right) \\
&= \frac{A(r-r_0)}{W^2}\exp\!\left(-\frac{(r-r_0)^2}{2W^2}\right)
\end{align*}

Summing all four contributions,
\[
\frac{\partial\ln P}{\partial r} = -\frac{11}{4r} - \frac{1}{R_c}
+ \frac{A(r-r_0)}{W^2}\exp\!\left(-\frac{(r-r_0)^2}{2W^2}\right)
\]

Finally, multiplying through by \(r\) gives the logarithmic pressure gradient used throughout
this paper:
\begin{equation}
\begin{aligned}
\frac{\partial\ln P}{\partial\ln r} &= -\frac{11}{4} - \frac{r}{R_c} + \frac{A\,r\,(r-r_0)}{W^2}\exp\!\left(-\frac{(r-r_0)^2}{2W^2}\right)
\end{aligned}
\label{eq:dlnP_dlnr}
\end{equation}
The first two terms represent the smooth background disk slope, which
is nearly flat compared to the sharp gap-induced term; the
third term is the contribution of the Gaussian gap itself and
dominates the gradient near \(r_0\).

Writing \(G(r)\equiv \partial\ln P/\partial\ln r\), the location at which \(\partial\ln P/\partial\ln r\) is steepest is found by
setting \(\partial G/\partial r=0\). Differentiating with
respect to \(r\) gives
\begin{equation}
\begin{aligned}
\frac{\partial G}{\partial r} &= -\frac{1}{R_c} + \frac{A}{W^2}\left[(2r-r_0) - \frac{r(r-r_0)^2}{W^2}\right]
\exp\!\left(-\frac{(r-r_0)^2}{2W^2}\right)
\end{aligned}
\label{eq:dGdr}
\end{equation}
where the \(-1/R_c\) term originates from the background disk slope
alone and is flat compared to the sharply peaked gap contribution.
Setting Equation~\eqref{eq:dGdr} to zero and isolating the exponential
prefactor shows that the steepest-gradient condition reduces to
\begin{equation}
(2r-r_0) - \frac{r(r-r_0)^2}{W^2} = 0
\label{eq:steepest_condition}
\end{equation}
after dividing through by the exponential factor and
neglecting the \(-1/R_c\) term.

The steepest-gradient condition
(Equation~\ref{eq:steepest_condition}) is a polynomial in \(r\), and it can be solved
in closed form. With \(x\equiv(r-r_0)/W\) and \(\epsilon\equiv W/r_0\) it becomes the cubic
\begin{equation}
\epsilon x^{3}+x^{2}-2\epsilon x-1=0 .
\label{eq:cubic}
\end{equation}
For \(\epsilon>0\) it has three real roots, near \(x=+1\), \(x=-1\) and \(x=-1/\epsilon\)
(the last lies at negative radius and as such is unphysical). The root near \(x=+1\) is the outer
wall of the gap, where the gradient is positive and dust is trapped; the root near \(x=-1\)
is the inner wall, which we do not use. The outer root is
\begin{equation}
x_*=2\sqrt{-\frac{p}{3}}\cos\!\left[\frac13\arccos\!\left(\frac{3q}{2p}\sqrt{-\frac{3}{p}}\right)\right]-\frac{1}{3\epsilon},
\quad p=-2-\frac{1}{3\epsilon^{2}},\quad q=\frac{2}{27\epsilon^{3}}-\frac{1}{3\epsilon},
\label{eq:xstar}
\end{equation}
and for \(\epsilon\ll1\) it is well approximated by
\(x_*\simeq1+\epsilon/2-3\epsilon^{2}/8\). Over our grid
\(\epsilon=0.053\)--\(0.213\) and \(x_*=1.03\)--\(1.09\), so the steepest point is at
\(r_*=r_0+Wx_*\simeq r_0+W\). Equation~\eqref{eq:cubic} was obtained by neglecting the
\(-1/R_c\) term, so \(x_*\) is the exact root of the approximate condition, not of the full
one; the neglected term shifts \(x_*\) by less than \(0.007\) and \(G_{\max}\) by less than
\(2\times10^{-4}\) over our grid.

We define \(G_{\max}\) as the maximum of \(G(r)\) on the outer side of the gap, \(r\ge r_0\),
\begin{equation}
G_{\max}\simeq-\frac{11}{4}-\frac{r_*}{R_c}+\frac{A\,r_0}{W}\,x_*\,(1+\epsilon x_*)\,
e^{-x_*^{2}/2},
\label{eq:Gmax_exact}
\end{equation}
obtained by inserting \(r=r_0+Wx_*\) into Equation~\eqref{eq:dlnP_dlnr}.
For \(W\ll r_0\) the solution of Equation~\eqref{eq:cubic} is \(x_*\to1\), that is, the
steepest point lies one standard deviation outside the gap centre. Inserting \(x_*=1\) into
Equation~\eqref{eq:Gmax_exact} and writing \(W=w\,H_g(r_0)\), the gap term becomes
\begin{equation}
\frac{A\,r_0}{W}\,(1+\epsilon)\,e^{-1/2}
= e^{-1/2}\left[\frac{r_0}{H_g(r_0)}\,\frac{A}{w}+A\right],
\end{equation}
so that
\begin{equation}
G_{\max}\simeq e^{-1/2}\left[\frac{r_0}{H_g(r_0)}\,\frac{A}{w}+A\right]-\frac{11}{4}-\frac{r_0+W}{R_c},
\label{eq:Gmax_scaling}
\end{equation}
which agrees with Equation~\eqref{eq:Gmax_exact} to within \(0.11\) over our grid.

The first term inside the bracket dominates because \(r_0/H_g(r_0)\approx18.8\) is large:
it is proportional to \(A/w\) and has coefficient \(e^{-1/2}\,r_0/H_g(r_0)\approx11.4\).
The second term, \(e^{-1/2}A\), is smaller than the first by a factor of \(r_0/W\)
(about \(4.7\)--\(18.8\) over our grid), and it depends on \(A\) alone. The last two terms are the nearly
constant background slope (\(\approx-3.0\) for \(r_0=10\) au and \(R_c=50\) au).
Keeping only the first term and the background,
\begin{equation}
G_{\max}\approx11.4\,\frac{A}{w}-3.0 .
\end{equation}
A linear fit of the numerically computed \(G_{\max}\) (described below) against \(A/w\) over our
grid gives a slightly larger slope and intercept (\(\approx11.9\) and \(\approx-2.0\)), because the
\(A\)-dependent second term is absorbed into the fit. The pressure gradient at the outer wall of
the gap is therefore approximately linear in \(A/w\). This is a direct consequence of the
imposed Gaussian profile: it follows from Equation~\eqref{eq:dlnP_dlnr} and does not depend on
the simulations.

The expressions above (Equations~\eqref{eq:xstar}--\eqref{eq:Gmax_scaling}) are approximate and serve to show how \(G_{\max}\) scales with \(A/w\), but they do not give its exact
value. For the values of \(G_{\max}\) reported throughout this work we therefore solve for the
steepest-gradient radius of the full expression, Equation~\eqref{eq:dlnP_dlnr}, numerically for
each simulation's specific \((A,w)\) pair. We find the steepest point as a numerical
optimization problem. We search for the radius at which \(G(r)\) reaches its largest value,
using the bounded Brent method (minimizing \(-G(r)\), since the solver is built to find minima
rather than maxima). This search is restricted to a finite radial range
\(r\in[r_0,\,r_{\mathrm{hi}}]\), where the outer bound is chosen adaptively as
\(r_{\mathrm{hi}}=\max(r_0+5\,\mathrm{AU},\,r_0+10W,\,15\,\mathrm{AU})\)
such that the search domain automatically expands for wider or stronger gaps rather than
cutting them off too early at a fixed radius. Once the solver converges, its output directly
gives us both the steepest gradient value,
\(G_{\mathrm{max}}\equiv\max_{r\ge r_0}(\partial\ln P/\partial\ln r)\),
and the radius at which that occurs.

As a secondary check, we also record where \(G(r)\) crosses back to
zero after the steepest point --- a location we call the pressure-bump
root, marking the outer edge of the region where the gap noticeably
distorts the pressure profile. Rather than relying on a single fixed
outer edge, we progressively widen the search domain beyond
\(r_{\mathrm{hi}}\), checking at each step whether the gradient has
turned negative; once a sign change is found, we use Brent's root-finding method to pinpoint the exact crossing between the steepest
point and that outer edge.

\begin{figure}[h]
\centering
\includegraphics[width=\textwidth]{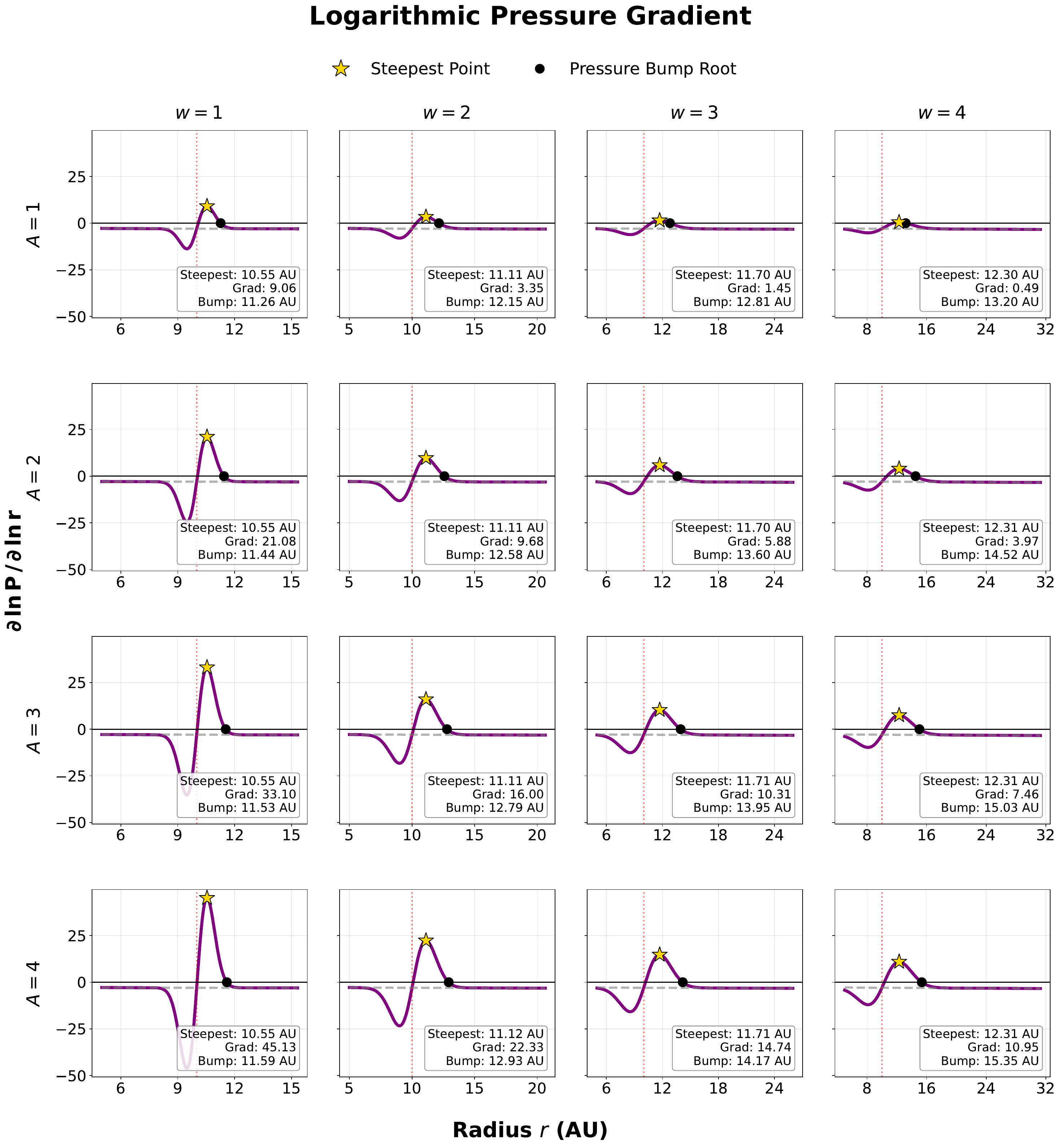}
\captionsetup{justification=justified, singlelinecheck=false}
\caption{Logarithmic pressure gradient \(G(r)=\partial\ln P/\partial\ln r\)
(Equation~\eqref{eq:dlnP_dlnr}) as a function of radius \(r\), for a
\(4\times4\) grid of gap amplitude \(A\) (rows) and gap width
\(w=W/H_g(r_0)\) (columns). The purple
curve shows the total gradient; the gray dashed curve shows the
smooth background-disk contribution alone (the first two terms of
Equation~\eqref{eq:dlnP_dlnr}); the red dotted vertical line marks the
gap center \(r_0\). The yellow star marks the numerically identified
steepest-gradient point, and the black circle marks the pressure-bump
root where \(G(r)\) crosses back to zero.}
\label{fig:grad_grid}
\end{figure}

Figure~\ref{fig:grad_grid} shows the resulting gradient profile
\(G(r)\) for a representative \(4\times4\) grid of \(A\in\{1,2,3,4\}\)
and \(w\in\{1,2,3,4\}\), a subset of the full parameter sweep
used elsewhere in this appendix, chosen here for legibility,
together with the solver-identified steepest point (yellow star) and
pressure-bump root (black circle) in each panel, illustrating how both
quantities shift with gap amplitude and width. We can see that increasing \(A\) sharpens and
strengthens the peak with almost no change in its radial location, while
increasing \(w\) broadens and weakens the peak while shifting it
outward, reflecting the competing roles of \(A\) and \(w\) in
setting pressure-trap strength.

\begin{figure}[h]
\centering
\includegraphics[width=\textwidth]{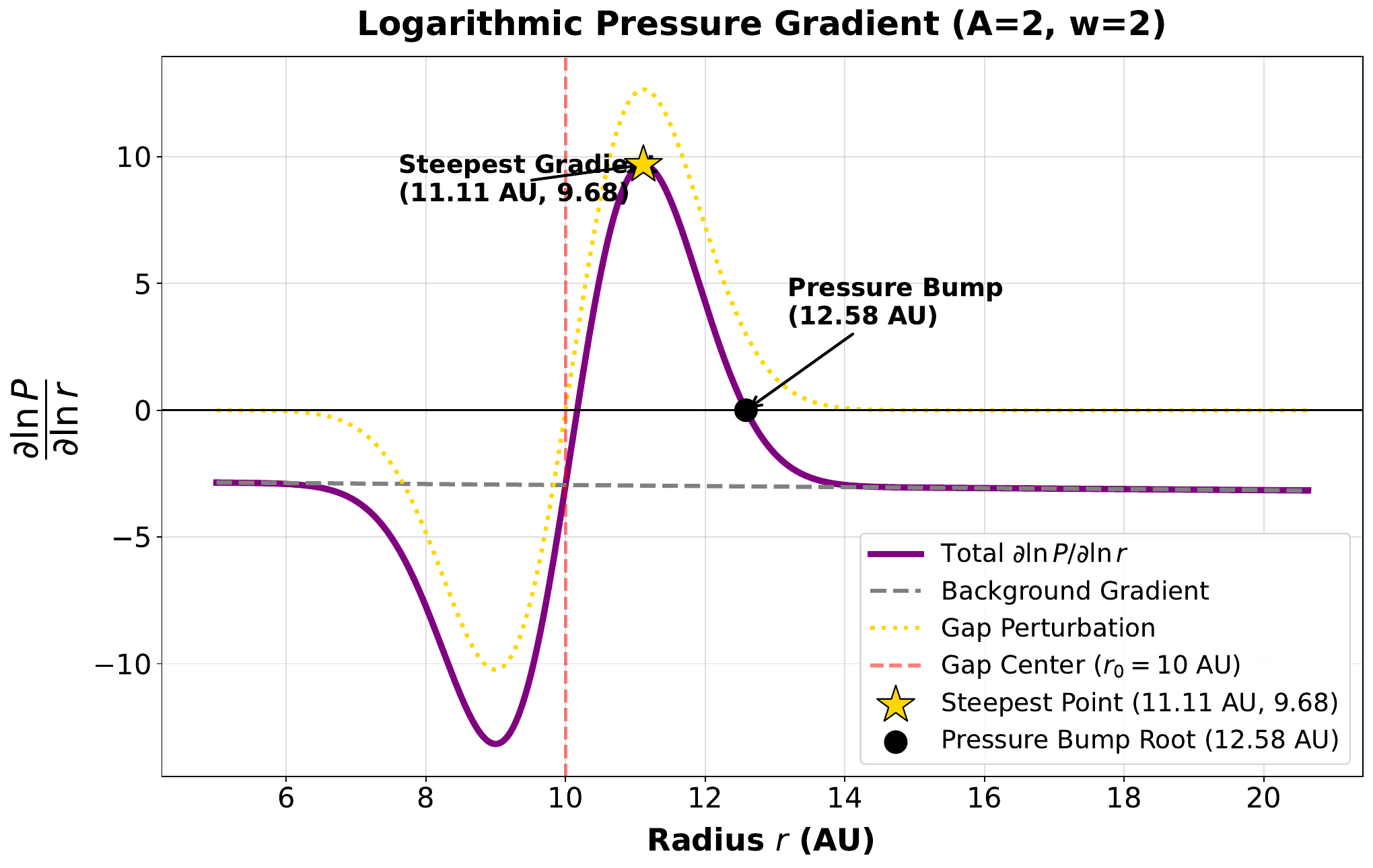}
\captionsetup{justification=justified, singlelinecheck=false}
\caption{Decomposition of the logarithmic pressure gradient \(G(r)\)
(Equation~\eqref{eq:dlnP_dlnr}) into its constituent terms for the
representative case \(A=2\), \(w=2\). The purple curve shows the
total gradient; the gray dashed curve shows the background-disk term
alone (\(-11/4 - r/R_c\)); the yellow dotted curve shows the
gap-perturbation term alone. The red dashed vertical line marks the
gap center \(r_0\). The yellow star marks the steepest
gradient point, and the black circle marks the pressure-bump root
where the total gradient returns to zero.}
\label{fig:grad_single_A2w2}
\end{figure}

To illustrate the individual contributions that make up
Equation~\eqref{eq:dlnP_dlnr} in greater detail, Figure~\ref{fig:grad_single_A2w2}
isolates a single representative case, \(A=2\) and \(w=2\), and
plots the background term, the gap-perturbation term, and their sum
together on one enlarged panel, alongside the solver-identified
steepest point and pressure-bump root. This decomposition makes clear
that the background gradient (gray dashed) is nearly flat and always
negative across the plotted range, while the gap-perturbation term
(yellow dotted) is nearly antisymmetric about \(r_0\). The total gradient (purple) is the sum of
these two curves, and it is the gap term's positive contribution for \(r>r_0\) that lifts the total gradient above zero, creating the
region of enhanced pressure support --- and the associated dust
trap --- captured by the steepest point and bump root already defined
in Equations~\eqref{eq:dlnP_dlnr}--\eqref{eq:Gmax_scaling}.

\subsection{Dependence on Maximum Log-Pressure Gradient}
\label{app:grad_dependence}
%----------------------------------------------------------------------

Having derived and numerically solved for the steepest logarithmic
pressure gradient \(G_{\mathrm{max}}\equiv\max(\partial\ln P/\partial\ln r)\)
associated with each \((A,w)\) pair (Section~\ref{app:grad_derivation}),
we now examine how this quantity relates to planet formation across
the full parameter sweep. Throughout this work, we denote the
maximum single-planet mass reached within a given realization by
\(M_{\mathrm{max}}\), and the cumulative mass assembled across all
first-generation bodies in that realization by \(M_{\mathrm{cum}}\).
Because \(G_{\mathrm{max}}\) combines the effects of both gap
amplitude \(A\) and gap width parameter \(w\) into one number, it provides a
natural stand-in for pressure-trap strength, in contrast to treating
\(A\) and \(w\) as separate parametrization variables.

Since \(G_{\mathrm{max}}\) is computed from Equation~\eqref{eq:dlnP_dlnr}
using only \(A\), \(w\) and \(r\), it is identical across all
realizations sharing the same \((A,w)\) pair; any scatter in the
resulting mass outcomes at a fixed value of \(G_{\mathrm{max}}\)
therefore arises entirely from stochastic differences in body
placement and early growth history between realizations, rather than
from any variation in the underlying pressure profile. We bin the
resulting \((G_{\mathrm{max}},\,\mathrm{mass})\) pairs across all
individual realizations and compute the median outcome within each
bin.
To allow a fair, like-for-like comparison with the \(A\)-dependence
fits of Section~\ref{ssec:results_amplitude}, which are computed on
one median per discrete grid value of \(A\) (\(n=7\) in
Configuration~1, \(n=6\) in Configuration~2, since no planets form at
\(A=1.0\) in that configuration), we match the number of equal-count
bins used here to the same sample size: \(n=7\) bins in
Configuration~1 and \(n=6\) bins in Configuration~2. This differs
from a bin count chosen to maximize \(R^2\), and ensures that any
comparison between the \(G_{\mathrm{max}}\)-based fits reported below
and the \(A\)-based fits of Section~\ref{ssec:results_amplitude} is
not distorted by a mismatch in the underlying sample size.

\begin{figure}[htbp]
\centering
\begin{subfigure}[t]{0.48\textwidth}
\centering
\includegraphics[width=\textwidth]{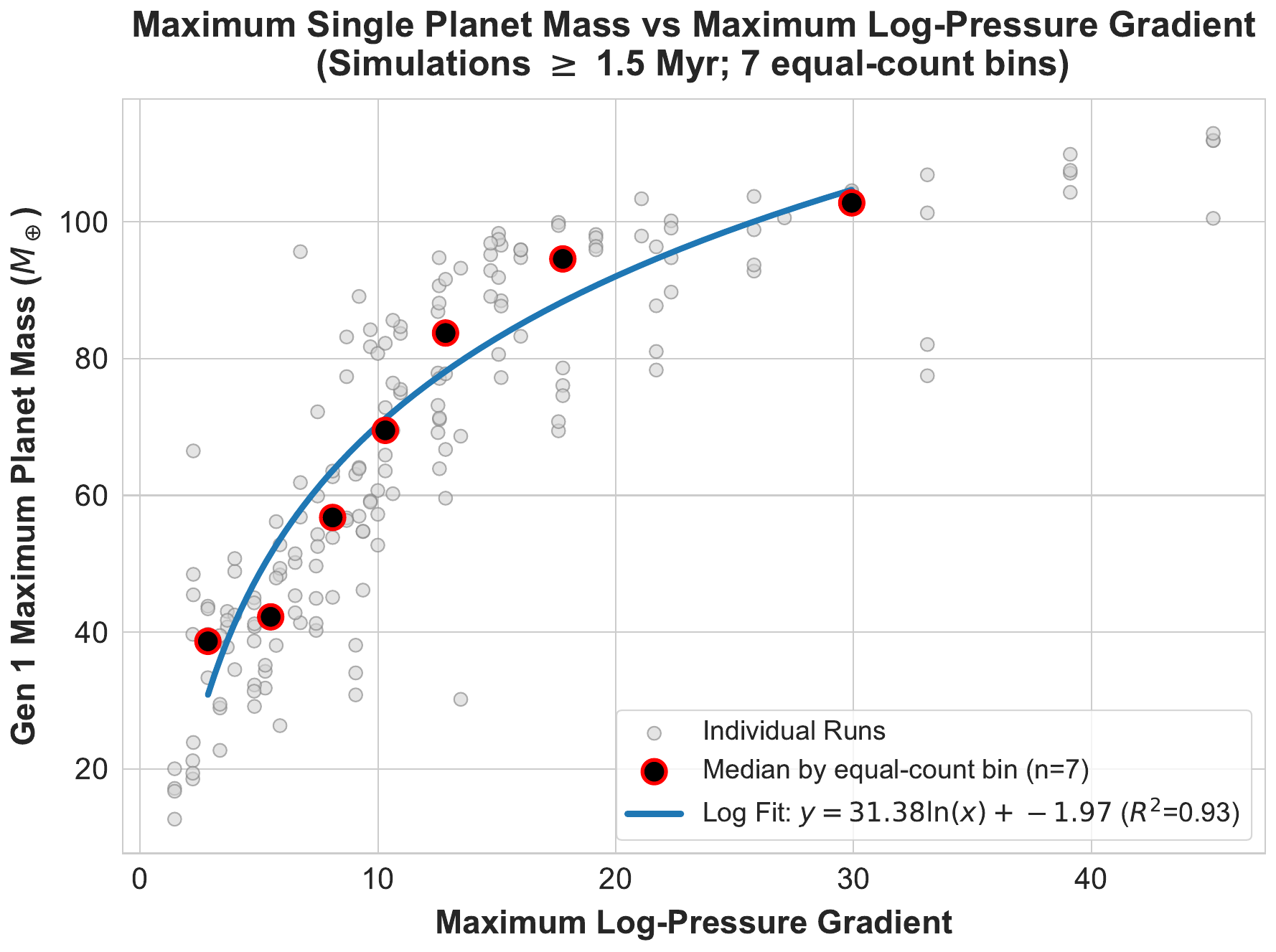}
\caption{Configuration~1 (\(n=7\) bins)}
\label{fig:grad_max_single_low}
\end{subfigure}
\hfill
\begin{subfigure}[t]{0.48\textwidth}
\centering
\includegraphics[width=\textwidth]{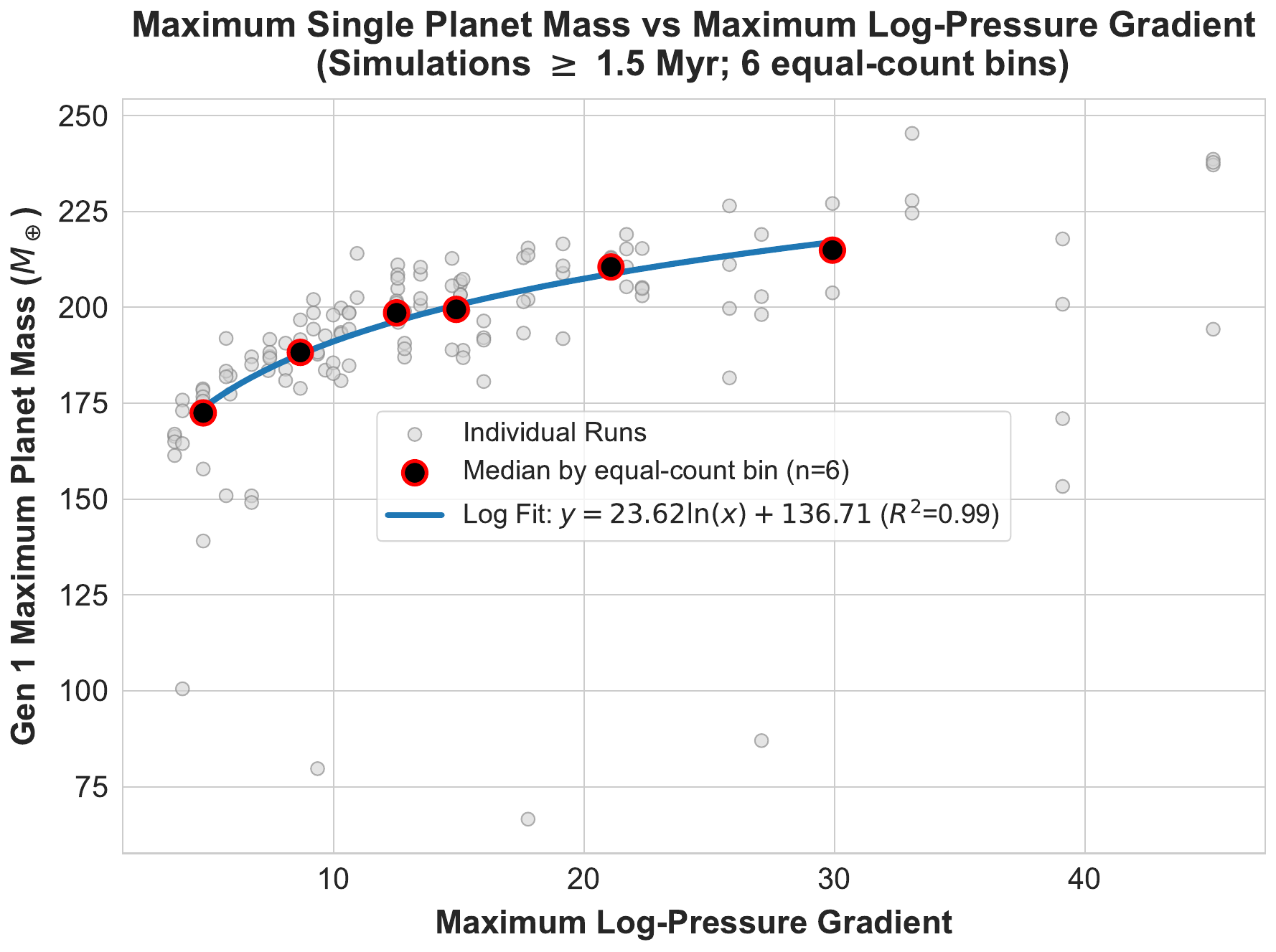}
\caption{Configuration~2 (\(n=6\) bins)}
\label{fig:grad_max_single_high}
\end{subfigure}
\captionsetup{justification=justified, singlelinecheck=false}
\caption{Maximum single-planet mass \(M_{\mathrm{max}}\) versus the
maximum log-pressure gradient \(G_{\mathrm{max}}\), with the bin
count in each panel matched to the corresponding configuration's
\(A\)-dependence fit (Section~\ref{ssec:results_amplitude}).}
\label{fig:grad_max_single}
\end{figure}

\begin{figure}[htbp]
\centering
\begin{subfigure}[t]{0.48\textwidth}
\centering
\includegraphics[width=\textwidth]{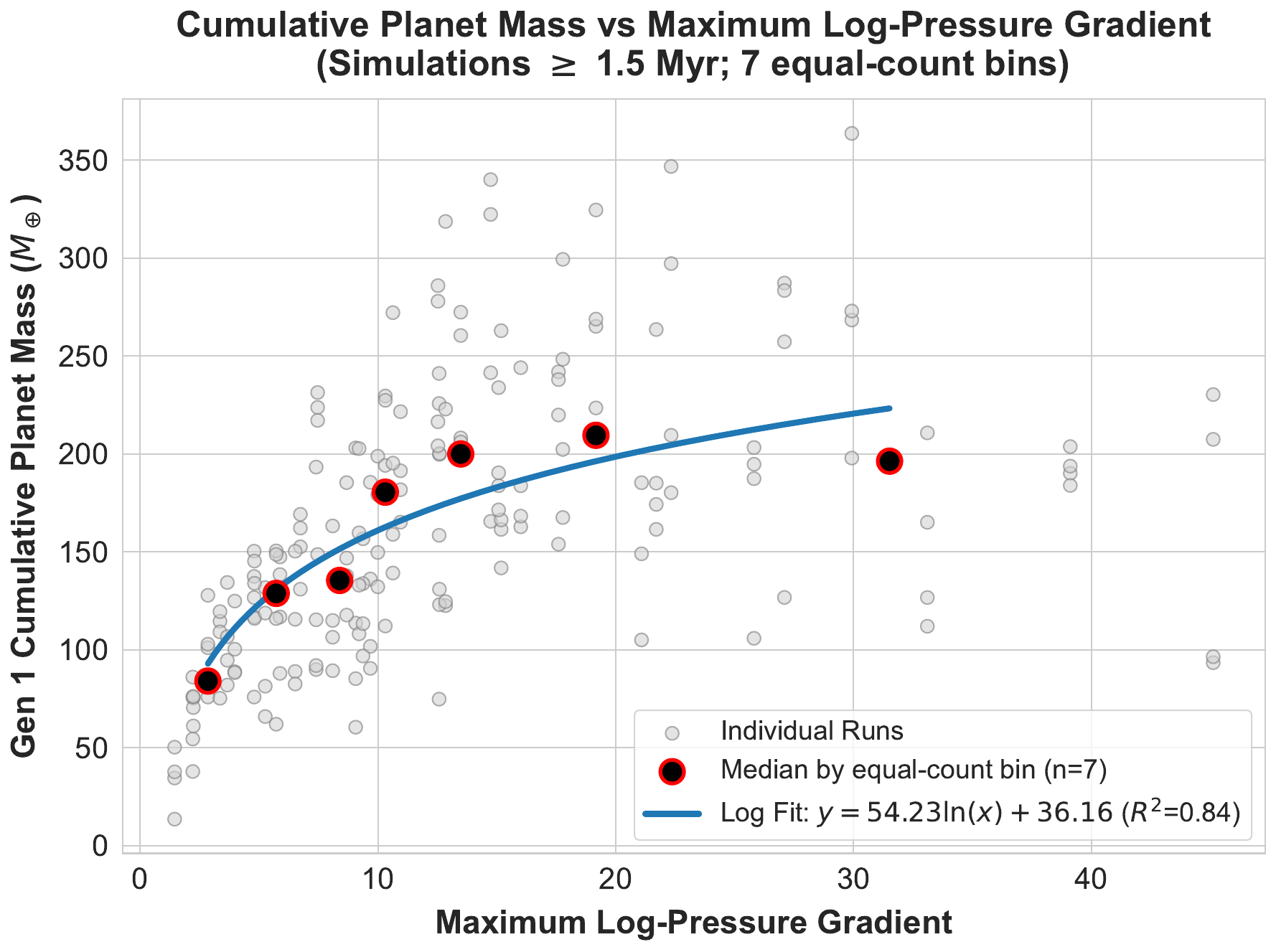}
\caption{Configuration~1 (\(n=7\) bins)}
\label{fig:grad_cumul_low}
\end{subfigure}
\hfill
\begin{subfigure}[t]{0.48\textwidth}
\centering
\includegraphics[width=\textwidth]{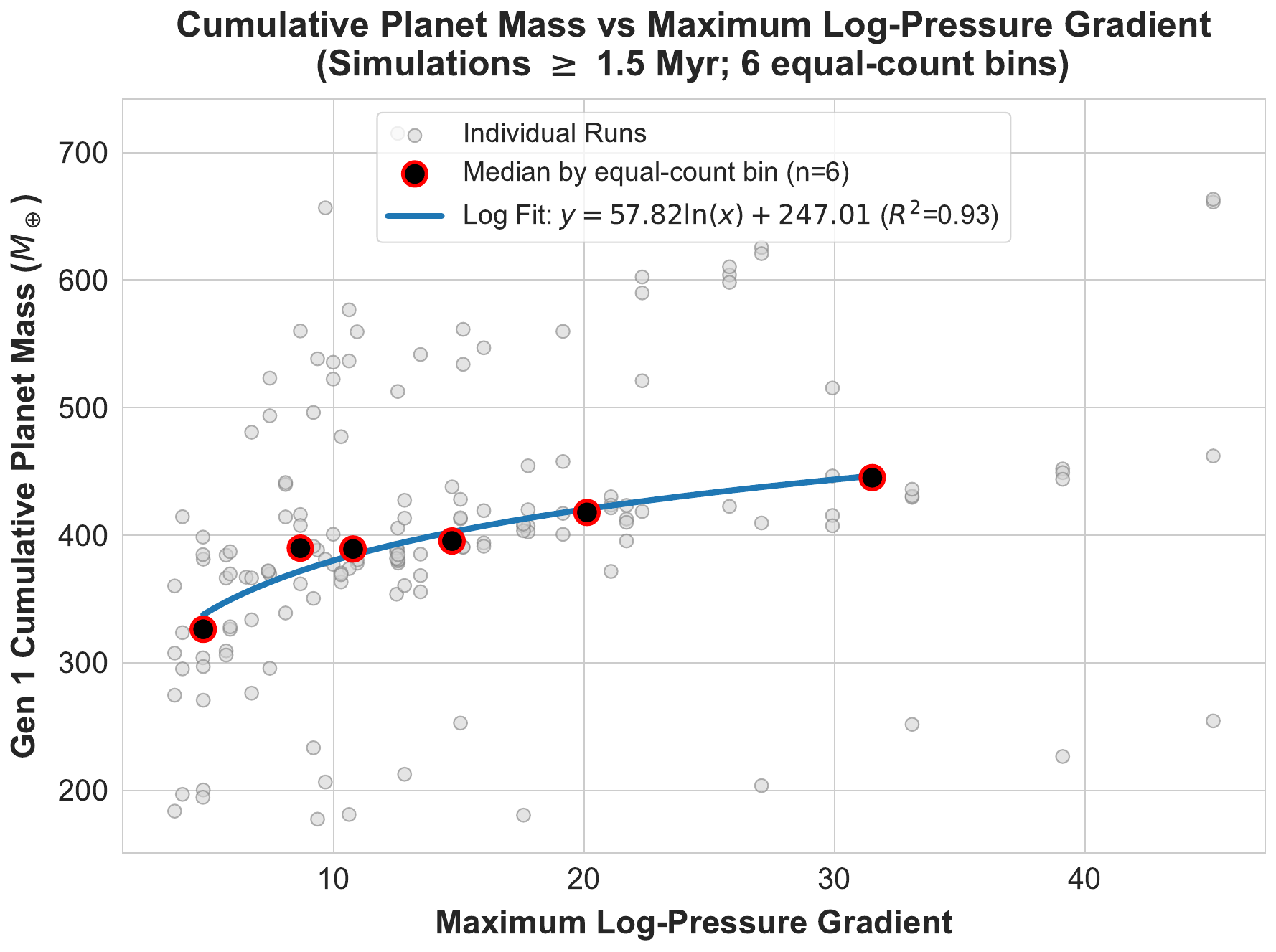}
\caption{Configuration~2 (\(n=6\) bins)}
\label{fig:grad_cumul_high}
\end{subfigure}
\captionsetup{justification=justified, singlelinecheck=false}
\caption{Cumulative first-generation planet mass \(M_{\mathrm{cum}}\)
versus the maximum log-pressure gradient \(G_{\mathrm{max}}\), using
the same matched equal-count binning as
Figure~\ref{fig:grad_max_single}.}
\label{fig:grad_cumul}
\end{figure}

Figures~\ref{fig:grad_max_single}--\ref{fig:grad_cumul} show the
resulting relationships for both \(M_{\mathrm{max}}\) and
\(M_{\mathrm{cum}}\), for Configuration~1
(\(\alpha=10^{-4}\), \(v_{\mathrm{frag}}=1\,\mathrm{m\,s^{-1}}\)) and
Configuration~2 (\(\alpha=5\times10^{-4}\),
\(v_{\mathrm{frag}}=3\,\mathrm{m\,s^{-1}}\)) disks. In both figures,
gray points show individual simulations (\(\ge1.5\) Myr), red-outlined
black points show the median mass within each equal-count
\(G_{\mathrm{max}}\) bin, and blue curves show the best-fit
logarithmic relation.

In all four cases, a logarithmic function of the form
\(M=a\ln(G_{\mathrm{max}})+b\) provides the best fit to the median
trend, indicating that planet mass grows steeply with
\(G_{\mathrm{max}}\) at low gradient values but plateaus at high
gradient values, where additional gradient strength yields
diminishing returns in growth. For the maximum single-planet mass,
the best-fit relations are
\(M_{\mathrm{max}}=31.38\ln(G_{\mathrm{max}})-1.97\) (\(R^2=0.93\),
\(n=7\)) for Configuration~1 and
\(M_{\mathrm{max}}=23.62\ln(G_{\mathrm{max}})+136.71\) (\(R^2=0.99\),
\(n=6\)) for Configuration~2.

For the cumulative first-generation
mass, the corresponding relations are
\(M_{\mathrm{cum}}=54.23\ln(G_{\mathrm{max}})+36.16\) (\(R^2=0.84\),
\(n=7\)) for Configuration~1 and
\(M_{\mathrm{cum}}=57.82\ln(G_{\mathrm{max}})+247.01\) (\(R^2=0.93\),
\(n=6\)) for Configuration~2. As with the \(A\)-dependence fits of
Section~\ref{ssec:results_amplitude}, the fits are better for \(M_{\mathrm{max}}\) than for \(M_{\mathrm{cum}}\),
suggesting that \(G_{\mathrm{max}}\) is a more direct predictor of how
massive the single largest body in a given disk becomes, while the
total mass assembled across all first-generation bodies retains
additional scatter driven by stochastic and dynamical history that a
single gradient value cannot fully capture. Comparing these values
directly against the matched-\(n\) \(A\)-dependence fits of
Section~\ref{ssec:results_amplitude} (\(R^2=0.91\) and \(0.97\) for
Configuration~1; \(R^2=0.97\) and \(0.93\) for Configuration~2, for
\(M_{\mathrm{max}}\) and \(M_{\mathrm{cum}}\) respectively),
\(G_{\mathrm{max}}\) performs comparably to \(A\) alone for
\(M_{\mathrm{max}}\) and somewhat worse for \(M_{\mathrm{cum}}\) in
Configuration~1.

%% For this sample we use BibTeX plus aasjournalv7.bst to generate the

\bibliography{Pressure_Bump_Morphology}{}
\bibliographystyle{aasjournalv7}



\end{document}